\documentclass[11pt,a4paper]{article}

\usepackage[T1]{fontenc}
\usepackage[utf8]{inputenc}
\usepackage{lmodern}
\usepackage{microtype}
\usepackage[margin=20mm]{geometry}
\usepackage{amsmath,amssymb}
\usepackage{graphicx,array,booktabs}
\usepackage[font=small,labelfont=bf]{caption}
\usepackage{mathdots}
\usepackage{placeins}
\usepackage[round]{natbib}
\usepackage{xcolor}
\usepackage[colorlinks=true,allcolors=blue!55!black]{hyperref}

\graphicspath{{figures/}}
\newcommand{\mathbfsf}[1]{\textbf{\textsf{#1}}}
\newcommand{\doi}[1]{doi: \href{https://doi.org/#1}{\nolinkurl{#1}}}
\hypersetup{
  pdftitle={Bayesian phase-coherent timing of the Be/X-ray pulsar 2S 1553-542: a 16-yr orbital ephemeris and a spin-up rate scaling as L\textasciicircum1.3},
  pdfauthor={Subhadeep Dutta and Sabyasachi Pal}}

\title{\Large\bfseries Bayesian phase-coherent timing of the Be/X-ray pulsar 2S~1553$-$542:\\
a 16-yr orbital ephemeris and a spin-up rate scaling as $L^{1.3}$}
\author{Subhadeep Dutta\thanks{E-mail: \href{mailto:dutta.s.mcc@gmail.com}{dutta.s.mcc@gmail.com}}
\quad and\quad
Sabyasachi Pal\thanks{E-mail: \href{mailto:sabya.pal@gmail.com}{sabya.pal@gmail.com}; ORCID: \href{https://orcid.org/0000-0003-2325-8509}{0000-0003-2325-8509}}\\[8pt]
\normalsize Department of Pure and Applied Sciences, Midnapore City College,\\
\normalsize Kuturia, Bhadutala, Paschim Medinipur, West Bengal 721129, India}
\date{}

\begin{document}
\abovedisplayshortskip=6pt plus 3pt

\maketitle

\begin{abstract}
Be/X-ray binary pulsars are natural laboratories for measuring parameters related to binary
orbits and accretion torques, but within one outburst the orbital Doppler shifts and the
intrinsic spin-up are hard to separate. For 2S~1553$-$542, previous orbital solutions rely on
single outbursts and diverge when extrapolated across epochs. In this paper, we have studied its
timing across four Type~II outbursts spanning 16\,yr (2008, 2015, 2021 and 2024 outbursts) using
\textit{RXTE}, \textit{Fermi}/GBM, \textit{NICER}, \textit{Swift} and \textit{NuSTAR} data. We
present the first phase-coherent timing solution of the 2008 \textit{RXTE} observations: 285
pulse arrival times are fitted with a Keplerian orbit, a cubic spin-frequency polynomial
(quartic in phase) and Gaussian-process timing noise in a Bayesian framework. These data alone
determine all five orbital elements: $P_{\rm orb}=31.373\pm0.011$\,d,
$T_{\pi/2}={\rm MJD}\,54485.508\pm0.009$, $a_{\rm x}\sin i=203.1\pm0.2$\,lt-s,
$e=0.0353\pm0.0004$ and $\omega=164.0^\circ\pm0.7^\circ$. This solution is confirmed by an
independent \textsc{pint} fit (agreeing within $0.15\sigma$), as well as by period-domain fits,
synthetic-data simulations and a \textit{Swift}/XRT pulse period measurement. Combining the
orbital epochs of all four outbursts, we obtain a 16-yr ephemeris with
$P_{\rm orb}=31.36636\pm0.00011$\,d, about 100 times more precise than earlier estimates, and
predict the periastron passages of 2027--2030 within 0.07\,d. With the \textit{Swift}/BAT flux
as a common luminosity proxy, the spin-up rate follows $\dot\nu\propto L_{\rm X}^{\alpha}$ with
$\alpha=1.30\pm0.07$, steeper than the slow-rotator value of $6/7$, and \textit{NICER} timing
confirms the predicted change in spin-up within the 2021 outburst. These results provide a
reliable orbit for planning observations and for future pulse-phase-resolved studies.

\end{abstract}

\section{Introduction}
\label{sec:intro}

Be/X-ray binaries (BeXRBs) form the largest subclass of high-mass X-ray binaries
\citep{Reig2011}. In these systems a neutron star with a surface magnetic field of
$\sim10^{12}$--$10^{13}$\,G moves in a wide, usually eccentric orbit around a rapidly rotating
Be star with a decretion disc. Type~I outbursts recur close to periastron, last for a fraction
of the orbit and reach $L_{\rm X}\lesssim10^{37}$\,erg\,s$^{-1}$, whereas the rarer Type~II
outbursts show no preferred orbital phase, can last for several orbits and may approach the
Eddington luminosity \citep{Reig2011}. Matter transferred through an accretion disc and
channelled on to the magnetic poles exerts a torque on the neutron star. For a slowly rotating
pulsar, the model of \citet{GhoshLamb1979} predicts a spin-up rate
$\dot\nu\propto L_{\rm X}^{6/7}$, with a normalization that depends on the magnetic moment and,
through $L_{\rm X}$, on the distance. Spin-up correlated with the X-ray flux has been observed
in many transient pulsars \citep{Bildsten1997, Sugizaki2017}, and the measured relations are
often used to estimate distances and magnetic fields.

Both the torque diagnostic and the orbital solution require the intrinsic spin-up to be
separated from the Doppler modulation caused by the orbital motion. Within one outburst, the two
are partly degenerate when the data cover only part of an orbit or a few orbits, and the fitted
orbital elements then depend on the assumed spin model. Phase-coherent timing of pulse arrival
times can provide tighter orbital constraints than fits to local pulse periods, provided that
the timing noise of the accreting pulsar \citep{Bildsten1997} is adequately modelled. Epochs
measured in separate outbursts can be connected into a long-term ephemeris if the cycle count
between them is unambiguous.

The transient X-ray pulsar 2S~1553$-$542 was discovered with \textit{SAS-3} in 1975
\citep{Walter1976}. Its 9.3-s pulsations \citep{Kelley1982} and an orbital period of
$30.6\pm2.2$\,d \citep{Kelley1983} were found in the same data. The near-infrared counterpart is
a B1--2V star at a distance of more than 15\,kpc \citep{Lutovinov2016}, and accretion-torque
arguments place the system at $20\pm4$\,kpc \citep{Tsygankov2016}. During the 2007--2008
outburst the \textit{Rossi X-ray Timing Explorer} (\textit{RXTE}) monitored the source from 2008
January to March. \citet{PahariPal2012} modelled the pulse periods of these data with a circular
orbit and a quadratic period trend and obtained $P_{\rm orb}=29.56\pm0.53$\,d,
$a_{\rm x}\sin i=168\pm18$\,\mbox{lt-s}, an epoch of superior conjunction ($T_{\pi/2}$, mean
longitude $90^\circ$) of MJD $54488.38\pm0.51$ and a mass function of $5.3\pm1.2$\,M$_\odot$;
they also measured the spin-up of the pulsar and reported single-peaked pulse profiles with a
pulsed fraction that decreased with flux. In the 2015 outburst \citet{Tsygankov2016} discovered
a cyclotron resonance scattering feature (CRSF) near 23.5\,keV with \textit{NuSTAR}, which
implies $B\approx3\times10^{12}$\,G, and derived an eccentric orbit
($P_{\rm orb}=31.303\pm0.027$\,d, $e=0.035$) from \textit{Fermi}/GBM pulse frequencies by
modelling the intrinsic spin-up as proportional to the \textit{Swift}/BAT count rate to the
power $6/7$. The GBM solution of \citet{Malacaria2020} has smaller errors
($P_{\rm orb}=31.34\pm0.01$\,d), and a preliminary solution on the GBM pulsar pages has
$P_{\rm orb}=31.3638$\,d \citep[without uncertainties;][]{GBM2S}. These solutions are not
mutually consistent: the published periods differ by up to 2.4 times their quoted errors, and
over the 83 orbits between 2008 and 2015, their spread moves a propagated orbital epoch by about
5\,d.

During the 2021 outburst \citet{Malacaria2022} found that the CRSF energy increased with
luminosity, from 22.9 to 27.2\,keV, and placed the critical luminosity at
$L_{\rm crit}\approx4\times10^{37}$\,erg\,s$^{-1}$. \citet{MandalPal2023} studied the timing and
spectral properties of the same outburst with \textit{NICER} and \textit{NuSTAR} and found a
spin-up rate that increased with luminosity, with an index of $1.08\pm0.17$ from the GBM spin-up
rates of 2015 and 2021. \citet{Rai2023} compared the spectral behaviour of the 2008 and 2021
outbursts, found two branches in the hardness--intensity diagram of the 2008 \textit{RXTE} data
and, from the \textit{Swift}/XRT fluxes of 2021, a spin-up rate that scales as the flux to the
power $0.862\pm0.080$. A fourth outburst began in September 2024. It was detected by MAXI
\citep{Nakajima2024} and \textit{Fermi}/GBM \citep{Jenke2024ATel}, and first observed with
\textit{NICER} and \textit{NuSTAR} by \citet{Mandal2024ATelNICER, Mandal2024ATelNuSTAR}, who
reported the pulse period and a CRSF near 27.6\,keV. \citet{Zhu2026} analysed the
\textit{NuSTAR} and \textit{NICER} data of this outburst and reported a CRSF at 24--28\,keV, a
pulse period of 9.285022\,s and a pulsed fraction that rises with energy. Previous orbital
solutions were derived from individual outbursts. To our knowledge, no published study has
performed phase-coherent timing of the 2008 \textit{RXTE} observations or combined the orbital
epochs of all four outbursts. A common luminosity proxy has also not been used to compare their
torque--luminosity relations. We include an analysis of the 2024 \textit{Swift}/XRT
observations, which, to our knowledge, have not previously been analysed in a published study.

We derive a phase-coherent orbital solution from the 2008 \textit{RXTE} observations and combine
it with the orbital epochs of the 2015, 2021 and 2024 outbursts to obtain a long-term ephemeris.
We use \textit{Swift}/BAT as a common luminosity proxy to study the torque--luminosity relation
across the four outbursts. Independent timing and spectral measurements are used to assess the
orbital solution and luminosity calibration. We also examine the luminosity dependence of the
pulsed fraction. We measure pulse times of arrival (TOAs) from the 2008 light curves, connect
them in phase and fit a Keplerian orbit jointly with a spin polynomial and Gaussian-process
timing noise with a Markov chain Monte Carlo (MCMC) sampler. With the orbit-corrected
frequencies and the \textit{Swift}/BAT flux as a common luminosity proxy, we measure the
torque--luminosity relation of all four outbursts, and we test the proxy with \textit{Swift}/XRT
spectra of three outbursts and the broad-band \textit{NuSTAR} spectrum of 2024. We time the
\textit{NICER} observations of 2021 and 2024 phase-coherently, which tests the orbit and the
torque relation within single outbursts. We also examine the pulse profiles of 2024 and the soft
X-ray pulsed fraction of three outbursts. We compare our timing model with previously published
orbital and spin measurements.

Section~\ref{sec:obs} describes the observations and data reduction, Section~\ref{sec:analysis}
the timing and torque analysis, Section~\ref{sec:results} the results and
Section~\ref{sec:discussion} their discussion. Section~\ref{sec:conclusions} summarizes our
conclusions.

\section{Observations and data reduction}
\label{sec:obs}

\begin{figure}[htbp]
\centering
\includegraphics[width=\textwidth]{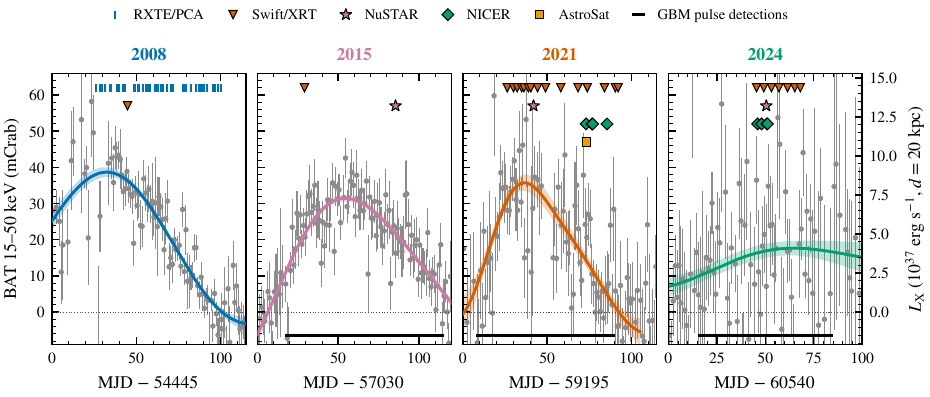}
\caption{\textit{Swift}/BAT (15--50\,keV) light curves of the four outbursts of 2S~1553$-$542
(2008, 2015, 2021, and 2024). Grey points are daily BAT count rates; coloured curves and shaded
bands show the Gaussian-process smoothing used as the luminosity proxy, with the calibrated
luminosity scale (3--79\,keV, $d=20$\,kpc) on the right axis. Symbols at the top mark the
pointed \textit{RXTE}/PCA, \textit{Swift}/XRT, \textit{NICER}, \textit{NuSTAR}, and
\textit{AstroSat} observations, and black bars indicate the 4-d intervals with a
\textit{Fermi}/GBM pulse detection. Together, these light curves show the recurrence, peak
luminosities, and multi-mission coverage across all four outbursts that anchor the 16-yr timing
and torque analyses.}
\label{fig:overview}
\end{figure}

All data used here are public. The \textit{RXTE}, \textit{Swift}, \textit{NICER} and
\textit{NuSTAR} observations were retrieved from the High Energy Astrophysics Science Archive
Research Center (HEASARC), and the pulse-frequency histories from the \textit{Fermi}/GBM
Accreting Pulsars Program \citep{GBMMethods}. Table~\ref{tab:data} summarizes the data sets and
their use, and Fig.~\ref{fig:overview} shows the \textit{Swift}/BAT light curves of the four
outbursts with the pointed observations. Luminosities are given in the 3--79\,keV band for a
distance of 20\,kpc \citep{Tsygankov2016} and scale as $(d/20\,{\rm kpc})^2$.

\begin{table}[htbp]
\centering
\caption{Multi-mission X-ray data sets of 2S~1553$-$542 used in this work.}
\label{tab:data}
\small
\begin{tabular}{llcrrp{5.1cm}}
\toprule
Mission/instrument & Interval (MJD) & $N$ & $t_{\rm exp}$ (ks) & Band (keV) & Use in this paper\\
\midrule
\textit{RXTE}/PCA & 54471.2--54545.1 & 40 & 85.1 & 2--60 & TOAs, phase-coherent orbit and spin, local periods\\
\textit{Fermi}/GBM & 57048--60624 & 66 & -- & 12--25$^a$ & Pulse frequencies: orbital epochs, spin history, torque\\
\textit{Swift}/BAT & 54445--60640 & daily & -- & 15--50 & Luminosity proxy of all four outbursts\\
\textit{Swift}/XRT & 54489.8 & 1 & 4.1 & 0.5--10 & Independent period of 2008\\
\textit{Swift}/XRT & 57059.1--59292.9 & 17 & 17.6 & 0.5--10 & Spectra and pulsed fractions of 2015 and 2021: luminosity proxy\\
\textit{Swift}/XRT & 60585.5--60608.1 & 7 & 10.3 & 0.5--10 & Pulse profiles, pulsed fraction and spectra of 2024\\
\textit{NICER} & 59268.1--59280.5 & 5 & 4.3 & 0.5--10 & Phase-coherent timing and pulsed fraction of 2021\\
\textit{NICER} & 60586.1--60591.1 & 4 & 2.9 & 0.5--10 & Phase-coherent timing, spectra and pulsed fraction of 2024\\
\textit{NuSTAR} & 60590.5 & 1 & 33.6 & 3--79 & Apparent period, energy-resolved profiles and broad-band spectrum of 2024\\
\bottomrule
\end{tabular}
\par\vspace{3pt}\noindent
\begin{minipage}{\textwidth}\footnotesize
\textit{Notes.} Summary of all \textit{RXTE}/PCA, \textit{Fermi}/GBM, \textit{Swift}/BAT,
\textit{Swift}/XRT, \textit{NICER}, and \textit{NuSTAR} observations of 2S~1553$-$542 spanning
the 2008--2024 Type~II outbursts. Columns list the mission/instrument, MJD interval, number of
pointings $N$ (for \textit{Fermi}/GBM, the number of 4-d intervals with a pulse detection; daily
monitoring for \textit{Swift}/BAT), total exposure $t_{\rm exp}$, energy band, and role in the
analysis. $^a$Stated only in the older-format GBM file. This inventory defines the complete
multi-mission baseline used to construct the 16-yr orbital ephemeris and torque--luminosity
relation.
\end{minipage}
\end{table}

\subsection{\textit{RXTE}/PCA observations of 2008}
\label{sec:rxte}

The Proportional Counter Array \citep[PCA;][]{Jahoda2006} on board \textit{RXTE} consisted of
five proportional counter units (PCUs) with a 2--60\,keV response and a collimated field of view
of 1$^\circ$. During the 2007--2008 outburst the PCA observed 2S~1553$-$542 under programme
93426. We use the 40 pointings listed in Table~\ref{tab:rxte}, from 2008 January 6 to March 20
(MJD 54471.2--54545.1), which span 74\,d, or 2.4 orbital cycles, and contain 85.1\,ks of
selected exposure. For every pointing we used the Standard-1 net light curve of the standard
processing, with 0.125-s bins, net count rates normalized per active PCU, errors and fractional
exposures inside the good-time intervals. We selected bins with finite rates, positive errors
and positive fractional exposure, which gives 680\,874 bins.

The light curves were transferred to the Solar system barycentre with the \textsc{heasoft}
(v6.31.1) task \texttt{faxbary}, which uses the spacecraft orbit files and the JPL DE200
ephemeris (the barycentric timing difference between DE200 and DE421 is at most a few
milliseconds, negligible here), for the \textit{Chandra} position of the source,
$(\alpha,\delta)=(239.45125^\circ,-54.41475^\circ)$ \citep{Lutovinov2016}. The correction from
the pointing direction to this position is $-0.14$\,s on average. We took bin centres at half a
bin after the bin start times. No binary correction was applied at this stage.

\subsection{\textit{Fermi}/GBM pulse frequencies}
\label{sec:gbm}

The GBM Accreting Pulsars Program \citep{Malacaria2020} provides, for 2S~1553$-$542, barycentric
pulse frequencies measured in 4-d intervals from the CTIME data of the Gamma-ray Burst Monitor
\citep{Meegan2009}. The history file contains 66 detections: 24 in MJD 57048--57144 (2015), 25
in MJD 59157--59284 (late 2020 and 2021) and 17 in MJD 60556--60624 (2024). The five detections
of late 2020 (MJD 59157--59176) are too sparse for timing and are not used for the orbit. The
frequencies are given in the pulsar frame: before folding, the photon times were corrected with
the orbit of the GBM pulsar pages \citep{GBM2S}. We verified this by recomputing the R{\o}mer
delay of that orbit at every detection epoch; it reproduces the difference between the
barycentric and pulsar-frame epochs to better than 0.1\,ms. Because the correction is known
exactly, it can be undone and replaced by another orbit (Section~\ref{sec:gbmepochs}).

\subsection{\textit{Swift}/BAT}
\label{sec:bat}

The Burst Alert Telescope \citep[BAT;][]{Barthelmy2005} on board the \textit{Neil Gehrels Swift
Observatory} monitors the hard X-ray sky. We used the daily 15--50\,keV light curve of the BAT
transient monitor \citep{Krimm2013}, which covers all four outbursts with the same instrument
and band. We did not use days with a non-zero data flag or an error below $3\times10^{-4}$ or
above $10^{-2}$\,counts\,cm$^{-2}$\,s$^{-1}$. For each outburst the daily rates were smoothed by
Gaussian-process regression with a squared-exponential kernel whose amplitude, time-scale
(3--60\,d) and mean were fitted by maximizing the marginal likelihood (Fig.~\ref{fig:overview}).

The BAT rate $R$ was converted to luminosity as $L_{\rm X}=4\pi d^2KR$, with $K$ calibrated with
the \textit{NuSTAR} fluxes of 2015 (3--79\,keV, $1.025\times10^{-9}$\,erg\,cm$^{-2}$\,s$^{-1}$
on MJD 57115.5; \citealp{Tsygankov2016}) and 2024 (3--70\,keV, unabsorbed,
$1.064\times10^{-9}$\,erg\,cm$^{-2}$\,s$^{-1}$ on MJD 60590.5; \citealp{Zhu2026}; the
70--79\,keV contribution is negligible given the high-energy cut-off). The two calibrations give
$K=(2.14\pm0.10)\times10^{-7}$ and $(2.85\pm0.33)\times10^{-7}$\,erg\,count$^{-1}$ and their
weighted mean is $K=(2.20\pm0.10)\times10^{-7}$\,erg\,count$^{-1}$. The 3--30\,keV flux of 2021
\citep{Malacaria2022} gives a consistent lower value, $1.94\times10^{-7}$, as expected for the
narrower band. With this calibration, the outbursts peaked at $L_{\rm X}\approx9.0$, 7.3, 8.3
and $4.1\times10^{37}$\,erg\,s$^{-1}$ in 2008, 2015, 2021 and 2024, respectively. The 3--79\,keV
luminosity is a lower limit to the bolometric luminosity; for the \textit{NuSTAR} spectrum of
2024 the 0.5--100\,keV flux exceeds the 3--79\,keV flux by a factor of 1.20
(Section~\ref{sec:res_lum}). A constant multiplicative bolometric correction changes the
normalization of the torque relation but leaves its index unchanged. Whether the BAT rate is
proportional to the luminosity, and how much the calibration differs between outbursts, is
tested in Section~\ref{sec:res_lum}.

\subsection{\textit{NuSTAR} observation of 2024}
\label{sec:nustar}

The Nuclear Spectroscopic Telescope Array \citep[\textit{NuSTAR};][]{Harrison2013} observed the
source on 2024 October 7 (ObsID 91001343002) for a span of 66.7\,ks. The event times of the
cleaned event files were transferred to the barycentre with \texttt{barycorr}
\citep{HEASARCbarycorr}, with the fine clock correction \citep{Bachetti2021} and the DE421
ephemeris. Source events were extracted from a circular region of 100\,arcsec radius centred on
the source; the 3--79\,keV selection contains 426\,001 FPMA and 401\,711 FPMB events (source
plus background). The live-time history of each module was used to normalize the pulse profiles.
No binary correction was applied to these events. For the spectral analysis, source and
background spectra and responses of both modules were extracted from the cleaned event files
with \texttt{nuproducts}, from circles of 100\,arcsec radius centred on the source and 5\,arcmin
from it (33.6\,ks of live time per module).

\subsection{\textit{NICER} observations of 2021 and 2024}
\label{sec:nicer}

The X-ray Timing Instrument of \textit{NICER} \citep{Gendreau2016} observed 2S~1553$-$542 five
times during the decline of the 2021 outburst (ObsIDs 3202030101--3202030104 and 4202030101; MJD
59268.1--59280.5; 4.3\,ks of good time) and four times during the rise of the 2024 outburst
(ObsIDs 7202030101--7202030104; MJD 60586.1--60591.1; 2.9\,ks), before its peak near MJD 60605.
We used the cleaned event files of the standard processing and events with PI channels 50--1000
(0.5--10\,keV). The event times were transferred to the barycentre with \textsc{pint}
\citep{Luo2021}, using the \textit{NICER} orbit files, the DE421 ephemeris and the
\textit{Chandra} position; an independent calculation from the spacecraft positions agrees to
within 14\,$\mu$s. No binary correction was applied. For the spectra of 2024 (used jointly with
\textit{NuSTAR} in Section~\ref{sec:res_lum} to verify the luminosity proxy), we used the source
spectra of the standard processing with the 3C50 background model \citep{Remillard2022} and the
corresponding responses.

\subsection{\textit{Swift}/XRT}
\label{sec:xrt}

The X-ray Telescope \citep[XRT;][]{Burrows2005} observed 2S~1553$-$542 once during the 2008
outburst (ObsID 00031096001, 2008 January 24, 4.1\,ks in photon-counting (PC) mode) and seven
times in 2024 between October 2 and 25 (ObsIDs 00031096030--00031096037, one pointing in
windowed-timing (WT) mode and the rest in PC mode). We used the cleaned level-2 event files of
the standard \texttt{xrtpipeline} processing and events with PI channels 50--1000
(0.5--10\,keV). For the timing extraction in PC mode, the source is piled up; we therefore used
an annulus with an outer radius of 20\,pixels and an inner radius of 6--12\,pixels, chosen per
observation from the radial profile. In WT mode we used a 40-column box. Event times were
transferred to the barycentre for the \textit{Chandra} position with \textsc{astropy}
\citep{Astropy2022}, using the \textit{Swift} position from the attitude-orbit file for 2008 and
the geocentre for 2024; the omitted orbital term of 2024 is at most 23\,ms (0.0025 in phase).

To test the luminosity proxy (Section~\ref{sec:res_lum}), we reprocessed all XRT pointings of
2015, 2021 and 2024 with \texttt{xrtpipeline} (\textsc{heasoft} 6.37.1) and extracted spectra
with \texttt{xrtproducts} with one pile-up rule for all photon-counting data: the source region
is a circle of 20\,pixels, from which the central 10\,pixels are excluded if the observed rate
exceeds 0.8\,counts\,s$^{-1}$ and the central 6\,pixels for 0.5--0.8\,counts\,s$^{-1}$. These
radii were set from the stacked radial profiles of the piled-up pointings. The WT pointing of
2024 uses a 20-pixel-radius circle (40 columns wide in 1D WT mode), and the background was taken
from an annulus of 40--70\,pixels. Spectra were obtained for 24 pointings (1, 16, 7 in 2015,
2021 and 2024). The 2021 XRT data were also analysed by \citet{MandalPal2023} and
\citet{Rai2023}; we use them for the calibration of the luminosity proxy and for a pulsed
fraction measured in the same way in every outburst (Section~\ref{sec:pfmethod}).

\section{Timing and torque analysis}
\label{sec:analysis}

\subsection{Local periods of 2008}
\label{sec:localP}

For each \textit{RXTE} pointing, a local period was obtained from a truncated Fourier regression
in the multi-harmonic least-squares family \citep{Baluev2009},
\begin{equation}
m(t;f)=a_0+a_1u+\sum_{k=1}^{H}\left[c_k\cos(2\pi kft)+s_k\sin(2\pi kft)\right],
\label{eq:harm}
\end{equation}
where $t$ is centred on the mean barycentric time of the pointing, $u$ is $t$ divided by the
span and $H=3$; the trial periods cover 9.20--9.36\,s. The formal errors from the inverse normal
matrix assume independent bins. The residuals are, however, correlated on time-scales of tens of
seconds, as expected from aperiodic variability and pulse-to-pulse changes of the profile, and
we therefore also computed cluster-robust (sandwich) errors from blocks of 32, 128 and 256\,s
within each contiguous run \citep{CameronMiller2015}. The ratio of these to the formal errors
has a median of 4.4 and ranges from 2.3 to 12 (Appendix~\ref{app:rxtediag}). In what follows, we
adopt the formal error multiplied by the largest of the three ratios, which gives period errors
of 0.18--4.2\,ms (median 0.33\,ms). The local periods (Table~\ref{tab:rxte}) change by less than
1\,ms (median) among five harmonic and weighting variants.

\subsection{Pulse arrival times and phase connection}
\label{sec:toas}

TOAs were measured from the barycentred light curves of Section~\ref{sec:rxte}. Each light curve
was first reduced by its running mean over one pulse period, which removes the slow aperiodic
variability. A template was built from the 64-bin profiles of the eight pointings with the
highest pulsed signal-to-noise ratio, folded at their local periods, aligned and averaged; its
phase zero was placed at the maximum of the fundamental. Every contiguous run of data was
divided into segments of about 300\,s (32 pulse cycles), and segments with less than 150\,s of
data were discarded. Each segment was folded at the local period of its pointing, and the phase
offset from the template was measured with the Fourier-domain method of \citet{Taylor1992} as
implemented in \textsc{stingray} \citep{Huppenkothen2019}. The TOA is the time of template phase
zero nearest the middle of the segment. Statistical errors were obtained from 300 Monte Carlo
realizations of every segment, with Gaussian noise of the archival bin errors added to the
rates. This gives 285 TOAs with errors of 7--1048\,ms (median 19\,ms).

The TOAs were connected in phase incrementally. Starting from the pointing 93426-01-07-01 in the
densest part of the campaign, we repeatedly added the pointing nearest in time to the connected
set, predicted its pulse phases with the current weighted least-squares model and assigned the
nearest integer pulse numbers. The model consists of the orbit (equation~\ref{eq:roemer}) and a
spin polynomial whose degree increases from 1 to 5 with the connected span; the orbital elements
were held at the period-domain values until the span reached 15\,d and were then fitted. The
predicted fractional phases of the added pointings did not exceed 0.17\,cycles. To test the
uniqueness of the numbering, we shifted, at each of the 39 gaps between consecutive pointings in
turn, all later pulse numbers by $\pm1$ and $\pm2$ cycles and refitted the full model with all
orbital elements free and a seventh-order spin polynomial. Every alternative increases $\chi^2$
by at least 1650 (Section~\ref{sec:res_timing}), so the pulse numbering is fixed in what
follows.

\subsection{Timing model}
\label{sec:model}

A barycentric TOA $t_i$ is related to the emission time $t_i^{\rm e}$ in the pulsar frame by the
R{\o}mer delay of the binary orbit,
\begin{equation}
t_i=t_i^{\rm e}+x\left[(\cos E-e)\sin\omega+\sqrt{1-e^2}\,\sin E\cos\omega\right],
\label{eq:roemer}
\end{equation}
where $x=a_{\rm x}\sin i/c$ is the projected semimajor axis in light-seconds, $e$ is the
eccentricity, $\omega$ is the longitude of periastron and $E$ is the eccentric anomaly, obtained
from Kepler's equation $E-e\sin E=2\pi(t^{\rm e}-T_{\rm p})/P_{\rm orb}$
\citep{BlandfordTeukolsky1976}. Instead of the epoch of periastron $T_{\rm p}$ we fit the epoch
$T_{\pi/2}=T_{\rm p}+(\pi/2-\omega)P_{\rm orb}/2\pi$ at which the mean longitude is $90^\circ$,
the parameter used by \citet{Tsygankov2016} and \citet{Malacaria2020}; for a circular orbit this
is the superior conjunction of the neutron star. Einstein and Shapiro delays are below 1\,ms and
are neglected. Equation~(\ref{eq:roemer}) is solved for $t_i^{\rm e}$ by iteration. The pulse
number of each TOA is modelled as
\begin{equation}
\begin{split}
N_i={}&\phi_0+\nu_0\Delta_i+\tfrac{1}{2}\dot\nu\Delta_i^2+\tfrac{1}{6}\ddot\nu\Delta_i^3
+\tfrac{1}{24}\dddot\nu\Delta_i^4\\
&+g(t_i)+n_i,\qquad \Delta_i=t_i^{\rm e}-T_{\rm ref},
\end{split}
\label{eq:spin}
\end{equation}
with $T_{\rm ref}={\rm MJD}\,54508$, i.e.\ a cubic polynomial in the spin frequency (quartic in
phase) for the smooth spin-up; Section~\ref{sec:res_timing} shows that the data prefer degree 3
in frequency (degree 4 in phase). The term $g(t)$ describes the timing noise that is common in
accreting pulsars \citep{Bildsten1997} as a Gaussian process with zero mean and the Mat\'ern-3/2
covariance
\begin{equation}
k(\Delta t)=\sigma_{\rm rn}^2\left(1+\frac{\sqrt3\,|\Delta t|}{\ell_{\rm rn}}\right)
\exp\left(-\frac{\sqrt3\,|\Delta t|}{\ell_{\rm rn}}\right)
\label{eq:matern}
\end{equation}
\citep{RasmussenWilliams2006}, with amplitude $\sigma_{\rm rn}$ (cycles) and time-scale
$\ell_{\rm rn}$. The white noise $n_i$ has variance
$\nu_0^2[\sigma_{{\rm stat},i}^2+J_0^2(R_i/100\,{\rm count\,s^{-1}})^{2\eta}]$, where $R_i$ is
the mean net count rate of the pointing; the second term is the excess pulse-to-pulse jitter,
which is larger at high count rates. The five spin coefficients enter equation~(\ref{eq:spin})
linearly and are marginalized analytically with flat priors, so that the likelihood is
\begin{equation}
\ln\mathcal{L}=-\tfrac12\left[\boldsymbol{r}^{\rm T}\mathbfsf{C}^{-1}\boldsymbol{r}+\ln\det\mathbfsf{C}
+\ln\det(\mathbfsf{A}^{\rm T}\mathbfsf{C}^{-1}\mathbfsf{A})\right]+{\rm const},
\label{eq:like}
\end{equation}
where $\mathbfsf{C}$ is the covariance matrix of $g+n$, $\mathbfsf{A}$ the design matrix of the
polynomial and $\boldsymbol{r}$ the residuals from the generalized least-squares polynomial. The
sampled parameters are $P_{\rm orb}$, $T_{\pi/2}$, $x$, $\sqrt e\cos\omega$,
$\sqrt e\sin\omega$, $\log_{10}\sigma_{\rm rn}$, $\log_{10}\ell_{\rm rn}$, $J_0$ and $\eta$,
with the uniform priors of Table~\ref{tab:priors}; the parametrization in $\sqrt e\cos\omega$
and $\sqrt e\sin\omega$ gives uniform priors on $e$ and $\omega$.

\begin{table}[htbp]
\centering
\caption{Prior distributions for the 2008 \textit{RXTE}/PCA timing of 2S~1553$-$542.}
\label{tab:priors}
\small
\begin{tabular}{ll}
\toprule
Parameter & Prior\\
\midrule
$P_{\rm orb}$ (d) & $\mathcal{U}(30.5,32.5)$\\
$T_{\pi/2}$ (MJD) & $\mathcal{U}(54484,54487)$\\
$x$ (lt-s) & $\mathcal{U}(190,215)$\\
$\sqrt e\cos\omega$, $\sqrt e\sin\omega$ & uniform, $e<0.3$\\
$\log_{10}\sigma_{\rm rn}$ (cycles) & $\mathcal{U}(-3,1)$\\
$\log_{10}\ell_{\rm rn}$ (d) & $\mathcal{U}(\log_{10}0.2,\log_{10}200)$\\
$J_0$ (s) & $\mathcal{U}(0,0.5)$\\
$\eta$ & $\mathcal{U}(-2,6)$\\
spin coefficients & flat (marginalized)\\
\bottomrule
\end{tabular}
\par\vspace{3pt}\noindent
\begin{minipage}{\textwidth}\footnotesize
\textit{Notes.} Uniform prior distributions $\mathcal{U}(a,b)$ between $a$ and $b$ adopted in
the Bayesian phase-coherent timing analysis of the 2008 \textit{RXTE}/PCA TOAs of 2S~1553$-$542.
Parameters comprise the five Keplerian orbital elements ($P_{\rm orb}$, $T_{\pi/2}$, projected
semimajor axis $x=a_{\rm x}\sin i/c$, and eccentricity components $\sqrt{e}\cos\omega$,
$\sqrt{e}\sin\omega$ bounded by $e<0.3$), Mat\'ern-3/2 Gaussian-process red-noise
hyperparameters ($\log_{10}\sigma_{\rm rn}$, $\log_{10}\ell_{\rm rn}$), white-noise jitter
parameters ($J_0$, $\eta$), and analytically marginalized flat-prior spin-frequency polynomial
coefficients. These uninformative priors ensure that all five orbital elements are constrained
solely by the 2008 \textit{RXTE} data.
\end{minipage}
\end{table}

\subsection{Bayesian sampling and convergence}
\label{sec:mcmc}

The posterior was sampled with the affine-invariant ensemble sampler \textsc{emcee}
\citep{GoodmanWeare2010,ForemanMackey2013} with 40 walkers initialized in a compact region
around the maximum a posteriori (MAP) solution and advanced for 12\,000 steps. Convergence was
assessed from the integrated autocorrelation time $\tau$ of each parameter, the mean acceptance
fraction, and the Gelman--Rubin statistic $\hat R$ computed with the walkers as chains
\citep{GelmanRubin1992}; because the walkers of an ensemble sampler are correlated, $\hat R$ is
used only as a supplementary convergence diagnostic. We discarded as burn-in the larger of 30
per cent of the chain and $5\tau_{\rm max}$, and required the chain to be longer than
$50\tau_{\rm max}$ \citep{ForemanMackey2013}. Each parameter is summarized by the median of its
marginal posterior, with the 16th and 84th percentiles as the $1\sigma$ limits. The spin
coefficients and their errors at the posterior median follow from the generalized least-squares
solution; their spread over 300 posterior samples is added to the conditional errors.

\subsection{Independent check with \texorpdfstring{{\normalsize PINT}}{PINT}}
\label{sec:pint_method}

To make sure that the orbit does not depend on the form of the noise model, we refitted the 285
TOAs with the pulsar-timing package \textsc{pint} (version 1.1.8; \citealp{Luo2021}). The TOAs
were given at the barycentre in TDB, with the pulse numbers of Section~\ref{sec:toas} and errors
that include the excess jitter of the baseline solution. The timing model was the BT binary
model \citep{BlandfordTeukolsky1976} with a cubic spin-frequency polynomial at the same
reference epoch; the solar Shapiro delay was switched off, because \texttt{faxbary} already
applies it. We made two fits. The first is a test of the implementation: both codes used white
noise only and the same weights, and we compared their weighted-least-squares (WLS) solutions.
In the second fit the Gaussian process was replaced by the power-law red-noise model of
\textsc{pint}, with 30 Fourier harmonics, and the parameters were fitted by generalized least
squares (GLS). The amplitude and spectral index of the red noise were chosen by maximizing the
\textsc{pint} likelihood on a grid and were then held fixed. This second fit therefore tests the
orbit against a different description of the timing noise and a different fitting method.

\subsection{Period-domain analysis and validation tests}
\label{sec:validation}

The 2008 orbital epoch differs from the backward extrapolations of the published 2015
ephemerides of \citet{Tsygankov2016}, \citet{Malacaria2020} and the GBM pulsar pages
\citep{GBM2S}. We assessed this discrepancy using three complementary tests.

\textit{Period domain.} The 40 local periods (Section~\ref{sec:localP}) were fitted with
$P_{\rm obs}(t)=P_{\rm sec}(t)\,[1+\dot D(t)]$, where $D(t)$ is the R{\o}mer delay of
equation~(\ref{eq:roemer}) and $P_{\rm sec}$ is a cubic polynomial. We fitted all orbital
elements by least squares and by MCMC (uniform priors, with a free white jitter added to the
period errors), and we held each published orbit fixed, propagated to 2008 with its own orbital
period, and refitted only the secular term, or the secular term and $T_{\pi/2}$. To see how the
choice of model affects the elements, we also fitted the local periods with the model of
\citet{PahariPal2012}, a circular orbit with a quadratic secular term, and with the other
combinations of a circular or eccentric orbit and a quadratic or cubic secular term.

\textit{Injection and recovery.} Synthetic TOAs were generated at the real epochs with (a) our
orbit and (b) the orbit of \citet{Malacaria2020} propagated to 2008, with the posterior-median
spin polynomial, a realization of the Mat\'ern-3/2 noise with the posterior-median
hyper-parameters and white noise. They were fitted with the likelihood of
equation~(\ref{eq:like}), starting from the other orbit, three times each.

\textit{An independent instrument.} The \textit{Swift}/XRT observation of 2008 January 24 lies
inside the \textit{RXTE} campaign. Its barycentric period (without binary correction) was
measured from the maximum of the $Z^2_2$ statistic \citep{Buccheri1983}, with the error from the
$\Delta Z^2_2=1$ range and from 100 bootstrap resamplings of the events, and compared with the
observed period predicted by the coherent solution and by the period-domain fits with each
orbit.

\subsection{Orbital epochs from the GBM frequencies}
\label{sec:gbmepochs}
For a trial orbit the intrinsic spin frequency at the epoch of a GBM detection is
\begin{equation}
\nu(t_k)=f_k\left\langle\frac{1+\dot D(t)}{1+\dot D_{\rm GBM}(t)}\right\rangle_k,
\label{eq:gbmcorr}
\end{equation}
where $f_k$ is the tabulated frequency, $D_{\rm GBM}$ is the delay of the GBM-page orbit used by
the monitor and the average is taken over the 4-d interval. For each outburst, we held the shape
of the orbit ($x$, $e$, $\omega$, $P_{\rm orb}$) fixed, modelled $\nu(t)$ as a polynomial whose
degree (6, 6 and 5 in 2015, 2021 and 2024) was chosen with the Bayesian information criterion,
added a free white jitter to the frequency errors, and computed the profile likelihood of
$T_{\pi/2}$ on a grid spanning $\pm8$\,d. The statistical error is the range with
$\Delta\ln\mathcal{L}=0.5$. The systematic error is the largest shift among the adjacent
polynomial degrees and among four alternative orbital shapes (our 2008 period-domain solution
and the solutions of \citealt{Tsygankov2016}, \citealt{Malacaria2020} and the GBM pages); it is
added in quadrature. A linear ephemeris $T_{\pi/2}(E)=T_0+EP_{\rm orb}$ was then fitted to the
epochs of the four outbursts by weighted least squares, with the orbit number $E$ counted from
the 2015 epoch. To see how well a single outburst constrains the orbit on its own, we also
fitted the GBM frequencies of 2015 and 2021 with all five elements free, for polynomial degrees
from 4--7, by least squares (a white jitter would have been added had $\chi^2$ exceeded the
number of degrees of freedom; this was not needed).

\subsection{Torque--luminosity relation}
\label{sec:torque_method}

Intrinsic spin frequencies were obtained from the GBM frequencies with
equation~(\ref{eq:gbmcorr}) and our orbit, and for 2008 from the 40 local periods,
$\nu=[1+\dot D(t)]/P_{\rm obs}$, with the coherent orbit. The spin evolution of each outburst
$j$ was modelled in integrated form,
\begin{equation}
\nu(t)=\nu_{0,j}+10^{-12}\,k\int_{t_{0,j}}^{t}\left[L_{37}(t')\right]^{\alpha}\,{\rm d}t',
\label{eq:torque}
\end{equation}
where $L_{37}$ is the BAT-based luminosity of Section~\ref{sec:bat} in units of
$10^{37}$\,erg\,s$^{-1}$ and $\nu_{0,j}$ enters linearly and is marginalized; GBM points compare
with the model averaged over their 4-d intervals. Since the orbital epoch of each GBM outburst
and the spin-up are correlated, the three GBM epochs were fitted together with the torque
parameters, with priors of $\pm0.6$\,d around the epochs of Section~\ref{sec:gbmepochs}. The
noise model combines the measurement errors with a white jitter for each instrument and an
Ornstein--Uhlenbeck (exponential) covariance $\sigma_{\rm r}^2\exp(-|t_i-t_j|/\tau_{\rm c})$
within each outburst, which describes correlated deviations of the spin evolution from the
luminosity proxy. We fitted a common power law ($k$ and $\alpha$ shared by all outbursts), power
laws with $\alpha=6/7$ and $\alpha=1$, separate power laws for every outburst, and the torque of
\citet{GhoshLamb1979} including its dependence on the fastness parameter,
$\dot\nu=1.58\times10^{-12}\mu_{30}^{2/7}n(\omega_{\rm s})R_6^{6/7}(M/{\rm M}_\odot)^{-3/7}I_{45}^{-1}L_{37}^{6/7}$\,Hz\,s$^{-1}$
with $\omega_{\rm s}=1.35\mu_{30}^{6/7}R_6^{-3/7}(M/{\rm M}_\odot)^{-2/7}L_{37}^{-3/7}P^{-1}$
and the analytic approximation of $n(\omega_{\rm s})$ given by \citet{GhoshLamb1979}, for
$M=1.4\,{\rm M}_\odot$, $R_6=1$ and $I_{45}=1$. Here the free parameters are $\mu_{30}$ and the
distance $d$. All models were sampled with \textsc{emcee} with 32--60 walkers. The chains of the
common and separate power laws and of the torque of \citet{GhoshLamb1979} have 8000--12\,000
steps, more than 24 times their longest autocorrelation time; the models with fixed $\alpha$,
which enter only through their maximum likelihood, were run for 4000 steps. The mean acceptance
fractions are 0.28--0.45. Models are compared through the maximum likelihood and the Bayesian
information criterion (BIC). As a check independent of the adopted torque law, we also computed
local spin-up rates from linear fits to three consecutive GBM frequencies (five consecutive
local frequencies for 2008).

\subsection{\textit{NICER} timing}
\label{sec:nicer_method}

The barycentred \textit{NICER} events of each campaign were divided into segments: one per
continuous snapshot, with snapshots longer than 300\,s split into segments of about 150\,s with
at least 300 events. A template, a Fourier series with six harmonics, was built from the folded
events of the campaign, and the phase offset of each segment from the template was measured by
unbinned maximum likelihood, with its error from the curvature of the log-likelihood (a
bootstrap of ten segments gives errors 0.9--1.3 times larger). The TOA is the time of template
phase zero nearest the middle of the segment; the median error is 37\,ms. The TOAs were
connected pointing by pointing, testing offsets of $-3$ to $+3$ cycles at each step. In the
final fits, shifting the pulse numbers of any one pointing by $\pm1$ or $\pm2$ cycles raises
$\chi^2$ by at least 61 (2021) and 376 (2024), so the numbering is unique.

The pulse phase is evaluated at the binary emission time with the orbital parameters held fixed:
the orbital shape ($x$, $e$ and $\omega$) is taken from our 2008 coherent solution, the orbital
period ($P_{\rm orb}$) from the 16-yr ephemeris, and the orbital epoch ($T_{\pi/2}$) from the
\textit{Fermi}/GBM measurement of the corresponding outburst (Section~\ref{sec:gbmepochs}). For
the spin, we compare three models: a quadratic phase ($\nu$, $\dot\nu$), a cubic phase (adding
$\ddot\nu$), and the torque-law shape, in which $\dot\nu(t)=A\,L_{37}(t)^{\alpha}$ follows the
BAT luminosity curve with $\alpha$ fixed at the joint value of the torque fit. The last model
has the same number of free parameters as the quadratic. A white phase jitter is added in
quadrature to the TOA errors and set so that $\chi^2$ equals the number of degrees of freedom.
The systematic errors from the orbit are the changes of the fitted parameters when $T_{\pi/2}$
is shifted by its error and $x$ by its total error. To measure the orbital epoch from
\textit{NICER} alone, we computed $\chi^2$ on a grid of $T_{\pi/2}$, refitting the spin model at
each value.

\subsection{Spectra and the luminosity proxy}
\label{sec:spec_method}

The torque relation requires only that the BAT rate be proportional to the accretion luminosity.
We tested this with the XRT, \textit{NICER} and \textit{NuSTAR} spectra
(Sections~\ref{sec:nustar}--\ref{sec:xrt}), which we fitted by forward folding through the
instrument responses with the W statistic \citep{Cash1979,Wachter1979}, i.e.\ the Poisson
likelihood of source and background counts, and photoelectric absorption
\citep[\textsc{tbabs};][]{Wilms2000}. The 0.5--10\,keV XRT spectra (0.7--10\,keV for WT and
\textit{NICER}) were fitted with an absorbed power law. The individual absorption columns are
consistent with a common value, $N_{\rm H}=(6.67\pm0.21)\times10^{22}$\,cm$^{-2}$ ($\chi^2=20$
for 17 degrees of freedom), and the unabsorbed fluxes were measured with $N_{\rm H}$ fixed at
this value; for the three \textit{NICER} spectra of 2024 with an acceptable fit the common value
is $(5.10\pm0.07)\times10^{22}$\,cm$^{-2}$. We fitted the unabsorbed 3--10\,keV flux of the
pointings with a BAT rate above $3\sigma$ and at least 150 counts as $F\propto R^{\gamma}$, with
errors in both variables, an intrinsic scatter and a bootstrap error on $\gamma$.

The \textit{NuSTAR} FPMA and FPMB spectra of 2024 (3--79\,keV) were fitted jointly with the
simultaneous \textit{NICER} spectrum (ObsID 7202030104; 0.7--10\,keV) with an absorbed negative
and positive power law with exponential cut-off \citep[NPEX;][]{Mihara1995,Makishima1999}, a
Gaussian absorption line for the cyclotron feature and a Gaussian iron line, with free
cross-normalizations, and the posterior was sampled with \textsc{emcee}. The fluxes of the
broad-band model calibrate the BAT rate of 2024: $K=F/R$ for a band. With the calibrations of
the other outbursts (2015: \citealt{Tsygankov2016}; 2021: the 3--30\,keV flux of
\citealt{Malacaria2022}, extended to 3--79\,keV with the shape of the 2024 model; 2008: the mean
of the three) and the bolometric correction of 2024, we repeated the joint torque fit with an
outburst-specific bolometric calibration (6000 steps, 29 times the longest autocorrelation
time).

\subsection{\textit{NuSTAR} timing and pulse profiles}
\label{sec:nustar_method}

For the \textit{NuSTAR} events of 2024, we wrote the local phase as
$\phi(t)=f\,x+\tfrac12\dot f x^2$ with $x=t-t_0$ and the reference $t_0=466032427.0286$\,s
(\textit{NuSTAR} mission time, MJDREF\,=\,55197.00076601852), the middle of the elapsed span.
Here $f$ and $\dot f$ are the apparent frequency and its derivative within the observation;
$\dot f$ contains the orbital acceleration as well as the spin-up. Candidate solutions in the
range 0.09--0.13\,Hz were found with a Fourier search and refined with an unbinned Poisson
likelihood \citep{Cash1979} of a positive Fourier-series profile model with four harmonics per
module, conditioned on the counts in eight time blocks and integrated over the live windows of
each module. Profiles were constructed for each module, for four equal quarters of the elapsed
span, and in the 3--10, 10--20, 20--40 and 40--79\,keV bands, as counts per live second in each
phase bin divided by the mean of the subset. The profiles include the background.

\subsection{Pulsed fraction}
\label{sec:pfmethod}

We use two measures of modulation,
\begin{equation}
\begin{split}
&{\rm PF}_{\rm ext}=\frac{I_{\max}-I_{\min}}{I_{\max}+I_{\min}},\qquad
S_k=\sum_{j=1}^{N}{\rm e}^{2\pi{\rm i}k\phi_j},\\
&{\rm PF}_{\rm rms}=\frac{1}{N}\left[2\sum_{k=1}^{2}\frac{|S_k|^2-N}{H_k^2}\right]^{1/2},
\end{split}
\label{eq:pf}
\end{equation}
where $N$ is the number of events, $|S_k|^2-N$ removes the noise bias of the $k$-th harmonic and
$H_k={\rm sinc}(k\,\delta t/P)$ deconvolves the frame time $\delta t$ of the XRT PC mode
(2.507\,s; $H_k=1$ in WT mode). Errors on PF$_{\rm rms}$ come from 500 bootstrap resamplings of
the events. The XRT values are corrected for the background measured in a source-free annulus
(Section~\ref{sec:res_prof}). The two measures need not agree: even for a noiseless sinusoid
${\rm PF}_{\rm rms}={\rm PF}_{\rm ext}/\sqrt2$.

To compare the outbursts with each other, we measured ${\rm PF}_{\rm rms}$ in the same way, in
0.5--10\,keV, for every XRT pointing of 2015, 2021 and 2024 with at least 150 source counts,
using the source regions of the spectra (Section~\ref{sec:xrt}) and subtracting the background
fraction of each pointing. The same was done for the \textit{NICER} pointings, with the 3C50
background in 2024. For 2021, no background estimate is available for \textit{NICER}, and we
assumed a background fraction of $0.11\pm0.09$, which spans the values of the 2024 pointings,
and added its uncertainty to the error. The 268-s \textit{NICER} pointing of 2024 (ObsID
7202030103), with 22 per cent background, was not used. Each pulsed fraction was paired with the
0.5--10\,keV luminosity of the same pointing from its spectral fit
(Section~\ref{sec:spec_method}).

\section{Results}
\label{sec:results}

\subsection{Phase-coherent timing of the 2008 outburst}
\label{sec:res_timing}

The 285 TOAs span MJD 54471.2--54545.1 (74\,d, or 2.4 orbital cycles) and are connected in phase
without ambiguity: shifting the pulse numbers by one cycle at any of the 39 gaps between
consecutive pointings, including the two gaps of 5.9 and 6.0\,d, increases $\chi^2$ by at least
1650 for the same number of parameters. The pulse numbering is therefore unique among the timing
models and cycle-count alternatives tested here.

\begin{figure}[htbp]
\centering
\includegraphics[width=\textwidth]{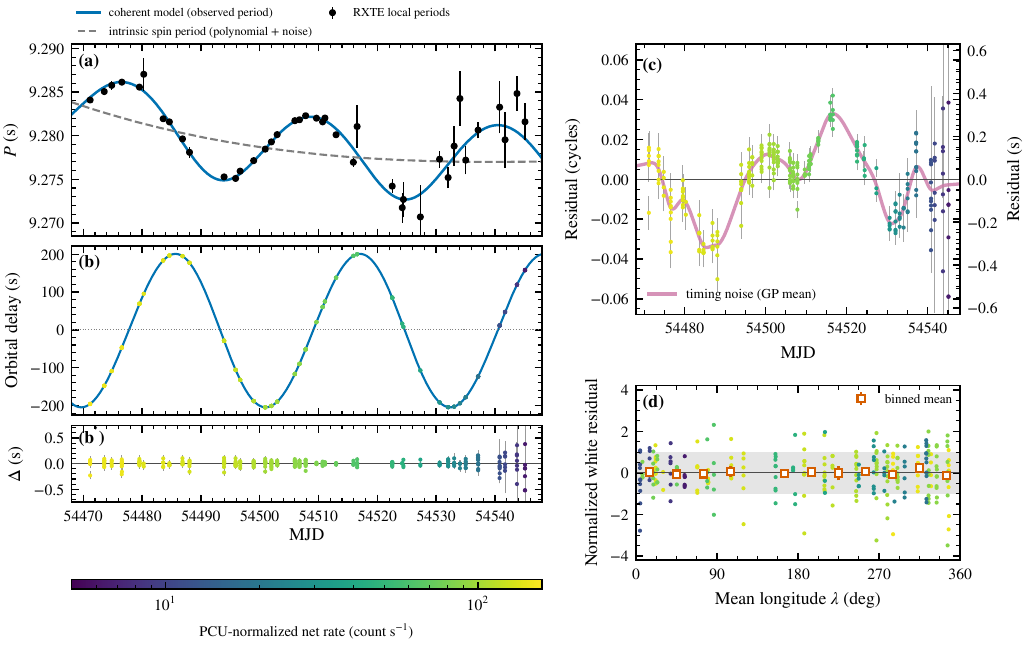}
\caption{Phase-coherent timing of 2S~1553$-$542 with the 2008 \textit{RXTE}/PCA data. (a) Local
pulse periods of the 40 pointings (black points) and the apparent period predicted by the
coherent solution (blue curve, with the lighter 68 per cent band from 150 posterior draws); the
dashed curve is the intrinsic spin period (cubic polynomial plus the derivative of the
Gaussian-process mean). (b) Orbital delay implied by the 285 TOAs (TOA minus the spin-model
emission time) compared with the Keplerian R{\o}mer delay curve. (b$'$) Differences from the
Keplerian curve with their white-noise errors. (c) Timing residuals relative to the spin
polynomial and orbit, in cycles (left axis) and seconds (right axis), with the Gaussian-process
mean curve. (d) Normalized white residuals versus mean longitude, with means in twelve phase
bins (open squares) and the $\pm1\sigma$ band (grey). TOA colours encode the PCU-normalized net
count rate of each pointing; panels (b)--(d) are conditional on the posterior-median spin and
noise model. This fit demonstrates that our Keplerian plus Gaussian-process model tracks all 285
TOAs across 2.4 orbital cycles with unit-variance white residuals.}
\label{fig:timing}
\end{figure}

\begin{figure}[htbp]
\centering
\includegraphics[width=0.94\textwidth]{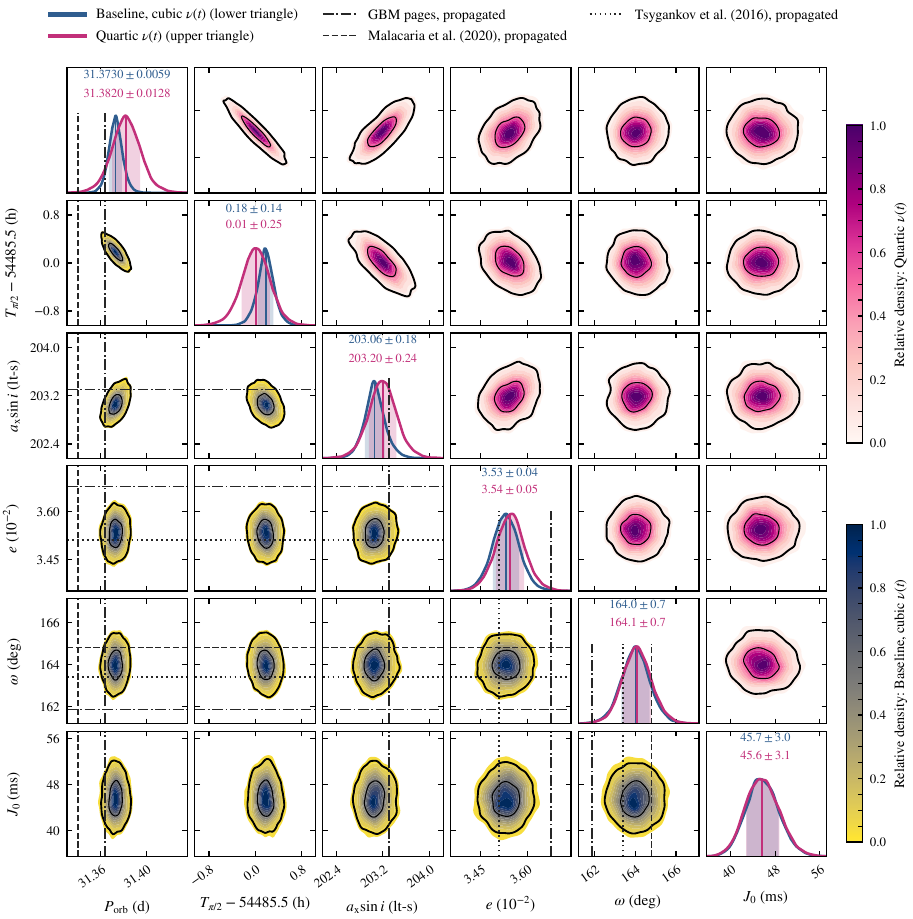}
\caption{Marginal posterior distributions of the five orbital elements of 2S~1553$-$542 from the
2008 \textit{RXTE}/PCA phase-coherent timing solution. Lower triangle: baseline model (cubic
polynomial in spin frequency, quartic in phase); upper triangle: quartic frequency polynomial
(quintic in phase), which adds one parameter without improving the fit
($\Delta\ln\mathcal{L}=-1.8$) and produces the largest model-dependent shift in $P_{\rm orb}$
(Section~\ref{sec:res_sys}). Thick and thin black contours enclose 86.5 and 39.3 per cent of the
probability (2D $2\sigma$ and $1\sigma$ levels), and colour shading represents posterior density
normalized to its peak. Diagonal panels show 1D marginals (normalized to unit peak) with medians
(vertical lines), shaded 68 per cent intervals, and quoted values. Vertical and horizontal
reference lines in the diagonal and lower panels mark published 2015 \textit{Fermi}/GBM
solutions propagated back to 2008: GBM pages (dash-dotted), \citet{Malacaria2020} (dashed), and
\citet{Tsygankov2016} (dotted), where within range. The compact, unimodal posteriors confirm
that the 2008 \textit{RXTE} data alone tightly constrain all five orbital elements and highlight
the epoch offset from extrapolated 2015 solutions.}
\label{fig:corner}
\end{figure}

The spin evolution during the outburst is not described by a quadratic polynomial in frequency
(cubic in phase) alone. With the noise model of Section~\ref{sec:model}, a cubic frequency
polynomial (quartic in phase) raises the maximum log-likelihood by 31 for one additional
parameter, whereas a quartic frequency polynomial gives no further improvement. We therefore
adopt the cubic frequency polynomial as the baseline. Table~\ref{tab:orbit} lists the posterior
parameter estimates, while Figs.~\ref{fig:timing} and \ref{fig:corner} present the timing
solution and marginal posteriors, respectively. All five Keplerian elements are measured from
the 2008 data alone, with uniform priors: $P_{\rm orb}=31.3730\pm0.0059\pm0.0090$\,d,
$T_{\pi/2}={\rm MJD}\,54485.5076\pm0.0060\pm0.0070$,
$a_{\rm x}\sin i=203.06\pm0.18\pm0.15$\,\mbox{lt-s}, $e=0.0353\pm0.0004\pm0.0001$ and
$\omega=164.0\pm0.7\pm0.1^\circ$, where the first error is statistical and the second is the
systematic error from the alternative timing models (Section~\ref{sec:res_sys}). The
corresponding mass function is
$f(M)=4\pi^2(a_{\rm x}\sin i)^3/(GP_{\rm orb}^2)=9.13\pm0.02\,{\rm M_\odot}$.

The orbital delays implied by the TOAs follow the Keplerian curve with a weighted
r.m.s.~deviation of 49\,ms (Fig.~\ref{fig:timing}b,b$'$), and the normalized white residuals do
not depend on orbital phase (Fig.~\ref{fig:timing}d): their means in twelve bins of mean
longitude lie within $\pm0.23$ of zero. After subtraction of the conditional Gaussian-process
mean, the white residuals give $\chi^2=248.8$ for 285 TOAs (with the effective degrees of
freedom reduced by the smooth GP term). The excess jitter is $J_0=45.7\pm3.0$\,ms at
100\,count\,s$^{-1}$ and increases with count rate as $R^{1.3}$. The red-noise term has
$\sigma_{\rm rn}=0.24^{+1.02}_{-0.20}$\,cycles on a time-scale
$\ell_{\rm rn}=40^{+80}_{-28}$\,d; these two hyper-parameters are strongly correlated
(correlation coefficient 0.99 between their logarithms) and describe, together with the
polynomial, the smooth torque variations during the outburst. The orbital elements are
essentially uncorrelated with them (absolute correlation coefficients $\le0.08$).

The chain of 40 walkers and 12\,000 steps has integrated autocorrelation times of 120--156
steps, so that it is more than 77 times longer than the largest of them; $\hat R\le1.015$ for
all parameters, and the mean acceptance fraction is 0.39. The marginal posteriors of the orbital
elements are close to Gaussian. The strongest correlation, between $P_{\rm orb}$ and $T_{\pi/2}$
(coefficient $-0.76$), arises because the reference epoch lies near the start of the data.

At $T_{\rm ref}={\rm MJD}\,54508$ the intrinsic spin frequency is
$\nu=0.10778172\pm0.00000008$\,Hz ($P=9.278011$\,s) and the spin-up rate is
$\dot\nu=(9.78\pm0.06)\times10^{-12}$\,Hz\,s$^{-1}$. These polynomial coefficients depend on the
degree of the polynomial and on the noise model, and we use them only to describe the spin
history (Section~\ref{sec:res_torque}), not as torque measurements.

The solution was checked with an independent timing package and noise model
(Section~\ref{sec:res_pint}), and its systematic errors are discussed in
Section~\ref{sec:res_sys}.

\begin{table}[htbp]
\centering
\caption{2008 \textit{RXTE}/PCA orbital solution of 2S~1553$-$542 and literature.}
\label{tab:orbit}
\scriptsize
\renewcommand{\arraystretch}{1.22}
\setlength{\tabcolsep}{3.5pt}
\begin{tabular}{lccccccc}
\toprule
Parameter & This work & stat & sys & \shortstack{\citeauthor{Tsygankov2016}\\(\citeyear{Tsygankov2016})} & \shortstack{\citeauthor{Malacaria2020}\\(\citeyear{Malacaria2020})} & GBM pages$^a$ & \shortstack{\citeauthor{PahariPal2012}\\(\citeyear{PahariPal2012})$^c$}\\
\midrule
$P_{\rm orb}$ (d) & 31.3730 & 0.0059 & 0.0090 & 31.303 $\pm$ 0.027 & 31.340 $\pm$ 0.010 & 31.3638 & 29.56 $\pm$ 0.53 \\
$T_{\pi/2}$ (MJD) & 54485.5076 & 0.0060 & 0.0070 & 54490.77 $\pm$ 2.24 & 54487.71 $\pm$ 0.83 & 54485.749 & 54488.38 $\pm$ 0.51 \\
$a_{\rm x}\sin i$ (lt-s) & 203.06 & 0.18 & 0.15 & 201.25 $\pm$ 0.84 & 201.48 $\pm$ 0.25 & 203.31 & 168 $\pm$ 18 \\
$e$ & 0.0353 & 0.0004 & 0.0001 & 0.0351 $\pm$ 0.0022 & 0.0376 $\pm$ 0.0009 & 0.0368 & 0 (fixed) \\
$\omega$ (deg) & 164.0 & 0.7 & 0.1 & 163.4 $\pm$ 3.5 & 164.8 $\pm$ 1.2 & 161.9 & -- \\
$f(M)$ (M$_\odot$) & 9.13 & 0.02 & -- & 8.93$^d$ & 8.94$^d$ & 9.17$^d$ & 5.3 $\pm$ 1.2 \\
\midrule
$\nu$ (Hz) & 0.10778172 & 0.00000008 & & & & & \\
$\dot\nu$ ($10^{-12}$ Hz s$^{-1}$) & 9.784 & 0.062 & & & & & \\
$\ddot\nu$ ($10^{-18}$ Hz s$^{-2}$) & $-4.72$ & 0.03 & & & & & \\
$\dddot\nu$ ($10^{-24}$ Hz s$^{-3}$) & 0.83 & 0.04 & & & & & \\
$\sigma_{\rm rn}$ (cycles) & $0.24^{+1.02}_{-0.20}$ & & & & & & \\
$\ell_{\rm rn}$ (d) & $40^{+80}_{-28}$ & & & & & & \\
$J_0$ (ms) & $45.7\pm3.0$ & & & & & & \\
$\eta$ & $1.35\pm0.29$ & & & & & & \\
TOAs; $\chi^2_{\rm white}$$^b$ & 285; 248.8 & & & & & & \\
\bottomrule
\end{tabular}
\par\vspace{3pt}\noindent
\begin{minipage}{\textwidth}\footnotesize
\textit{Notes.} Phase-coherent timing solution of 2S~1553$-$542 from the 285 \textit{RXTE}/PCA
TOAs of 2008 (cubic spin-frequency polynomial, Mat\'ern-3/2 timing noise, uniform priors),
compared with three 2015 \textit{Fermi}/GBM solutions and the earlier 2008 \textit{RXTE}
solution \citep{PahariPal2012}. Listed are the five Keplerian elements ($P_{\rm orb}$,
$T_{\pi/2}$, $a_{\rm x}\sin i$, $e$, $\omega$), mass function $f(M)$, spin polynomial ($\nu$,
$\dot\nu$, $\ddot\nu$, $\dddot\nu$), red-noise ($\sigma_{\rm rn}$, $\ell_{\rm rn}$) and jitter
($J_0$, $\eta$) parameters; `stat' is the larger 68 per cent half-width and `sys' the largest
shift among alternative timing models (Section~\ref{sec:res_sys}). For the 2015 solutions,
$T_{\pi/2}$ is propagated back by 83 orbits with each solution's own period. $^a$Preliminary
solution of the \textit{Fermi}/GBM Accreting Pulsars pages \citep{GBM2S}, without uncertainties.
$^b$White-noise residuals after subtraction of the Gaussian-process mean at the posterior
median; spin coefficients refer to $T_{\rm ref}={\rm MJD}\,54508$ and include the conditional
GLS uncertainty. $^c$Circular orbit fitted to 2008 \textit{RXTE} local periods with a quadratic
secular trend; $T_{\pi/2}$ is superior conjunction (equal to $T_{\pi/2}$ for $e=0$) and is not
propagated. $^d$Computed from the published $P_{\rm orb}$ and $a_{\rm x}\sin i$. This solution
delivers the first single-outburst phase-coherent measurement of all five orbital elements of
2S~1553$-$542, anchoring the 16-yr ephemeris.
\end{minipage}
\end{table}

\subsection{Independent check with \texorpdfstring{{\normalsize PINT}}{PINT}}
\label{sec:res_pint}

\begin{figure}[htbp]
\centering
\includegraphics[width=\textwidth]{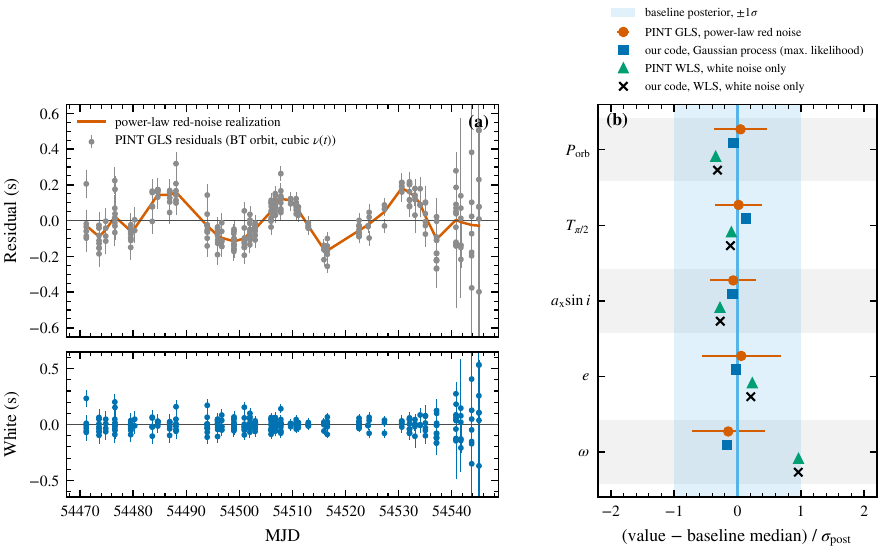}
\caption{Independent check of the 2008 \textit{RXTE}/PCA timing solution of 2S~1553$-$542 with
\textsc{pint}. (a) Upper panel: \textsc{pint} GLS residuals of the 285 TOAs (BT orbit and cubic
spin-frequency polynomial; grey points) and the maximum-likelihood realization of the power-law
red noise (orange curve). Lower panel: residuals after subtracting the red-noise realization;
error bars include the excess white-noise jitter. (b) Comparison of the five orbital elements
relative to our MCMC posterior median in units of our posterior width: \textsc{pint} GLS with
power-law red noise (circles with error bars), maximum-likelihood point of our Gaussian-process
model (squares), and white-noise WLS fits from \textsc{pint} (triangles) and our code (crosses),
with the blue band marking our 68 per cent posterior interval. Agreement within $0.15\sigma$
across all five elements independently validates both our orbital solution and our timing-noise
implementation.}
\label{fig:pint}
\end{figure}

The two fits of Section~\ref{sec:pint_method} are compared with our solution in
Table~\ref{tab:pint} and Fig.~\ref{fig:pint}. In the implementation test, with white noise only
and the same weights, \textsc{pint} and our code give the same orbital elements: the largest
difference is 0.37 of the formal WLS error and 0.03 of the posterior width of our solution, and
the two fits have the same $\chi^2$ (797.4 for 275 degrees of freedom). The value of
$\chi^2 = 797.4$ for 275 degrees of freedom indicates that a white-noise model alone is
inadequate. The residuals show low-frequency phase variations (Fig.~\ref{fig:pint}a), and the
white-noise fit shifts $\omega$ by approximately one posterior width.

With the power-law red-noise model, the maximum of the \textsc{pint} likelihood lies at a
spectral index of 2.4 and $\log_{10}A=-6.8$. The red-noise realization follows the residuals
closely, and after its subtraction the residuals are white (Fig.~\ref{fig:pint}a). The GLS
solution, $P_{\rm orb}=31.3733\pm0.0024$\,d, $T_{\pi/2}={\rm MJD}\,54485.5077\pm0.0022$,
$a_{\rm x}\sin i=203.04\pm0.06$\,\mbox{lt-s}, $e=0.0353\pm0.0003$ and
$\omega=163.9\pm0.4^\circ$, agrees with our posterior medians within 0.15 of their posterior
widths, and with the maximum-likelihood point of our Gaussian-process model within 0.11 of the
\textsc{pint} errors (Fig.~\ref{fig:pint}b). The \textsc{pint} errors are 1.6--2.8 times smaller
than ours because the red-noise parameters are held fixed in the GLS fit, whereas our MCMC
marginalizes over the noise parameters. The orbital parameters are consistent between the two
timing implementations and noise models considered here. The larger uncertainties from the MCMC
analysis account for marginalization over the noise parameters.

\begin{table}[htbp]
\centering
\caption{Independent \textsc{pint} check of the 2008 \textit{RXTE} orbit of 2S~1553$-$542.}
\label{tab:pint}
\footnotesize
\setlength{\tabcolsep}{4pt}
\begin{tabular}{lccccccc}
\toprule
& \multicolumn{4}{c}{Timing noise modelled} & \multicolumn{3}{c}{White noise only (implementation test)}\\
\cmidrule(lr){2-5}\cmidrule(lr){6-8}
Parameter & MCMC (GP) & GP max.\ lik. & \textsc{pint} GLS & $\Delta/\sigma_{\rm post}$ & Our WLS & \textsc{pint} WLS & $\Delta/\sigma_{\rm post}$\\
\midrule
$P_{\rm orb}$ (d) & 31.3730(59) & 31.3726 & 31.3733(24) & $+0.05$ & 31.37115(43) & 31.37099(44) & $+0.03$\\
$T_{\pi/2}-54485$ (MJD) & 0.5076(59) & 0.5083 & 0.5077(22) & $+0.02$ & 0.50691(32) & 0.50700(33) & $-0.01$\\
$a_{\rm x}\sin i$ (lt-s) & 203.06(17) & 203.04 & 203.04(6) & $-0.07$ & 203.009(6) & 203.009(6) & 0.00\\
$e$ & 0.0353(4) & 0.0353 & 0.0353(3) & $+0.06$ & 0.03540(5) & 0.03541(5) & $-0.02$\\
$\omega$ (deg) & 164.0(7) & 163.9 & 163.9(4) & $-0.15$ & 164.69(7) & 164.69(7) & 0.00\\
$\nu$ (Hz) & 0.10778172 & & 0.10778173 & & 0.107781727 & 0.107781726 & \\
$\dot\nu$ ($10^{-12}$\,Hz\,s$^{-1}$) & 9.784 & & 9.770 & & 9.7521 & 9.7517 & \\
Noise model & Mat\'ern-3/2 & Mat\'ern-3/2 & power law$^a$ & & white & white & \\
$\chi^2$ (dof) & -- & -- & 273.5 (275)$^b$ & & 797.4 (275) & 797.4 (275) & \\
\bottomrule
\end{tabular}
\par\vspace{3pt}\noindent
\begin{minipage}{\textwidth}\footnotesize
\textit{Notes.} Independent cross-check of the 2008 \textit{RXTE}/PCA timing solution of
2S~1553$-$542 using \textsc{pint}. Left columns compare fits with timing noise: our MCMC
posterior median (68 per cent half-width in parentheses), the maximum-likelihood point of the
same Mat\'ern-3/2 Gaussian-process model, and the \textsc{pint} GLS fit with a power-law
red-noise model. Right columns compare white-noise-only WLS fits with identical weights as an
implementation check. $\Delta/\sigma_{\rm post}$ is the offset from our posterior median (left)
or between the two WLS fits (right) in units of our posterior width; spin coefficients refer to
MJD\,54508. $^a$Spectral index 2.4 and $\log_{10}A=-6.8$ (\textsc{pint} convention), 30
harmonics, held fixed. $^b$Weighted by the TOA errors and red-noise covariance. Agreement within
$0.15\sigma$ across all five orbital elements confirms that our Bayesian timing code and noise
model are unbiased.
\end{minipage}
\end{table}

\subsection{Systematic errors of the orbit}
\label{sec:res_sys}

Table~\ref{tab:sys} lists the maximum-posterior solutions of the alternative timing models: a
quadratic and a quartic frequency polynomial (cubic and quintic in phase), a squared-exponential
kernel, a Mat\'ern-3/2 kernel restricted to $\ell_{\rm rn}<31$\,d (shorter than one orbit) or to
$\sigma_{\rm rn}<1$\,cycle and $\ell_{\rm rn}<60$\,d, and a white jitter independent of count
rate ($\eta=0$). The quadratic-frequency model is strongly disfavoured
($\Delta\ln\mathcal{L}=-31$) and is not used for the systematic error; among the others the
largest shifts are 0.0090\,d in $P_{\rm orb}$, 0.007\,d in $T_{\pi/2}$, 0.15\,\mbox{lt-s} in
$a_{\rm x}\sin i$, 0.0001 in $e$ and 0.1$^\circ$ in $\omega$. The rate-independent jitter is
also disfavoured ($\Delta\ln\mathcal{L}=-16.6$) but changes $T_{\pi/2}$ by only
$1\times10^{-4}$\,d. We add these in quadrature to the statistical errors. The barycentric times
are accurate to about 1\,ms (Section~\ref{sec:rxte}), far below the TOA errors, and template
mismatch caused by gradual changes in the pulse profile with luminosity can introduce a smooth
phase drift, which may be accommodated by the spin polynomial and Gaussian process.

\begin{table}[htbp]
\centering
\caption{Alternative 2008 \textit{RXTE}/PCA timing models of 2S~1553$-$542.}
\label{tab:sys}
\small
\begin{tabular}{lrccccc}
\toprule
Model & $\Delta\ln\mathcal{L}$ & $P_{\rm orb}$ (d) & $T_{\pi/2}-54485$ & $a_{\rm x}\sin i$ & $e$ & $\omega$ \\
\midrule
Baseline ($\nu$ cubic, Mat\'ern-3/2) & 0.0 & 31.3727 & 0.5083 & 203.04 & 0.0353 & 163.9 \\
$\nu$ quartic & $-1.8$ & 31.3817 & 0.5013 & 203.19 & 0.0354 & 164.0 \\
Squared-exponential kernel & 0.3 & 31.3723 & 0.5085 & 203.04 & 0.0353 & 163.8 \\
$\ell_{\rm rn}<31$\,d & 0.0 & 31.3727 & 0.5083 & 203.04 & 0.0353 & 163.9 \\
$\sigma_{\rm rn}<1$, $\ell_{\rm rn}<60$\,d & 0.0 & 31.3726 & 0.5083 & 203.04 & 0.0353 & 163.9 \\
$\eta=0$ & $-16.6$ & 31.3726 & 0.5084 & 203.04 & 0.0353 & 163.9 \\
$\nu$ quadratic & $-31.3$ & 31.3782 & 0.4752 & 202.90 & 0.0356 & 166.6 \\
\bottomrule
\end{tabular}
\par\vspace{3pt}\noindent
\begin{minipage}{\textwidth}\footnotesize
\textit{Notes.} Maximum-posterior Keplerian orbital elements ($P_{\rm orb}$, $T_{\pi/2}-54485$,
$a_{\rm x}\sin i$, $e$, $\omega$) of 2S~1553$-$542 from the 2008 \textit{RXTE}/PCA TOAs under
alternative spin-polynomial degrees (quadratic, cubic, quartic), Gaussian-process kernels
(Mat\'ern-3/2 vs.~squared-exponential), red-noise parameter bounds ($\ell_{\rm rn}$,
$\sigma_{\rm rn}$), and flux-independent jitter ($\eta=0$). $\Delta\ln\mathcal{L}$ is relative
to the baseline model (cubic frequency polynomial, Mat\'ern-3/2 kernel). These variants define
the model-dependent systematic uncertainties (`sys' in Table~\ref{tab:orbit}) and verify that
the orbital solution is insensitive to timing-noise assumptions.
\end{minipage}
\end{table}

\subsection{Validation of the 2008 orbital epoch}
\label{sec:res_valid}

\begin{figure}[htbp]
\centering
\includegraphics[width=\textwidth]{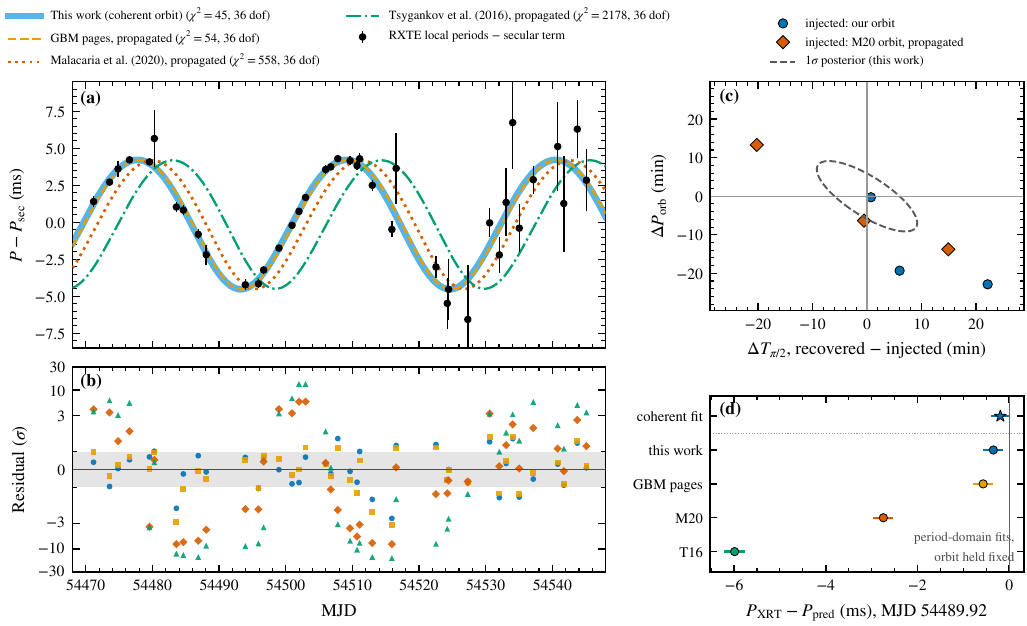}
\caption{Validation of the 2008 orbital epoch of 2S~1553$-$542 using \textit{RXTE}/PCA,
\textit{Fermi}/GBM, and \textit{Swift}/XRT data. (a) The 40 \textit{RXTE}/PCA local periods
minus the secular term of the period-domain fit with our orbit (black points), compared with the
Doppler curves of our coherent orbit (broad blue line) and of the 2015 \textit{Fermi}/GBM orbits
from the GBM pages (dashed), \citet{Malacaria2020}, and \citet{Tsygankov2016} propagated to
2008, each fitted with its own cubic secular term ($\chi^2$ in the legend; our curve and the
GBM-page curve differ by at most 0.21\,ms). (b) Normalized period residuals in units of the
period errors (symmetric logarithmic scale, linear within $\pm3\sigma$), coloured as in (a). (c)
Recovered minus injected $T_{\pi/2}$ and $P_{\rm orb}$ for synthetic TOAs generated with our
orbit (circles) and with the propagated \citet{Malacaria2020} orbit (diamonds), three noise
realizations each, with the dashed ellipse showing our $1\sigma$ posterior. (d) Independent
\textit{Swift}/XRT period of 2008 January 24 minus the period predicted by our coherent solution
(star) and by fixed-orbit period-domain fits (circles, colours as in a); error bars combine XRT
and model errors. Together, these period-domain, simulation, and \textit{Swift}/XRT tests
confirm the 2008 orbital epoch and rule out the large phase offsets of extrapolated 2015
ephemerides.}
\label{fig:valid}
\end{figure}

The 2008 epoch lies 2.2\,d before the epoch predicted by the ephemeris of \citet{Malacaria2020}
and 5.3\,d before that of \citet{Tsygankov2016}, i.e.\ 2.6 and 2.3 times the errors of their
predictions, whereas the GBM-page solution predicts an epoch 5.8\,h later than ours
(Table~\ref{tab:orbit}). The tests described in Section~\ref{sec:validation} recover the offset
using different analysis methods (Fig.~\ref{fig:valid}, Table~\ref{tab:valid}) and help explain
the earlier orbital solution derived from the same data.

(i) \textit{Period domain.} The 40 local periods alone, fitted with a cubic secular term and an
eccentric orbit with all elements free, give $T_{\pi/2}={\rm MJD}\,54485.43\pm0.17$ and
$P_{\rm orb}=31.23\pm0.37$\,d (MCMC with uniform priors and free jitter), consistent with the
coherent solution. When the shape of each published orbit is held fixed and only $T_{\pi/2}$ and
the secular term are fitted, the epoch is MJD\,54485.48--54485.51 ($\pm0.09$) in all three
cases: the local periods determine the 2008 epoch irrespective of the other elements. Held fixed
with their propagated epochs, the published orbits give $\chi^2=54$ (GBM pages), 558
\citep{Malacaria2020} and 2178 \citep{Tsygankov2016} for 36 degrees of freedom, against 45 for
our orbit. The Doppler curves of our orbit and of the GBM-page orbit differ by at most 0.21\,ms,
less than the median period error of 0.33\,ms, but the $\chi^2$ values still distinguish them
(Fig.~\ref{fig:valid}a,b).

(ii) \textit{Injection and recovery.} Synthetic TOAs generated with our orbit and fitted from
the propagated orbit of \citet{Malacaria2020}, and vice versa, recover the injected epochs to
within 22\,min and the injected orbital periods to within 23\,min (Fig.~\ref{fig:valid}c), with
a scatter comparable to our total 1$\sigma$ error of 13\,min, although each fit was started from
the other orbit, 2.2\,d away in epoch. The analysis would therefore have found an epoch near
that of \citet{Malacaria2020} had the data contained it.

(iii) \textit{An independent instrument.} The \textit{Swift}/XRT observation of 2008 January 24
gives a barycentric period $P=9.27623\pm0.00020$\,s at MJD 54489.92. The coherent solution
predicts 9.27643\,s at this time, a difference of $-0.19\pm0.20$\,ms ($1.0\sigma$). The
period-domain fits with the orbits of \citet{Malacaria2020} and \citet{Tsygankov2016} held fixed
predict 9.27898 and 9.28222\,s, which differ from the XRT period by 12 and 27 times the combined
error (Fig.~\ref{fig:valid}d).

(iv) \textit{The model of \citet{PahariPal2012}.} The same 40 local periods fitted with a
circular orbit and a quadratic secular term give $P_{\rm orb}=30.82\pm0.24$\,d,
$a_{\rm x}\sin i=194\pm4$\,\mbox{lt-s} and $T_{\pi/2}={\rm MJD}\,54485.62\pm0.12$ ($\chi^2=39.5$
for 34 degrees of freedom; Table~\ref{tab:pdvar}). The quadratic secular term absorbs part of
the Doppler curve: it shortens the orbital period by 0.54\,d (2.3$\sigma$) and reduces
$a_{\rm x}\sin i$ by about 9\,\mbox{lt-s} with respect to the coherent solution, in the same
direction as the published values. A cubic secular term removes most of this bias, while the
local periods constrain the eccentricity only weakly in all variants (the MCMC fit of (i) gives
$e=0.014^{+0.016}_{-0.010}$). The epoch, however, stays within 0.11\,d of the coherent value in
every variant. The epoch of superior conjunction of our orbit, MJD\,54485.84 (0.34\,d after
$T_{\pi/2}$), lies $2.54\pm0.51$\,d (5.0$\sigma$) before the epoch of \citet{PahariPal2012}.
Because their model applied to our local periods recovers our epoch, this difference must come
from the period measurements rather than from the model.

\begin{table}[htbp]
\centering
\caption{Period-domain fits to the 2008 \textit{RXTE}/PCA periods of 2S~1553$-$542.}
\label{tab:valid}
\small
\begin{tabular}{lcc}
\toprule
Fit & $T_{\pi/2}$ (MJD) & $P_{\rm orb}$ (d) \\
\midrule
Least squares, no priors & 54485.44 $\pm$ 0.17 & 31.21 $\pm$ 0.36 \\
MCMC, uniform priors & $54485.43\pm0.17$ & $31.23\pm0.37$ \\
Coherent timing (this work) & 54485.508 $\pm$ 0.009 & 31.3730 $\pm$ 0.0108 \\
\midrule
Orbit held fixed & $\chi^2_{\rm fix}$ (36 dof) & $T_{\pi/2}^{\rm fit}$ (MJD) \\
\midrule
This work (coherent) & 44.8 & -- \\
GBM pages & 53.9 & 54485.48 $\pm$ 0.09 \\
\citet{Malacaria2020} & 557.8 & 54485.51 $\pm$ 0.09 \\
\citet{Tsygankov2016} & 2178.2 & 54485.51 $\pm$ 0.09 \\
\bottomrule
\end{tabular}
\par\vspace{3pt}\noindent
\begin{minipage}{\textwidth}\footnotesize
\textit{Notes.} Period-domain fits to the 40 \textit{RXTE}/PCA local pulse periods of
2S~1553$-$542 in 2008 (cubic secular term and eccentric orbit). Top block compares free
least-squares and MCMC period-domain fits with our phase-coherent timing solution. Bottom block
lists $\chi^2_{\rm fix}$ (36 dof) when each orbit (with published 2015 \textit{Fermi}/GBM orbits
propagated back to 2008) is held fixed and only the secular spin term is refitted, along with
$T_{\pi/2}^{\rm fit}$ when the orbital epoch is also refitted. These fits independently confirm
our 2008 orbital epoch and rule out the large phase offsets implied by extrapolating earlier
2015 ephemerides.
\end{minipage}
\end{table}

\begin{table}[htbp]
\centering
\caption{Circular and eccentric period-domain fits of 2S~1553$-$542 (2008 \textit{RXTE}).}
\label{tab:pdvar}
\footnotesize
\setlength{\tabcolsep}{4.5pt}
\begin{tabular}{lcccccc}
\toprule
Orbit, secular term & $\chi^2$/dof & BIC & $P_{\rm orb}$ (d) & $T_{\pi/2}$ (MJD) & $a_{\rm x}\sin i$ (lt-s) & $e$\\
\midrule
Circular, quadratic$^a$ & 39.5/34 & 61.7 & 30.82 $\pm$ 0.24 & 54485.62 $\pm$ 0.12 & 194 $\pm$ 4 & 0 (fixed)\\
Eccentric, quadratic & 39.2/32 & 68.7 & 30.80 $\pm$ 0.24 & 54485.61 $\pm$ 0.13 & 192 $\pm$ 6 & 0.011\\
Circular, cubic & 37.5/33 & 63.3 & 31.20 $\pm$ 0.36 & 54485.44 $\pm$ 0.17 & 202 $\pm$ 7 & 0 (fixed)\\
Eccentric, cubic$^b$ & 37.0/31 & 70.2 & 31.21 $\pm$ 0.36 & 54485.44 $\pm$ 0.17 & 200 $\pm$ 8 & 0.014\\
\midrule
\citet{PahariPal2012} & -- & -- & 29.56 $\pm$ 0.53 & 54488.38 $\pm$ 0.51$^c$ & 168 $\pm$ 18 & 0 (fixed)\\
Coherent timing (this work) & -- & -- & 31.3730 $\pm$ 0.0108 & 54485.5076 $\pm$ 0.0092 & 203.06 $\pm$ 0.23 & 0.0353\\
\bottomrule
\end{tabular}
\par\vspace{3pt}\noindent
\begin{minipage}{\textwidth}\footnotesize
\textit{Notes.} Least-squares fits (formal errors) to the 40 \textit{RXTE}/PCA local pulse
periods of 2S~1553$-$542 in 2008 comparing circular versus eccentric orbits and quadratic versus
cubic secular spin trends, alongside the published 2008 solution \citep{PahariPal2012} and our
phase-coherent timing solution (total errors). Listed are $\chi^2$/dof, Bayesian information
criterion (BIC), $P_{\rm orb}$, $T_{\pi/2}$, $a_{\rm x}\sin i$, and $e$. $^a$Model
parameterization of \citet{PahariPal2012}. $^b$Period-domain fit of
Section~\ref{sec:validation}. $^c$Superior conjunction; that of our orbit is MJD\,54485.84. This
comparison shows that a quadratic secular trend biases $P_{\rm orb}$ and $a_{\rm x}\sin i$
downward, explaining the discrepancy with earlier 2008 orbital parameters.
\end{minipage}
\end{table}

\subsection{The orbital ephemeris from 2008 to 2024}
\label{sec:res_eph}

With the shape of the 2008 orbit held fixed, the GBM frequencies of 2015, 2021 and 2024 yield a
distinct profile-likelihood maximum for $T_{\pi/2}$ in each outburst. No secondary maximum lies
within $\Delta\ln\mathcal{L}=4.6$ (a likelihood ratio of 100) of the global one. The epochs are
listed in Table~\ref{tab:epochs}. Our 2015 epoch agrees with those of \citet{Malacaria2020} and
\citet{Tsygankov2016} within 0.3$\sigma$. With either our 2015 epoch or that of
\citet{Malacaria2020} ($T_{\pi/2}={\rm MJD}\,57088.927\pm0.004$), $N=83$ is the only cycle count
between 2008 and 2015 compatible with our 2008 coherent period: $N=82$ or 84 would require mean
periods of 31.749 or 30.993\,d, differing from it by more than $15\sigma$.

\begin{figure}[htbp]
\centering
\includegraphics[width=0.62\textwidth]{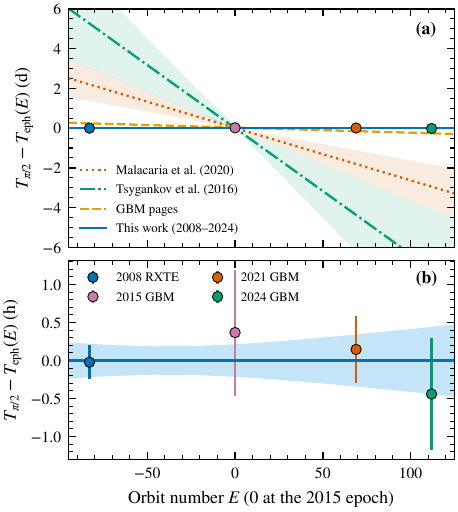}
\caption{Orbital epochs $T_{\pi/2}$ of 2S~1553$-$542 versus orbit number $E$ from 2008 to 2024.
(a) Measured epochs of the four outbursts (filled circles: \textit{RXTE}/PCA in 2008 and
\textit{Fermi}/GBM in 2015, 2021, and 2024) relative to our linear ephemeris
(equation~\ref{eq:eph}), compared with the published \textit{Fermi}/GBM ephemerides of
\citet{Malacaria2020} and \citet{Tsygankov2016} (lines with $1\sigma$ shaded bands) and of the
GBM pages. (b) Expanded view of the same four epochs in hours, with the $1\sigma$ uncertainty
band of our ephemeris. The sub-hour alignment across 195 orbits establishes a phase-connected
16-yr ephemeris with $\sim 100$-fold higher period precision than earlier single-outburst
solutions.}
\label{fig:eph}
\end{figure}

A linear ephemeris fitted to the four independently measured epochs is
\begin{equation}
\begin{split}
T_{\pi/2}(E)={}&{\rm MJD}\,(57088.9168\pm0.0089)\\
&+E\times(31.36636\pm0.00011)\,{\rm d},
\end{split}
\label{eq:eph}
\end{equation}
with $E$ counted from the 2015 epoch and $\chi^2=0.7$ for 2 degrees of freedom. Each epoch is
predicted by the other three within 0.05\,d. Changing the cycle count between 2008 and 2015 by
$\pm1$ raises $\chi^2$ to more than $10^4$. A constant orbital period derivative does not
improve the fit ($\dot P_{\rm orb}=(-1.8\pm2.2)\times10^{-7}$), so that
$|\dot P_{\rm orb}|<6.2\times10^{-7}$ ($2\sigma$). The epochs of all four outbursts are shown
relative to equation~(\ref{eq:eph}) in Fig.~\ref{fig:eph}, together with the published
ephemerides. Those of \citet{Malacaria2020} and \citet{Tsygankov2016} are based on the 2015
outburst alone; propagated over 112 orbits to 2024, they deviate from the 2024 GBM epoch by
$-2.9$ and $-7.1$\,d.

A single outburst constrains the orbital period much less well than its formal error suggests.
With all five elements free, the GBM frequencies of 2015 give $P_{\rm orb}$ between
31.34--31.44\,d for spin polynomials of degree 4--7, and those of 2021 give 31.36--31.44\,d,
whereas the formal errors of the individual fits are only 0.01--0.03 and 0.02--0.06\,d. The fit
of degree 5 to the 2015 data, with $P_{\rm orb}=31.340\pm0.012$\,d, $e=0.0377$ and
$\omega=164.6^\circ$, reproduces the period, eccentricity and longitude of periastron of
\citet{Malacaria2020}, but spin polynomials of neighbouring degree move the period by several
times its formal error. The projected semimajor axis is better determined:
202.9--205.3\,\mbox{lt-s} in 2015 and 202.3--205.5\,\mbox{lt-s} in 2021, consistent with our
2008 value and above the published 2015 values of 201.25--201.48\,\mbox{lt-s}.

For planning observations, we also give the epochs of periastron passage. With
$\omega=164.0\pm0.7^\circ$ from the 2008 solution, assumed constant, periastron follows the
epoch of mean longitude $90^\circ$ by $(\omega-90^\circ)P_{\rm orb}/360^\circ=6.45\pm0.06$\,d,
so that
\begin{equation}
\begin{split}
T_{\rm peri}(E)={}&{\rm MJD}\,(57095.365\pm0.063)\\
&+E\times(31.36636\pm0.00011)\,{\rm d}.
\end{split}
\label{eq:peri}
\end{equation}
Table~\ref{tab:pred} lists the 47 passages of 2027--2030 ($E=138\mbox{--}184$). Their
uncertainty, 0.07\,d, is dominated by that of $\omega$; the propagated error of
equation~(\ref{eq:eph}) is only 0.021--0.026\,d. A quadratic ephemeris with a free
orbital-period derivative shifts the predictions by at most 0.08\,d and raises their uncertainty
to 0.12\,d by the end of 2030. The extrapolation is supported by the leave-one-out test: each
measured epoch is predicted from the other three within 0.05\,d (0.7$\sigma$), including an
extrapolation by 83 orbits (of the 2008 epoch from the later ones), longer than the 72 orbits
from the 2024 epoch to the end of 2030. The epochs predict the orbital phase, not the occurrence
of outbursts: the four Type~II outbursts peaked at orbital phases 0.54, 0.65, 0.10 and 0.88
after periastron (2008--2024).

\begin{table}[htbp]
\centering
\caption{Measured orbital epochs $T_{\pi/2}$ of 2S~1553$-$542 from 2008 to 2024.}
\label{tab:epochs}
\small
\begin{tabular}{llrcccr}
\toprule
Outburst & Data & $E$ & $T_{\pi/2}$ (MJD) & stat (d) & sys (d) & O$-$C (h) \\
\midrule
2008 & \textit{RXTE} TOAs & $-83$ & 54485.5076 & 0.0060 & 0.0070 & 0.0 $\pm$ 0.2 \\
2015 & GBM frequencies & 0 & 57088.9321 & 0.0060 & 0.0340 & 0.4 $\pm$ 0.8 \\
2021 & GBM frequencies & 69 & 59253.2021 & 0.0040 & 0.0180 & 0.1 $\pm$ 0.4 \\
2024 & GBM frequencies & 112 & 60601.9313 & 0.0070 & 0.0300 & $-0.4$ $\pm$ 0.7 \\
2015 & \citet{Malacaria2020} & 0 & 57088.9270 & 0.0040 & -- & 0.2 \\
2015 & \citet{Tsygankov2016} & 0 & 57088.9210 & 0.0190 & -- & 0.1 \\
\bottomrule
\end{tabular}
\par\vspace{3pt}\noindent
\begin{minipage}{\textwidth}\footnotesize
\textit{Notes.} Epochs of mean longitude $90^\circ$ ($T_{\pi/2}$) of 2S~1553$-$542 measured
across all four outbursts from 2008 \textit{RXTE}/PCA TOAs and 2015, 2021, and 2024
\textit{Fermi}/GBM pulse frequencies, together with two published 2015 \textit{Fermi}/GBM
epochs. $E$ is the orbit number relative to the 2015 epoch ($E=0$); `stat' and `sys' are the
statistical and systematic uncertainties in days, and O$-$C is the residual (in hours) from the
linear ephemeris of equation~(\ref{eq:eph}). All four epochs agree within $0.4$\,h over 195
orbits, establishing a phase-connected 16-yr ephemeris with $P_{\rm orb}=31.36636\pm0.00011$\,d.
\end{minipage}
\end{table}

\subsection{Spin history and torque--luminosity relation, 2008--2024}
\label{sec:res_torque}

\begin{figure}[htbp]
\centering
\includegraphics[width=\textwidth]{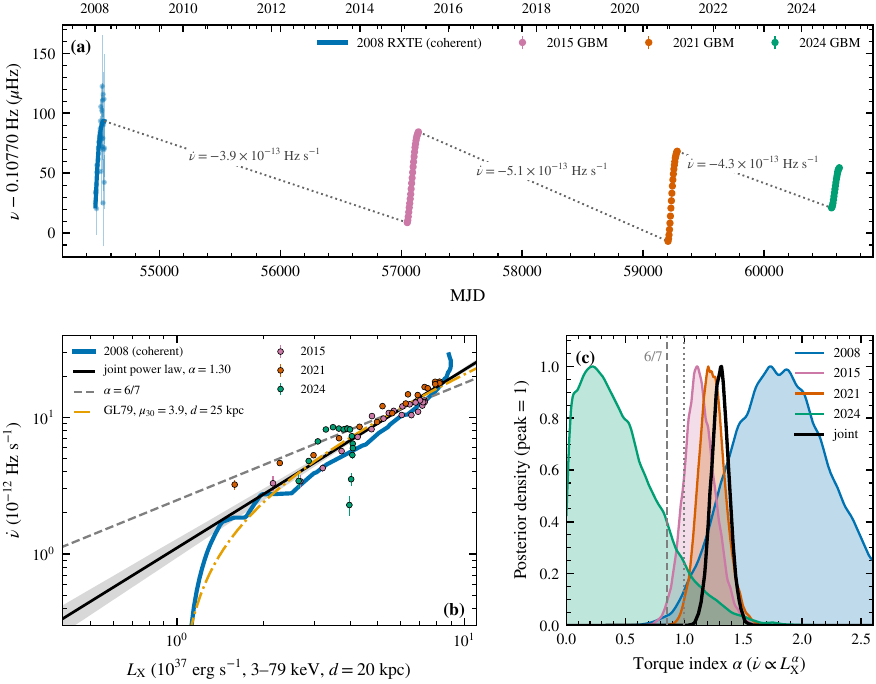}
\caption{Spin evolution and torque--luminosity relation of 2S~1553$-$542 from 2008 to 2024. (a)
Intrinsic spin frequency from 2008 \textit{RXTE}/PCA local frequencies and 2015, 2021, and 2024
\textit{Fermi}/GBM frequencies, all orbit-corrected with our 16-yr ephemeris; dotted lines
connect consecutive outbursts and are labelled with the mean quiescent spin-down rates. (b)
Spin-up rate $\dot\nu$ versus \textit{Swift}/BAT-calibrated luminosity (3--79\,keV,
$d=20$\,kpc): finite-difference rates from three consecutive GBM frequencies (five for 2008
\textit{RXTE}; only $>2\sigma$ points shown), our joint power-law fit with its 68 per cent band
(black line and shading), the fixed $\alpha=6/7$ law (grey dashed), and the fastness-dependent
\citet{GhoshLamb1979} torque model (orange dash-dotted). (c) Marginal posteriors of the torque
index $\alpha$ for individual outbursts and the joint fit, with vertical reference lines at
$\alpha=6/7$ and $\alpha=1$. This figure establishes that the spin-up rate scales as
$L_{\rm X}^{1.30\pm0.07}$, steeper than the canonical slow-rotator value $6/7$, while quiescent
spin-down nearly balances outburst spin-up over 16 yr.}
\label{fig:torque}
\end{figure}

Fig.~\ref{fig:torque}(a) shows the intrinsic spin frequency over the 16.7\,yr. The pulsar spun
up by 71, 76, 75 and 33\,$\mu$Hz during the \textit{RXTE} coverage of 2008 and the GBM coverage
of 2015, 2021 and 2024, respectively, and spun down between the outbursts at mean rates of
$-3.9$, $-5.1$ and $-4.3\times10^{-13}$\,Hz\,s$^{-1}$. Over the whole interval, the net rate is
only $6.1\times10^{-14}$\,Hz\,s$^{-1}$: the spin-up during the outbursts and the spin-down in
quiescence nearly cancel.

The spin-up rate rises more steeply with luminosity than the index $6/7$ of disc accretion onto
a slow rotator (Fig.~\ref{fig:torque}b, Table~\ref{tab:torque}). The joint fit of the four
outbursts with a common power law gives $\alpha=1.30\pm0.07$ and $k=1.11\pm0.16$
(equation~\ref{eq:torque}; $\dot\nu=k\times10^{-12}L_{37}^{\alpha}$\,Hz\,s$^{-1}$), and
$\alpha=6/7$ is disfavoured by $\Delta\ln\mathcal{L}=-18.1$ and $\alpha=1$ by $-9.0.$ Fitted
separately, the four outbursts give $\alpha=1.83\pm0.47$ (2008), $1.12\pm0.14$ (2015),
$1.23\pm0.11$ (2021) and $0.41^{+0.40}_{-0.27}$ (2024). The two outbursts with the best sampled
spin-up, 2015 and 2021, agree with each other and lie above $6/7$; the index of 2008 is less
precise, and that of 2024 is poorly constrained because its luminosity changed by less than a
factor of two during the GBM coverage and its BAT light curve is noisy. The separate fit
improves the likelihood by 14.6 for six more parameters; the BIC, which penalizes the extra
parameters, is lower by only 1.4, so the evidence for different relations in different outbursts
is weak; the largest departure from the joint index is that of 2024. A fit to the three GBM
outbursts alone gives $\alpha=1.28\pm0.08$, consistent with the joint value
(Fig.~\ref{fig:torque}c). The correlated-noise term has $\sigma_{\rm r}=16\times10^{-7}$\,Hz,
and its time-scale runs to the upper end of its prior range ($\tau_{\rm c}=53^{+5}_{-8}$\,d
against a limit of 60\,d), which is comparable to the GBM coverage of an outburst. The
deviations of the spin evolution from the luminosity proxy are therefore correlated over a whole
outburst, as expected if the ratio of the BAT rate to the accretion rate drifts slowly during an
outburst. Increasing the upper prior bound to 1000\,d gives $\alpha=1.29\pm0.08$, consistent
with the baseline estimate. Without the correlated-noise term, the white jitter of the GBM
frequencies would have to be $2.1\times10^{-6}$\,Hz, about 25 times their typical errors. The
orbital epochs of the GBM outbursts fitted together with the torque model agree with those of
Section~\ref{sec:res_eph} within 0.03\,d. The local spin-up rates from three consecutive
frequencies (Fig.~\ref{fig:torque}b) follow the same relation.

The fastness-dependent torque of \citet{GhoshLamb1979} provides a comparable fit to the power
law, with $\Delta\ln\mathcal{L}=-2.5$ for the same number of free parameters. Its steepening at
low luminosity requires $\mu_{30}=3.9\pm0.5$, and its normalization then places the source at
$d=25.1\pm0.5$\,kpc. Section~\ref{sec:res_lum} tests how these results depend on the luminosity
proxy.

\begin{table}[htbp]
\centering
\caption{Torque--luminosity model fits to the four outbursts of 2S~1553$-$542.}
\label{tab:torque}
\small
\renewcommand{\arraystretch}{1.1}
\begin{tabular}{lccr}
\toprule
Model & $\alpha$ & $k$ or ($\mu_{30}$, $d$) & $\Delta\ln\mathcal{L}$ \\
\midrule
Common power law & $1.30\pm0.07$ & $1.11\pm0.16$ & 0.0 \\
$\alpha=6/7$ & 6/7 & $2.48\pm0.05$ & $-18.1$ \\
$\alpha=1$ & 1 & $1.93\pm0.04$ & $-9.0$ \\
Separate, 2008 & $1.83\pm0.47$ & $0.37^{+0.52}_{-0.23}$ & 14.6 \\
Separate, 2015 & $1.12\pm0.14$ & $1.44\pm0.35$ &  \\
Separate, 2021 & $1.23\pm0.11$ & $1.38\pm0.31$ &  \\
Separate, 2024 & $0.41^{+0.40}_{-0.27}$ & $3.64\pm1.57$ &  \\
\citet{GhoshLamb1979} & -- & ($3.9\pm0.5$, $25.1\pm0.5$\,kpc) & $-2.5$ \\
Common, white noise only & $1.26\pm0.07$ & $1.20\pm0.16$ & $-73.5$ \\
\bottomrule
\end{tabular}
\par\vspace{3pt}\noindent
\begin{minipage}{\textwidth}\footnotesize
\textit{Notes.} Fits of the accretion torque--luminosity relation (equation~\ref{eq:torque},
$\dot\nu = k\,L_{37}^{\alpha}\times10^{-12}$\,Hz\,s$^{-1}$) to the intrinsic spin frequencies of
2S~1553$-$542 from 2008 \textit{RXTE}/PCA and 2015, 2021, and 2024 \textit{Fermi}/GBM data,
using the calibrated \textit{Swift}/BAT luminosity proxy (3--79\,keV, $d=20$\,kpc). Models
compare a common power law, fixed $\alpha=6/7$ and $\alpha=1$, separate outburst power laws, the
fastness-dependent \citet{GhoshLamb1979} model (fitted for magnetic dipole moment $\mu_{30}$ in
$10^{30}$\,G\,cm$^3$ and distance $d$), and a white-noise-only fit. All models except the last
include the Ornstein--Uhlenbeck (OU) noise term and GBM orbital epochs; $\Delta\ln\mathcal{L}$
is relative to the common power law, and uncertainties are 68 per cent intervals. The joint fit
yields $\alpha=1.30\pm0.07$ and disfavours the canonical slow-rotator value $\alpha=6/7$ by
$\Delta\ln\mathcal{L}=-18.1$.
\end{minipage}
\end{table}

\subsection{Calibration of the luminosity proxy}
\label{sec:res_lum}

\begin{figure}[htbp]
\centering
\includegraphics[width=\textwidth]{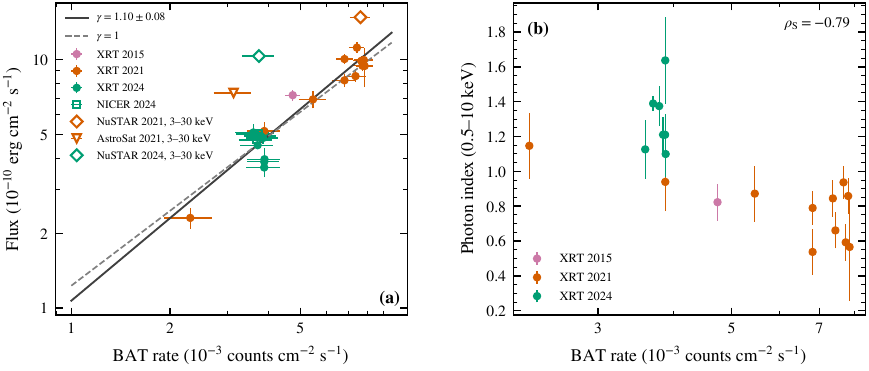}
\caption{Calibration and spectral test of the \textit{Swift}/BAT luminosity proxy for
2S~1553$-$542. (a) Unabsorbed 3--10\,keV flux versus smoothed 15--50\,keV \textit{Swift}/BAT
count rate for \textit{Swift}/XRT pointings in 2015, 2021, and 2024 (filled circles; $N_{\rm H}$
fixed at the common value) and \textit{NICER} pointings in 2024 (open squares), shown with the
fitted power law ($\gamma=1.10\pm0.08$, solid line) and linear proportionality ($\gamma=1$,
dashed line); open diamonds and the triangle mark 3--30\,keV fluxes from 2021 \textit{NuSTAR}
and \textit{AstroSat} \citep{Malacaria2022} and our 2024 \textit{NuSTAR} fit. (b) Absorbed
power-law photon index $\Gamma$ (0.5--10\,keV, common $N_{\rm H}$) of the same
\textit{Swift}/XRT pointings against BAT rate, with the Spearman rank correlation coefficient
$\rho_{\rm S}$. The near-linear flux scaling and weak spectral-slope trend confirm that the
\textit{Swift}/BAT rate reliably tracks the broadband luminosity across outbursts.}
\label{fig:lum}
\end{figure}

Fig.~\ref{fig:lum} compares the unabsorbed 3--10\,keV fluxes of the XRT and \textit{NICER}
pointings with the smoothed BAT rate; the fluxes are listed in Appendix~\ref{app:flux}. For the
19 XRT pointings with a significant BAT rate the flux scales as $F\propto R^{\gamma}$ with
$\gamma=1.10\pm0.08$ and an intrinsic scatter of 6 per cent; in 0.5--10\,keV,
$\gamma=0.91\pm0.09$. Within the soft band the BAT rate is therefore proportional to the flux
within the errors. The ratio of the 3--10\,keV flux to the BAT rate (mean and r.m.s.~scatter) is
$1.52\times10^{-7}$, $(1.27\pm0.13)\times10^{-7}$ and
$(1.17\pm0.16)\times10^{-7}$\,erg\,count$^{-1}$ in 2015 (one pointing), 2021 and 2024. The
broad-band flux follows the soft flux less closely: the ratio $F_{3-30}/F_{3-10}$ is
$1.62\pm0.08$ at the peak of the 2021 outburst and $1.95\pm0.18$ in its decay (the
\textit{NuSTAR} and \textit{AstroSat} fluxes of \citealt{Malacaria2022} with our XRT fluxes
interpolated to their dates; the cross-calibration of about 10 per cent between the two missions
is not included), and 2.07 in 2024.

The shape of the soft spectrum changes with the BAT rate (Fig.~\ref{fig:lum}b). With $N_{\rm H}$
fixed at the common value, the photon index of the 19 pointings is anticorrelated with the BAT
rate (Spearman $\rho=-0.79$, $p=5\times10^{-5}$): the spectrum is harder when the source is
brighter, as \citet{Rai2023} found for the XRT and \textit{NICER} spectra of 2021. At similar
BAT rates, the spectra of 2024 are softer than those of 2021 (photon indices of 1.10--1.64,
against 0.54--1.15 over the whole 2021 outburst). The spectral shape, and with it the conversion
from BAT rate to luminosity, therefore differs somewhat between outbursts, which is why we also
test outburst-specific calibrations below.

The joint \textit{NuSTAR} and \textit{NICER} spectrum of 2024 is described by the NPEX continuum
with a cyclotron line at $28.0\pm0.4$\,keV (the line improves the fit by $\Delta W=629$),
consistent with the 24--28\,keV of \citet{Zhu2026}, and an iron line; $W=1975$ for 1696 degrees
of freedom, with most of the excess from residuals of about 10 per cent in the \textit{NICER}
spectrum. The unabsorbed 3--79\,keV flux,
$(1.076\pm0.003)\times10^{-9}$\,erg\,cm$^{-2}$\,s$^{-1}$, agrees with the 3--70\,keV flux of
\citet{Zhu2026} within 1 per cent, and the 0.5--100\,keV flux is 1.20 times larger (1.22--1.25
for \textit{NuSTAR} alone with $N_{\rm H}$ fixed at the value of the joint fit or of the XRT
spectra). The 3--79\,keV calibrations of the BAT rate are $K=(2.14\pm0.10)\times10^{-7}$,
$(2.02\pm0.15)\times10^{-7}$ and $(2.88\pm0.33)\times10^{-7}$\,erg\,count$^{-1}$ for 2015, 2021
and 2024; their r.m.s.\ spread, 16 per cent, is larger than their individual errors. With the
calibration of 2024 the outburst peaked at $L_{\rm X}\approx5.4\times10^{37}$\,erg\,s$^{-1}$ in
3--79\,keV and $\approx6.4\times10^{37}$\,erg\,s$^{-1}$ in 0.5--100\,keV, compared with
$4.1\times10^{37}$\,erg\,s$^{-1}$ with the common calibration.

The inferred torque index remains consistent with the baseline estimate under the alternative
luminosity calibrations. If the bolometric luminosity is proportional to the 3--10\,keV flux,
$\alpha=\alpha_{\rm BAT}/\gamma=1.19\pm0.12$. With the outburst-specific bolometric calibration
the joint fit gives $\alpha=1.36\pm0.12$, with a posterior probability of $3\times10^{-5}$ for
$\alpha<6/7$, but its maximum likelihood is lower by $|\Delta\ln\mathcal{L}|=28$ than with the
common calibration; the spin evolution therefore prefers a common scaling, and we attribute the
spread of the single-epoch calibrations mainly to their systematic errors. With this
calibration, the fastness-dependent torque requires $\mu_{30}=3.8^{+0.7}_{-0.8}$ and gives
$d=22.7\pm0.7$\,kpc. In all cases, the index remains steeper than $6/7$.

\subsection{\textit{NICER} timing of 2021 and 2024}
\label{sec:res_nicer}

\begin{figure}[htbp]
\centering
\includegraphics[width=\textwidth]{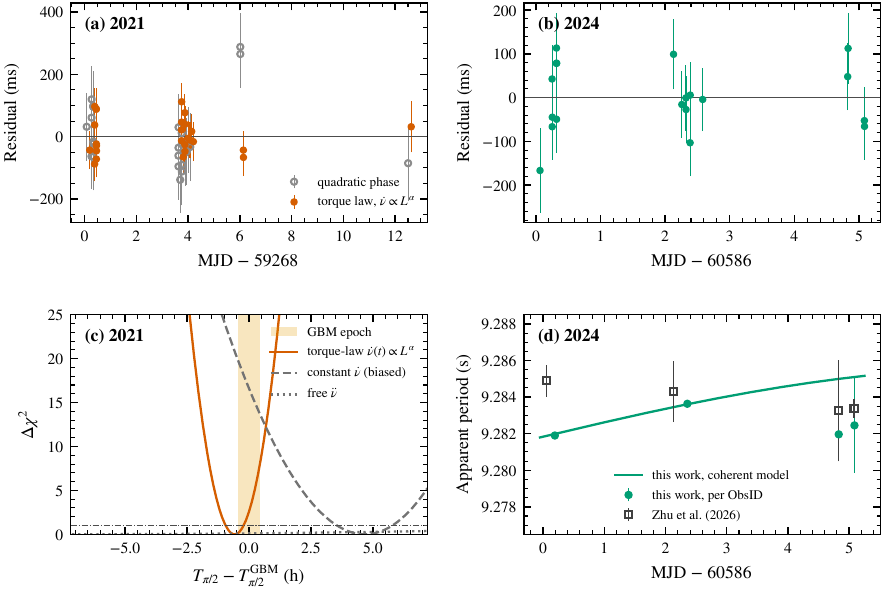}
\caption{\textit{NICER} (0.5--10\,keV) phase-coherent timing of 2S~1553$-$542 in 2021 and 2024.
(a) 2021 TOA residuals for a quadratic spin model (open grey points) and the torque-law shape
($\alpha=1.30$, filled points) with the orbit fixed at the \textit{Fermi}/GBM epoch; error bars
include the fitted phase jitter. (b) 2024 TOA residuals for the quadratic model. (c) Profile
$\Delta\chi^2$ of the 2021 TOAs versus $T_{\pi/2}$ relative to the \textit{Fermi}/GBM epoch for
the torque-law shape (solid curve), constant $\dot\nu$ (dashed), and free $\ddot\nu$ (dotted),
with the shaded vertical band marking the GBM epoch ($1\sigma$) and the dash-dotted line marking
$\Delta\chi^2=1$. (d) Apparent spin period in 2024: our coherent model prediction (line),
per-ObsID \textit{NICER} and \textit{NuSTAR} measurements (filled points), and published periods
of \citet{Zhu2026} (open squares). These fits independently confirm the torque-law deceleration
of spin-up during the 2021 decay and verify our 2024 orbital and spin ephemeris.}
\label{fig:nicer}
\end{figure}

Both \textit{NICER} campaigns are connected in phase with our orbit: 26 TOAs over 12.4\,d in
2021 and 19 over 5.0\,d in 2024 (Table~\ref{tab:nicer}, Fig.~\ref{fig:nicer}). In 2021, a
constant spin-up rate does not describe the phases: without jitter, the quadratic model gives
$\chi^2=186$ for 23 degrees of freedom, and even with the phase jitter of the quadratic model
included a cubic term improves $\chi^2$ by 17, with
$\ddot\nu=(-4.2\pm1.0)\times10^{-18}$\,Hz\,s$^{-2}$. The torque relation of
Section~\ref{sec:res_torque}, applied to the BAT light curve, predicts
$-5.4\times10^{-18}$\,Hz\,s$^{-2}$ for the declining luminosity, and the torque-law shape, with
as many free parameters as the quadratic model, gives $\chi^2=61$. Its spin-up rate at MJD
59271.6 is $\dot\nu=(5.46\pm0.04\pm0.29)\times10^{-12}$\,Hz\,s$^{-1}$ (statistical and orbital
errors), consistent with the GBM rate at the same time; the excess phase jitter is 47\,ms,
against 101\,ms for the quadratic model. In 2024, the 5-d campaign does not constrain
$\ddot\nu$, and \textit{NICER} gives $\dot\nu=(8.20\pm0.19\pm0.34)\times10^{-12}$\,Hz\,s$^{-1}$,
again consistent with GBM. In both outbursts the \textit{NICER} and GBM rates exceed the joint
torque law at the same epoch by 1.4 and $1.7\times10^{-12}$\,Hz\,s$^{-1}$, comparable to the
changes that the correlated-noise term allows over these windows (1.0 and
$1.6\times10^{-12}$\,Hz\,s$^{-1}$).

The 2021 pulse phases also constrain the orbital epoch (Fig.~\ref{fig:nicer}c). With the
torque-law shape, $T_{\pi/2}={\rm MJD}\,59253.178\pm0.014\pm0.007$ (statistical error, and the
change for $\alpha$ between 1.23 and 1.38), 1.0$\sigma$ from the GBM epoch. This value depends
on the spin model, because over 12\,d $\ddot\nu$ and $T_{\pi/2}$ are strongly correlated
($\mathrm{d}\ddot\nu/\mathrm{d}T_{\pi/2}=2.1\times10^{-17}$\,Hz\,s$^{-2}$ per day). With a
constant $\dot\nu$, the epoch moves by $+0.19$\,d (4$\sigma$ from GBM), because the curvature of
the orbital delay absorbs the missing $\ddot\nu$, and with $\ddot\nu$ free it is unconstrained
within $\pm0.4$\,d. A cubic model with a Gaussian prior on $\ddot\nu$, centred on the torque-law
prediction with a width of $10^{-18}$\,Hz\,s$^{-2}$ (the uncertainty of the measured
$\ddot\nu$), gives ${\rm MJD}\,59253.147\pm0.054$. We therefore adopt
$T_{\pi/2}={\rm MJD}\,59253.18\pm0.05$ from \textit{NICER}, 0.4$\sigma$ from the GBM epoch. The
\textit{NICER} epoch depends on the torque relation fitted jointly with the GBM epochs. Its
uncertainty is also approximately three times larger than that of the GBM epoch. We therefore
use the \textit{NICER} result as a consistency check and retain the ephemeris of
Section~\ref{sec:res_eph}. The 2024 campaign does not constrain the epoch within $\pm0.4$\,d.

The coherent solution gives the apparent period at any time of the 2024 campaign
(Fig.~\ref{fig:nicer}d). The \textit{NICER} periods of \citet{Zhu2026} for ObsIDs 7202030102 and
7202030103 agree with it within 0.6$\sigma$, but those of 7202030101 and 7202030104 differ by
3.3$\sigma$ and 3.4$\sigma$. For 7202030101 our own measurement from the same events,
$9.28188\pm0.00003$\,s, agrees with the coherent solution ($9.28188$\,s); for the 342-s pointing
7202030104, the attainable uncertainty is 2.6\,ms, five times the quoted error. The first-look
period of 7202030101 reported by \citet{Mandal2024ATelNICER}, 9.2823(1)\,s, is 0.42\,ms
(4.0$\sigma$) longer than our value from the same pointing, whereas their unabsorbed
0.5--10\,keV flux, $(6.0\pm0.4)\times10^{-10}$\,erg\,cm$^{-2}$\,s$^{-1}$ (90 per cent
confidence), agrees with ours, $(6.45\pm0.05)\times10^{-10}$\,erg\,cm$^{-2}$\,s$^{-1}$, within
1.8$\sigma$ despite the different spectral models. At the epoch of the \textit{AstroSat}/LAXPC
observation of 2021 (MJD 59268.2) the simultaneous \textit{NICER} pointing gives an intrinsic
period of 9.279559\,s (quadratic model) or 9.279588\,s (torque-law shape), 69--98\,$\mu$s longer
than the LAXPC value of $9.279490\pm0.000008$\,s \citep{Malacaria2022}. The two agree to about
$10^{-5}$; the difference corresponds to a change of the adopted orbital epoch by 0.11--0.16\,d
($\mathrm{d}P/\mathrm{d}T_{\pi/2}=0.62$\,ms\,d$^{-1}$).

\begin{table}[htbp]
\centering
\caption{\textit{NICER} phase-coherent timing of 2S~1553$-$542 in 2021 and 2024.}
\label{tab:nicer}
\small
\setlength{\tabcolsep}{4pt}
\begin{tabular}{lcc}
\toprule
& 2021 & 2024\\
\midrule
ObsIDs; TOAs; span (d) & 5; 26; 12.4 & 4; 19; 5.0\\
$t_{\rm ref}$ (MJD) & 59271.6 & 60588.3\\
$\nu(t_{\rm ref})$ (Hz) & $0.10776524(13)$ & $0.10773818(26)$\\
$\nu$, GBM (Hz) & $0.10776521(7)$ & $0.10773816(4)$\\
$\dot\nu$, \textit{NICER} ($10^{-12}$\,Hz\,s$^{-1}$) & $5.46\pm0.04\pm0.29$ & $8.20\pm0.19\pm0.34$\\
$\dot\nu$, GBM ($10^{-12}$\,Hz\,s$^{-1}$) & $5.28\pm0.12$ & $8.42\pm0.07$\\
$\dot\nu$, torque law ($10^{-12}$\,Hz\,s$^{-1}$) & $4.07\pm0.27$ & $6.51\pm0.26$\\
$\ddot\nu$, cubic fit ($10^{-18}$\,Hz\,s$^{-2}$) & $-4.2\pm1.0$ & $3\pm18$\\
$\ddot\nu$, torque law ($10^{-18}$\,Hz\,s$^{-2}$) & $-5.4$ & $0.9$\\
$\chi^2$ without jitter: Q / C / T & 186 / 55 / 61 & 57 / 56 / 57\\
Phase jitter, T (ms) & 47 & 67\\
$T_{\pi/2}$, \textit{NICER} (MJD) & $59253.18\pm0.05$ & not constrained\\
$T_{\pi/2}$, GBM (MJD) & $59253.202\pm0.018$ & $60601.931\pm0.031$\\
\bottomrule
\end{tabular}
\par\vspace{3pt}\noindent
\begin{minipage}{\textwidth}\footnotesize
\textit{Notes.} Phase-coherent \textit{NICER} (0.5--10\,keV) timing of 2S~1553$-$542 in 2021 and
2024 with the orbit fixed at the \textit{Fermi}/GBM epoch, compared with polynomial fits to
orbit-corrected \textit{Fermi}/GBM frequencies at $t_{\mathrm{ref}}$ and the joint torque-law
predictions (68 per cent intervals). Listed are the ObsID/TOA counts and time span,
$\nu(t_{\rm ref})$ and $\dot\nu$ for the torque-law shape (T; $\alpha=1.30$; $\nu$ errors
include the orbital systematic and the second $\dot\nu$ error is the orbital systematic),
$\ddot\nu$, unjittered $\chi^2$ for quadratic (Q), cubic (C), and torque-law (T) models, fitted
phase jitter, and fitted vs.~GBM $T_{\pi/2}$ (the 2021 \textit{NICER} epoch includes the
dependence on $\ddot\nu$). The 2021 \textit{NICER} TOAs independently confirm the predicted
deceleration of spin-up ($\ddot\nu<0$) as the outburst decays.
\end{minipage}
\end{table}

\subsection{Pulse profiles and pulsed fraction}
\label{sec:res_prof}

\textit{2008.} The 2--60\,keV profile is dominated by a single peak in all \textit{RXTE}
pointings (Fig.~\ref{fig:gallery}). The two-harmonic r.m.s.~pulsed fraction of the net light
curves is 0.52 on average and ranges from 0.23 to 0.55; it is correlated with luminosity
(Spearman $\rho=0.70$, $p=4\times10^{-7}$), so that the pulsations become weaker as the flux
declines, consistent with the decreasing pulsed fraction reported by \citet{PahariPal2012}.

\begin{figure}[htbp]
\centering
\includegraphics[width=\textwidth]{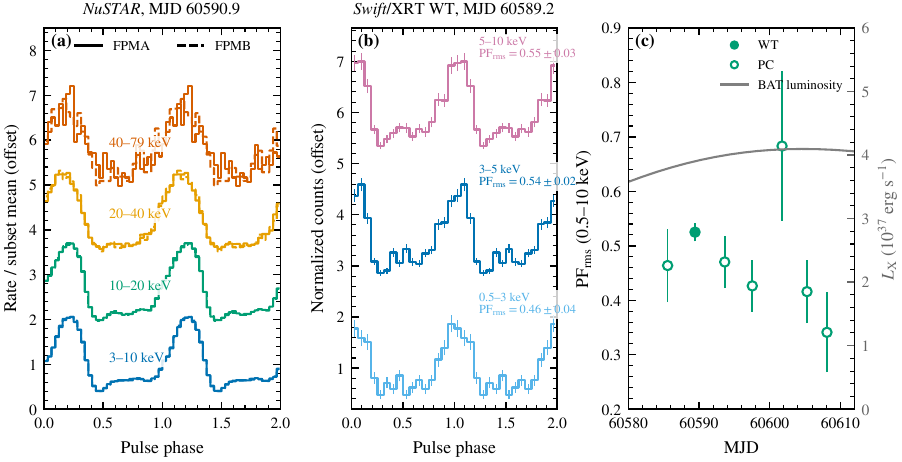}
\caption{Energy-resolved pulse profiles and pulsed fraction of 2S~1553$-$542 during the 2024
outburst. (a) \textit{NuSTAR} FPMA (solid) and FPMB (dashed) pulse profiles in 3--10, 10--20,
20--40, and 40--79\,keV (counts per live second divided by the mean, background included,
vertically offset for clarity) on a common phase grid. (b) \textit{Swift}/XRT windowed-timing
(WT) profiles on MJD 60589.2 in 0.5--3, 3--5, and 5--10\,keV (offset). Two pulse cycles are
shown in (a) and (b). (c) Two-harmonic r.m.s.~pulsed fraction of the 2024 \textit{Swift}/XRT
pointings (0.5--10\,keV, background-corrected; filled: WT mode, open: PC mode) versus time, with
the \textit{Swift}/BAT-based luminosity (3--79\,keV) on the right axis. These panels reveal how
the pulse simplifies from soft to hard X-rays while the soft pulsed fraction tracks the outburst
flux.}
\label{fig:prof2024}
\end{figure}

\textit{2024, NuSTAR.} The strongest local solution of the \textit{NuSTAR} observation has an
apparent period of 9.2850\,s. Our orbit and the GBM spin frequency of 2024 predict an apparent
period of 9.2850\,s at the middle of the observation, consistent with the period of 9.285022\,s
reported by \citet{Zhu2026} for the same data; the difference from the intrinsic GBM period is
the Doppler shift of the orbital motion (factor 1.000369). Both modules show a broad peak near
phases 0.1--0.3 and a minimum near 0.45 (Fig.~\ref{fig:prof2024}). The post-minimum shoulder is
less prominent relative to the main peak in 20--40\,keV than in 3--10\,keV, and the 40--79\,keV
profiles have larger bin-to-bin variations and module differences. The profiles of the four
quarters of the observation retain the same broad structure. The half-span timing diagnostics of
this observation are given in Appendix~\ref{app:nustar}.

\textit{2024, Swift/XRT.} The seven XRT pointings of 2024 cover MJD 60585.5--60608.1, i.e.\ the
peak and early decline of the outburst. Folded with the orbit-corrected GBM frequency history,
every pointing shows a single broad peak (Fig.~\ref{fig:prof2024}). The WT pointing of MJD
60589.2 gives ${\rm PF}_{\rm rms}=0.53\pm0.02$ in 0.5--10\,keV and $0.46\pm0.04$, $0.54\pm0.02$
and $0.55\pm0.03$ in the 0.5--3, 3--5 and 5--10\,keV bands. The softest and hardest bands differ
by 1.9$\sigma$, so that below 10\,keV the pulsed fraction is consistent with being independent
of energy. The PC pointings give ${\rm PF}_{\rm rms}=0.34$--$0.68$ after frame-time
deconvolution. These values are similar to the \textit{NuSTAR} pulsed fractions of above 60 per
cent in the extrema definition \citep{Zhu2026}, given that
${\rm PF}_{\rm rms}\approx{\rm PF}_{\rm ext}/\sqrt2$ for a quasi-sinusoidal profile.

\begin{figure}[htbp]
\centering
\includegraphics[width=\textwidth]{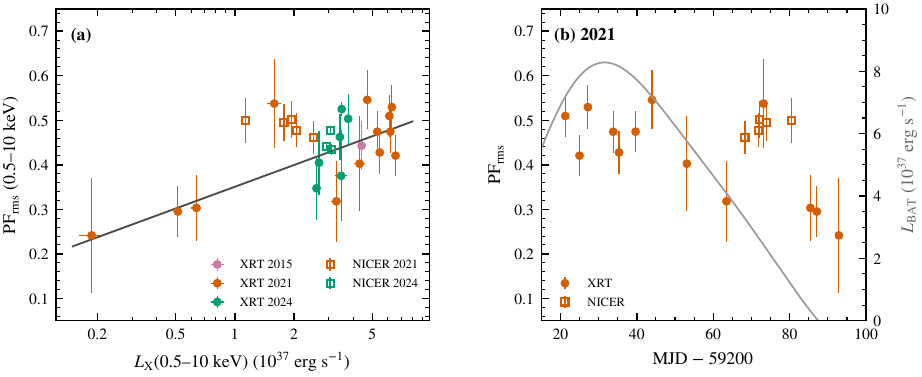}
\caption{Soft-band (0.5--10\,keV) pulsed fraction ${\rm PF}_{\rm rms}$ of 2S~1553$-$542 measured
uniformly across the 2015, 2021, and 2024 outbursts. (a) ${\rm PF}_{\rm rms}$ versus pointed
0.5--10\,keV luminosity ($d=20$\,kpc) for \textit{Swift}/XRT (filled circles) and \textit{NICER}
(open squares), with the weighted linear fit in $\log L_{\rm X}$ to the \textit{Swift}/XRT
photon-counting (PC) pointings (solid line). (b) Evolution of ${\rm PF}_{\rm rms}$ during the
2021 outburst versus time, overlaid with the \textit{Swift}/BAT luminosity proxy (3--79\,keV;
grey curve, right axis). The consistent positive correlation with luminosity across outbursts
points to luminosity-dependent changes in the accretion-column beaming geometry.}
\label{fig:pfsoft}
\end{figure}

\textit{Soft-band pulsed fraction across outbursts.} Using the estimator defined in
Section~\ref{sec:pfmethod}, we obtain 0.5--10\,keV pulsed fractions of 0.24--0.55 for the XRT
observations. The pulsed fraction increases with luminosity over
$L_{\rm X}=(\mbox{0.19--6.6})\times10^{37}$\,erg\,s$^{-1}$ (Fig.~\ref{fig:pfsoft}a). A straight
line in $\log L_{\rm X}$ has a slope of $0.16\pm0.04$ per decade ($\Delta\chi^2=15$ against a
constant; Spearman $\rho=0.60$, $p=0.006$, for the 19 pointings in photon-counting mode), and
the 13 pointings of 2021 alone give the same slope, $0.16\pm0.04$. In the decay of 2021 the
pulsed fraction falls from about 0.5 near the peak to 0.24--0.30 at
$L_{\rm X}=(\mbox{0.2--0.6})\times10^{37}$\,erg\,s$^{-1}$ (Fig.~\ref{fig:pfsoft}b). The
\textit{NICER} values, 0.46--0.50 in 2021 and 0.43--0.48 in 2024, lie within the scatter of the
XRT values at similar luminosities, but they cover only a narrow range of luminosity, the 2021
values depend on the assumed background, and we do not use them in the fit. This is the same
behaviour as in 2008, when the 2--60\,keV pulsed fraction of the \textit{RXTE} pointings also
rose with luminosity, and it extends it to an order of magnitude lower luminosity and to a
second energy band. Because the bands differ, only the sense of the trend, not the values, can
be compared between \textit{RXTE} and XRT.

\textit{Across outbursts.} Fig.~\ref{fig:gallery} (Appendix~\ref{app:gallery}) shows the pulse
profiles of all 75 pointings used in this work: 40 with \textit{RXTE}/PCA, 25 with
\textit{Swift}/XRT (one in 2008, one in 2015, 16 in 2021 and seven in 2024), nine with
\textit{NICER} and the \textit{NuSTAR} observation of 2024, each folded with the local period or
the timing model of its outburst. In all four outbursts, the profile is dominated by one peak
per cycle. In 2008, the peak broadens and the modulation weakens as the flux declines, as the
pulsed fractions of Table~\ref{tab:rxte} show. The profiles of the different instruments cover
different energy bands and, except for \textit{RXTE}, include the background, so their shapes
and amplitudes are not directly comparable. Published profiles and pulsed fractions of 2015 and
2021 \citep{Tsygankov2016, Malacaria2022} also use different bands, background treatments and
pulsed-fraction definitions.

\subsection{Comparison with published measurements}
\label{sec:res_lit}

Table~\ref{tab:lit} compares our timing model with the published spin periods and spin-up rates
of all four outbursts, evaluated at the epochs of the published measurements, and our 2024
\textit{NuSTAR} and \textit{NICER} results with the published ones. Where the same quantity is
measured, the values agree, with the exceptions noted below. In 2008, the spin period and
spin-up rate of \citet{PahariPal2012} agree with our coherent solution within 0.9 and
0.3$\sigma$, although their orbit differs from ours (Section~\ref{sec:res_valid}). In 2015, the
intrinsic period of \citet{Tsygankov2016} at the \textit{NuSTAR} epoch agrees with our value
within 8\,$\mu$s (or within 1.6$\sigma$ if their orbit is used to correct our model), and their
local spin-up rate with our GBM spin model within 0.6$\sigma$. In 2021, the mean spin-up rate
between the \textit{NuSTAR} and \textit{AstroSat} epochs implied by the two periods of
\citet{Malacaria2022} is within 3 per cent of ours, and the apparent \textit{NuSTAR} period of
\citet{MandalPal2023} lies within the range that our model predicts over the observation. In
2024 the GBM frequency of \citet{Jenke2024ATel} is reproduced by the GBM frequency history;
their early estimate of the spin-up rate, about $1.2\times10^{-11}$\,Hz\,s$^{-1}$, is higher
than the rate of $(9.1\pm0.5)\times10^{-12}$\,Hz\,s$^{-1}$ that the complete 2024 GBM data give
at the same date in the same orbital frame, and the rate drops further, to
$(8.63\pm0.06)\times10^{-12}$\,Hz\,s$^{-1}$, when our orbit is used. The \textit{NuSTAR} period,
line energy and flux of 2024 agree with those of \citet{Mandal2024ATelNuSTAR} and
\citet{Zhu2026}; for the published flux of $1\times10^{-9}$\,erg\,cm$^{-2}$\,s$^{-1}$
\citet{Mandal2024ATelNuSTAR} quoted $L_{\rm X}\approx4.8\times10^{37}$\,erg\,s$^{-1}$ at
20\,kpc, and our 3--79\,keV flux gives $5.1\times10^{37}$\,erg\,s$^{-1}$. The only significant
differences are the single-snapshot \textit{NICER} periods of 2024 reported by
\citet{Mandal2024ATelNICER} and \citet{Zhu2026} (Section~\ref{sec:res_nicer}).

\begin{table}[htbp]
\centering
\caption{Comparison of our 2S~1553$-$542 results with published measurements.}
\label{tab:lit}
\footnotesize
\renewcommand{\arraystretch}{1.12}
\begin{tabular}{lllccc}
\toprule
Outburst & Reference & Quantity & Published & This work & $|\Delta|/\sigma$\\
\midrule
2008 & \citet{PahariPal2012} & $P_{\rm int}$ (s), MJD 54473.54 & 9.2829(3) & 9.28264 & 0.9\\
&  & $\dot\nu$ ($10^{-11}$\,Hz\,s$^{-1}$) & 2.9(10) & 2.69 & 0.3\\
\midrule
2015 & \citet{Tsygankov2016} & $P_{\rm int}$ (s), MJD 57115.48 & 9.27880(3) & 9.278792(8) & 0.2\\
&  & $\dot\nu$ ($10^{-12}$\,Hz\,s$^{-1}$) & 8.7(10) & 9.38(9) & 0.6\\
\midrule
2021 & \citet{Malacaria2022}$^a$ & $\langle\dot\nu\rangle$ ($10^{-11}$\,Hz\,s$^{-1}$) & 1.144 & 1.176 & --\\
& \citet{MandalPal2023} & $P_{\rm app}$ (s), \textit{NuSTAR} & 9.2822(1) & 9.2820--9.2823$^b$ & --\\
& \citet{Malacaria2022} & $P_{\rm int}$ (s), LAXPC & 9.279490(8) & 9.279588$^f$ & --\\
\midrule
2024 & \citet{Jenke2024ATel} & $\nu$ (mHz), MJD 60582$^c$ & 107.7354(1) & 107.73548(11) & --\\
&  & $\dot\nu$ ($10^{-12}$\,Hz\,s$^{-1}$)$^c$ & $\approx$12 & 9.1(5) & --\\
& \citet{Mandal2024ATelNICER} & $P_{\rm app}$ (s), 7202030101 & 9.2823(1) & 9.28188(3) & 4.0\\
&  & $F_{0.5-10}$ ($10^{-10}$\,erg\,cm$^{-2}$\,s$^{-1}$) & 6.0(4)$^d$ & 6.45(5) & 1.8\\
& \citet{Mandal2024ATelNuSTAR} & $P_{\rm app}$ (s), \textit{NuSTAR} & 9.2850 & 9.2850 & --\\
&  & $E_{\rm cyc}$ (keV) & 27.6(6)$^d$ & 27.96$^{+0.40}_{-0.37}$ & 0.7\\
& \citet{Zhu2026} & $P_{\rm app}$ (s), \textit{NuSTAR} & 9.285022(1) & 9.2850 & --\\
&  & $E_{\rm cyc}$ (keV) & 27.95(34) & 27.96$^{+0.40}_{-0.37}$ & 0.0\\
&  & $F_{3-79}$ ($10^{-9}$\,erg\,cm$^{-2}$\,s$^{-1}$) & 1.064$^e$ & $1.076\pm0.003$ & --\\
\bottomrule
\end{tabular}
\par\vspace{3pt}\noindent
\begin{minipage}{\textwidth}\footnotesize
\textit{Notes.} Comparison of our timing model and spectral fits of 2S~1553$-$542 with published
measurements across 2008--2024. $P_{\rm int}$ is the intrinsic (orbit-corrected) and
$P_{\rm app}$ the apparent (barycentric) spin period; $\dot\nu$ is the spin-up rate,
$E_{\rm cyc}$ the cyclotron line centroid energy, and $F$ the X-ray flux. Our values come from
the 2008 \textit{RXTE}/PCA coherent solution, orbit-corrected \textit{Fermi}/GBM polynomial fits
(2015, 2021, 2024), \textit{NICER} timing and $Z^2$ search (2024), and \textit{NuSTAR} timing
and spectral fits (2024). Errors in parentheses refer to the last digits; $|\Delta|/\sigma$ is
shown where identical quantities have errors on both sides. $^a$Mean rate between MJD 59236.9
and 59268.2 from two periods corrected with \citet{Malacaria2020}; ours is the mean of the GBM
spin model over the same interval. $^b$Our apparent period at the start of the observation and
0.33\,d later (published epoch not stated). $^c$GBM frequencies corrected with the GBM-pages
orbit as in the ATel; with our orbit $\nu=107.73352$\,mHz and
$\dot\nu=(8.63\pm0.06)\times10^{-12}$\,Hz\,s$^{-1}$. $^d$90 per cent confidence, converted to
$1\sigma$ for $|\Delta|/\sigma$. $^e$3--70\,keV band. $^f$From \textit{NICER} timing (torque-law
shape; Section~\ref{sec:res_nicer}). This cross-check confirms consistency across four outbursts
and five observatories while isolating a $4\sigma$ offset in one 2024 \textit{NICER} ATel
period.
\end{minipage}
\end{table}

\section{Discussion}
\label{sec:discussion}

We have followed the Be/X-ray pulsar 2S~1553$-$542 through its four outbursts of 2008, 2015,
2021 and 2024 with \textit{RXTE}, \textit{Fermi}/GBM, \textit{NICER}, \textit{Swift} and
\textit{NuSTAR}. In this section, we discuss what the new timing solution adds to the earlier
studies, how far it can be trusted, what the spin-up of the pulsar tells us about the accretion
torque and the distance, and what the pulsed fraction and the 2024 outburst add to the picture.
We try throughout to keep apart what is measured and what follows only within a model.

\subsection{The orbit of 2S~1553\texorpdfstring{$-$}{-}542}
\label{sec:disc_orbit}

\textit{What phase-coherent timing adds.} The local pulse periods of 2008 have uncertainties of
0.2--4\,ms, while the orbital motion changes the observed period by at most 4.4\,ms. The local
periods constrain the orbital epoch and the amplitude of the Doppler modulation, but provide
only a weak constraint on eccentricity, $e=0.014^{+0.016}_{-0.010}$. Phase-coherent timing
substantially improves the eccentricity measurement. The orbital delays implied by the pulse
arrival times follow the Keplerian curve, whose amplitude is about 203\,s, with an
r.m.s.\ deviation of only 49\,ms, and they determine all five Keplerian elements from a single
outburst, without informative priors. Compared with the earlier analysis of the same
\textit{RXTE} data \citep{PahariPal2012}, the 2008 epoch is now 55 times and $a_{\rm x}\sin i$
77 times more precise. Compared with the solutions from the 2015 GBM data, the eccentricity is
2.0--5.0 times and the longitude of periastron 1.7--4.9 times more precise, and the orbital
period of the long-term ephemeris, $P_{\rm orb}=31.36636\pm0.00011$\,d, is 99 and 267 times more
precise than those of \citet{Malacaria2020} and \citet{Tsygankov2016}.

\textit{Where we agree with earlier work.} Our eccentricity and longitude of periastron agree
with those of \citet{Tsygankov2016} within 0.1 and 0.2$\sigma$, and our longitude of periastron
with that of \citet{Malacaria2020} within 0.6$\sigma$. The eccentricity of \citet{Malacaria2020}
is higher than ours by 2.3$\sigma$. The 2015 orbital epochs of both studies agree with ours
(Section~\ref{sec:res_eph}), so the disagreement in 2008 does not come from the epochs
themselves.

\textit{Why the earlier extrapolations miss the 2008 epoch.} The disagreement comes from the
orbital periods measured within one outburst, which are less reliable than their formal errors
suggest. Over two or three orbital cycles, the intrinsic spin evolution is partly degenerate
with the orbital Doppler modulation. Higher-order spin polynomials can absorb part of the
orbital signal, making the inferred orbital period sensitive to the adopted spin model. In 2008,
a quadratic instead of a cubic spin-frequency polynomial changes $P_{\rm orb}$ by 0.006\,d. With
the GBM data of 2015 and 2021 alone, and all elements free, the period moves between
31.34--31.44 and 31.36--31.44\,d for spin polynomials of neighbouring degree, several times the
formal errors of the individual fits (Section~\ref{sec:res_eph}). One of these fits reproduces
the orbital period reported by \citet{Malacaria2020}, demonstrating its consistency with the
data for that choice of spin model. The epochs, by contrast, change by only a few hundredths of
a day between spin models. Once the cycle count between the outbursts is fixed, the epochs of
2008, 2015, 2021 and 2024 connect into a single ephemeris whose period is set by the 16-yr
baseline rather than by the spin model of any one outburst. This period predicts each epoch from
the other three, and the \textit{NICER} phases of 2021, obtained with a different instrument and
method, give an epoch within 0.4$\sigma$ of the GBM epoch (Section~\ref{sec:res_nicer}).
Propagated back with this period instead of their own, the 2015 epochs of \citet{Malacaria2020}
and \citet{Tsygankov2016} fall 0.011 and 0.005\,d from our 2008 epoch.

\textit{The projected semimajor axis.} Our 2008 value,
$a_{\rm x}\sin i=203.06\pm0.23$\,\mbox{lt-s}, agrees with the GBM-page solution but exceeds the
published 2015 values by 1.6--1.8\,\mbox{lt-s}, which is 4.6$\sigma$ for \citet{Malacaria2020}
and 2.1$\sigma$ for \citet{Tsygankov2016}. A genuine change of $a_{\rm x}\sin i$ between 2008
and 2015, for example through precession of an orbit inclined to the spin of the Be star, is not
needed to explain this. When we fit the public GBM frequencies of 2015 and 2021 ourselves with
all elements free, we obtain 202.9--205.3 and 202.3--205.5\,\mbox{lt-s}, close to our 2008
value. The lower published values therefore seem to reflect the details of the spin model or of
the frequency measurements in those analyses rather than a change of the orbit.

\textit{The earlier \textit{RXTE} solution.} \citet{PahariPal2012} derived
$P_{\rm orb}=29.56\pm0.53$\,d and $a_{\rm x}\sin i=168\pm18$\,\mbox{lt-s} from the same 2008
data, which differ from our values by 3.4 and 1.9 times their errors. Part of the difference
comes from the model. A circular orbit with a quadratic secular term, fitted to our local
periods, gives a period 0.54\,d shorter and $a_{\rm x}\sin i$ about 9\,\mbox{lt-s} smaller than
the coherent solution, in the direction of the published values, because the quadratic term
absorbs part of the Doppler curve (Table~\ref{tab:pdvar}). The same model, however, places the
epoch within 0.11\,d of ours, whereas their epoch of superior conjunction lies $2.54\pm0.51$\,d
after that of our orbit. The remaining discrepancy may arise from differences in the local
period measurements or their analysis procedures. Their spin period and spin-up rate at the
start of the campaign agree with our coherent solution (Table~\ref{tab:lit}), so the spin
measurements of the two analyses are consistent and the differences are confined to the orbit.
Phase-coherent timing substantially reduces the degeneracy between orbital motion and spin
evolution that limited the period-domain analysis.

\textit{How robust is the solution?} The two timing implementations yield consistent orbital
elements when identical data and noise models are used. Two independent timing codes give the
same elements to a few hundredths of the posterior width when they use the same data and noise
model, and a different noise model (power-law red noise in \textsc{pint}) and fitting method
(generalized least squares) shift them by at most 0.15 of the posterior width
(Section~\ref{sec:res_pint}). The alternative spin and noise models of Table~\ref{tab:sys}, the
period-domain fits, the synthetic data and the \textit{Swift}/XRT period of 2008 all agree with
the coherent epoch. The orbital period derivative remains poorly constrained: the four epochs
give $|\dot P_{\rm orb}|<6.2\times10^{-7}$, and a longer baseline will be needed to improve this
bound. The predicted periastron epochs in Appendix~\ref{app:pred} can be used to plan
observations at specified orbital phases, subject to the ephemeris uncertainties.

\subsection{Accretion torque and distance}
\label{sec:disc_torque}

\textit{What is measured?} The spin-up rate rises with luminosity as
$\dot\nu\propto L_{\rm X}^{\alpha}$ with $\alpha=1.30\pm0.07$, with the same normalization in
all four outbursts when the luminosity is taken from one instrument and one band. The relation
shows no break between $2\times10^{37}$ and $9\times10^{37}$\,erg\,s$^{-1}$, the range in which
the critical luminosity of this source is expected
\citep[$\approx(3$--$5)\times10^{37}$\,erg\,s$^{-1}$;][]{Becker2012,Malacaria2022,Zhu2026}. The
absence of a detected break is consistent with the torque being determined primarily by the
interaction between the accretion disc and the magnetosphere, rather than by the structure of
the accretion column near the stellar surface.

\textit{Comparison with earlier estimates.} \citet{MandalPal2023} found $\alpha=1.08\pm0.17$
from the GBM spin-up rates of 2015 and 2021 and a luminosity scaled from the GBM pulsed flux.
This agrees with our value within 1.2$\sigma$, and both lie above $6/7$. \citet{Rai2023} found
an index of $0.862\pm0.080$ for 2021, with rates from three consecutive GBM frequencies and
bolometric fluxes extrapolated from the XRT spectra. This is 2.7$\sigma$ below our index for the
2021 outburst alone ($\alpha=1.23\pm0.11$) and 2.3$\sigma$ below our joint index for a
luminosity proportional to the 3--10\,keV flux. We cannot repeat their analysis exactly, but two
differences may matter. First, the XRT photon index changes with flux (Fig.~\ref{fig:lum}b), so
a bolometric extrapolation from the 0.5--10\,keV spectrum changes along the outburst, which
alters the slope. Secondly, rates from three consecutive frequencies are noisy, and measurement
errors in the flux can attenuate the fitted slope if they are not adequately accounted for. Our
approach fits the frequencies directly using the integrated torque law
(equation~\ref{eq:torque}), avoiding the need to estimate noisy local frequency derivatives. An
index steeper than $6/7$ has also been found for several other transient pulsars
\citep{Sugizaki2017}.

\textit{Why steeper than 6/7?} We consider three possible explanations for the steep
torque--luminosity relation. The spectral measurements disfavour the luminosity-proxy
interpretation considered below, but the timing data do not distinguish between the other two
mechanisms. (i) The pulsar may not be a slow rotator. In the model of \citet{GhoshLamb1979} the
torque weakens as the fastness parameter $\omega_{\rm s}$ approaches $\approx0.35$, which
steepens the relation at low luminosity; this model describes our data as well as the power law.
(ii) The luminosity proxy may not be proportional to the accretion luminosity. The BAT band
(15--50\,keV) covers the spectral cut-off and the cyclotron line, whose energy changes with
luminosity \citep{Malacaria2022}, so the bolometric correction could change within an outburst.
If the BAT rate scaled as $L_{\rm X}^{0.8}$, a torque $\propto L_{\rm X}^{6/7}$ would appear as
$\alpha\approx1.1$. Our spectra do not support this (Section~\ref{sec:res_lum}): the 3--10\,keV
flux is proportional to the BAT rate within the errors ($\gamma=1.10\pm0.08$). During the
decline of the 2021 outburst, the 3--30\,keV flux appears to decrease more slowly than the BAT
rate, implying a steeper inferred torque--luminosity relation and the alternative calibrations
give $\alpha=1.19\pm0.12$ or $1.36\pm0.12$. The ratio of the GBM pulsed flux to the BAT rate
decreases with luminosity in 2015 (logarithmic slope $-0.28\pm0.06$), so an analysis based on
the pulsed flux would give an even steeper index. (iii) A disc-mediated braking torque that
grows as the inner disc recedes toward corotation---much stronger than the quiescent spin-down
measured between outbursts ($|\dot\nu|=(3.9\mbox{--}5.1)\times10^{-13}$\,Hz\,s$^{-1}$, five to
eight times smaller than the spin-up at the faint ends of the GBM outbursts)---would reduce the
net spin-up most at the end of each outburst.

\textit{The distance.} The inferred distance depends on the adopted accretion-torque model. With
$\alpha$ fixed at $6/7$ and the slow-rotator torque of \citet{GhoshLamb1979} ($n=1.39$,
$M=1.4\,{\rm M}_\odot$, $R=10$\,km, $I=10^{45}$\,g\,cm$^2$), the normalization requires
$\mu_{30}^{2/7}(d/20\,{\rm kpc})^{12/7}=1.30$. For the magnetic moment implied by the cyclotron
line ($B\approx3\times10^{12}$\,G, $\mu_{30}\approx1.5$; \citealp{Tsygankov2016}) this gives
$d\approx22$\,kpc for the 3--79\,keV luminosity, or $d\approx20$\,kpc with the bolometric
correction of the 2024 \textit{NuSTAR} spectrum ($L_{0.5-100}/L_{3-79}=1.20$). The
fastness-dependent fit gives $d=25.1\pm0.5$\,kpc, or $22.7\pm0.7$\,kpc with the
outburst-specific bolometric calibration, but it needs $\mu_{30}=3.9\pm0.5$, about 2.6 times the
value implied by the cyclotron line. These statistical errors are small compared with the
uncertainty of the torque theory itself. The inner radius of the disc alone changes $d$ by 17
per cent between $\xi=0.52$, the value implicit in \citet{GhoshLamb1979}, and $\xi=1$ (with
$r_{\rm m}=\xi r_{\rm A}$); for Be/X-ray pulsars the measured spin-up coefficients agree with
this theory only within a factor of about three \citep{Sugizaki2017}, a factor of 1.9 in
distance; and torque distances of X-ray pulsars scatter widely around those from \textit{Gaia}
\citep{Treuz2018}. The torque therefore places the source at 20--25\,kpc, consistent with
$20\pm4$\,kpc \citep{Tsygankov2016} and with the lower limit of 15\,kpc from the optical
counterpart \citep{Lutovinov2016}, but it does not improve on them. We keep $d=20$\,kpc as the
reference distance; all luminosities scale as $(d/20\,{\rm kpc})^2$.

\textit{The long-term balance.} Over 2008--2024 the spin-up during outbursts and the spin-down
in quiescence nearly cancel (net $\dot\nu=6.1\times10^{-14}$\,Hz\,s$^{-1}$). The low net spin-up
rate over 2008--2024 suggests that the pulsar is close to long-term spin equilibrium.

\subsection{The pulsed fraction in soft X-rays}
\label{sec:disc_pf}

The pulsations become weaker as the source fades. In 2008 the 2--60\,keV pulsed fraction of the
\textit{RXTE} pointings falls with luminosity, as \citet{PahariPal2012} found from the same
data, and in the XRT pointings of 2015--2024, taken together, the 0.5--10\,keV pulsed fraction
falls in the same way, from about 0.5 near the peak of 2021 to 0.24--0.30 at a few
$10^{36}$\,erg\,s$^{-1}$ (Section~\ref{sec:res_prof}). \citet{MandalPal2023} reported an
anticorrelation of the pulsed fraction with luminosity in the late \textit{NICER} pointings of
2021; our \textit{NICER} values of these pointings are consistent with a constant within their
errors, and the XRT data, which span more than an order of magnitude in luminosity, show that
the overall trend is a rise of the pulsed fraction with luminosity. No break is evident in the
pulsed-fraction relation near the estimated critical luminosity. The present soft X-ray data
therefore provide no direct evidence for an abrupt change in the emission geometry.

A pulsed fraction that grows with luminosity means that the pulsed emission grows faster than
the unpulsed emission. A weakly modulated component could contribute a larger fraction of the
soft X-ray flux at low accretion rates. This component may arise from reprocessing in the
accretion flow or from a region near the stellar surface that remains visible throughout the
pulse cycle. Alternatively, the emission beam may become more anisotropic as the accretion rate
increases. The soft band alone cannot separate these possibilities. The energy dependence of the
profiles near the cyclotron line, and the pulse-phase-resolved spectroscopy needed to test them,
are the subject of our companion paper (Dutta, Pal and Bhattacharyya, in preparation).

\subsection{The 2024 outburst}
\label{sec:disc_2024}

The 2024 outburst was the faintest of the four. Its peak,
$L_{\rm X}\approx4.1\times10^{37}$\,erg\,s$^{-1}$ (3--79\,keV, 20\,kpc), lies at the critical
luminosity estimated for this source, whereas the earlier outbursts went beyond it. With the
calibration of 2024 itself (Section~\ref{sec:res_lum}) the peak is
$5.4\times10^{37}$\,erg\,s$^{-1}$ in 3--79\,keV and $6.4\times10^{37}$\,erg\,s$^{-1}$ in
0.5--100\,keV, at or above the upper end of these estimates but still the lowest of the four
outbursts. The torque relation shows no change at this luminosity, and the soft X-ray pulse
profile is single-peaked and broad, as in 2008. The \textit{NuSTAR} profiles of 2024 keep a
post-minimum shoulder below 20\,keV that becomes less prominent at 20--40\,keV, the band of the
cyclotron line (27.6--28.0\,keV for a Gaussian absorption profile;
\citealp{Mandal2024ATelNuSTAR,Zhu2026}; $28.0\pm0.4$\,keV in our fit). Such changes of the
profile near the cyclotron energy are common in accreting pulsars and are usually attributed to
resonant scattering in the emission region; with profiles that include the background, we do not
attempt a quantitative interpretation here. The XRT pulsed fraction in 2024 shows no significant
change with energy below 10\,keV.

The initial reports of the 2024 outburst \citep{Jenke2024ATel,
Mandal2024ATelNICER,Mandal2024ATelNuSTAR} were based on early observations with short exposures;
the GBM analysis adopted the ephemeris available on the GBM pulsar pages. The revised orbital
correction changes the inferred GBM spin-up rate, while the \textit{NuSTAR} pulse period remains
consistent with the previously reported value (Table~\ref{tab:lit}). The apparent
\textit{NuSTAR} period of 9.285\,s is consistent with the orbital Doppler shift predicted by our
timing solution. The early GBM spin-up rate is higher than the rate given by the complete GBM
data and drops further, to $(8.63\pm0.06)\times10^{-12}$\,Hz\,s$^{-1}$, with our orbit, which
shows how strongly a spin-up rate measured over a few weeks depends on the orbit used to correct
it. The discrepancies are largest for the single-snapshot \textit{NICER} period measurements.
The four periods quoted by \citet{Zhu2026} for the start of October, with errors of
0.5--2.8\,ms, decrease during the campaign, whereas our orbit predicts an increase by 3.2\,ms,
which the coherent solution of the same data confirms (Section~\ref{sec:res_nicer}). Their last
period is also 1.6\,ms (3.2$\sigma$) shorter than the \textit{NuSTAR} period measured 0.2\,d
earlier, although the orbital motion changes the apparent period by only 0.07\,ms in that
interval. Likewise, the first-look period of 2024 October 3 \citep{Mandal2024ATelNICER} is
0.42\,ms longer than our value from the same pointing. A period measured from a single
\textit{NICER} snapshot of a few hundred seconds, a few dozen to about a hundred pulse cycles,
is sensitive to the method of the period search and to short-term changes of the pulse profile,
and for timing studies of this source we recommend periods from a phase-connected solution that
includes the orbit.

\subsection{Limitations}
\label{sec:limits}

(i) The luminosity is a proxy; the BAT rate is calibrated with two \textit{NuSTAR} fluxes. The
soft X-ray flux is proportional to it, and the torque indices obtained with the alternative
calibrations in Section~\ref{sec:res_lum} are consistent with the baseline value within their
uncertainties but the broad-band calibrations rest on single epochs that differ by 16 per cent
between outbursts, the soft spectral shape differs between outbursts at the same BAT rate, and
all luminosities scale as $(d/20\,{\rm kpc})^2$. The deviations from the torque relation are
correlated over a whole outburst and may reflect such changes. (ii) The orbital epochs of
2015--2024 come from frequencies that the GBM pipeline measured in 4-d intervals; their
systematic errors come from the alternative orbital shapes and spin models. The \textit{NICER}
epoch of 2021 depends on the assumed $\ddot\nu$ and is used only as a check. (iii) The
timing-noise hyperparameters of 2008 are correlated and partly constrained by their priors. The
inferred orbital elements remain consistent within their uncertainties under the alternative
noise models tested in Sections~\ref{sec:res_pint} and \ref{sec:res_sys}. (iv) The XRT pulse
profiles are smeared by the 2.5-s frame time in photon-counting mode, which the pulsed-fraction
estimator corrects only for the first two harmonics, and the \textit{NICER} pulsed fractions of
2021 depend on an assumed background. (v) The \textit{NuSTAR} profiles include the background.
(vi) The comparison with the earlier \textit{RXTE} solution rests on the published values; the
individual periods of that study were not available to us. Our spectral fits serve only to
calibrate the luminosity proxy; the cyclotron line and the broad-band continuum are analysed in
the companion paper.

\section{Conclusions}
\label{sec:conclusions}

We have analysed the \textit{RXTE} data of the 2008 outburst of 2S~1553$-$542 together with the
\textit{Fermi}/GBM frequencies of the 2015, 2021 and 2024 outbursts, the \textit{Swift}/BAT
light curves of all four outbursts, the \textit{NICER} data of 2021 and 2024, the
\textit{Swift}/XRT data of 2008, 2015, 2021 and 2024 and the \textit{NuSTAR} data of 2024. Our
main conclusions are as follows.
\begin{enumerate}
\item The 285 pulse arrival times of the 2008 \textit{RXTE} observations are connected in phase
without ambiguity. A timing model comprising a Keplerian orbit, a cubic spin-frequency
polynomial and Gaussian-process timing noise yields residuals consistent with the adopted
white-noise component and determines all five orbital elements without informative priors:
$P_{\rm orb}=31.373\pm0.011$\,d, $T_{\pi/2}={\rm MJD}\,54485.508\pm0.009$,
$a_{\rm x}\sin i=203.1\pm0.2$\,\mbox{lt-s}, $e=0.0353\pm0.0004$ and $\omega=164.0\pm0.7^\circ$.
The 2008 epoch and $a_{\rm x}\sin i$ are 55 and 77 times more precise than in the earlier
period-domain analysis of the same data.
\item The solution does not depend on the software or on the noise model tested: with white
noise only, \textsc{pint} reproduces our code within 0.03 of the posterior widths, and with
power-law red noise it gives the same elements within 0.15 of the posterior widths.
\item A period-domain analysis, synthetic data and an independent \textit{Swift}/XRT period
confirm the 2008 epoch. It lies 2.2 and 5.3\,d before the backward extrapolations of the 2015
ephemerides of \citet{Malacaria2020} and \citet{Tsygankov2016}, respectively. The discrepancy
arises from the sensitivity of single-outburst orbital-period estimates to the adopted spin
model. Changes in the spin model can shift the inferred period by several times its formal
uncertainty; the 2015 epochs themselves agree with ours.
\item The orbital epochs of 2008 and of the GBM outbursts of 2015, 2021 and 2024 lie on one
ephemeris, $T_{\pi/2}={\rm MJD}\,(57088.9168\pm0.0089)+E\times(31.36636\pm0.00011)$\,d, whose
period is about a hundred times more precise than before, with
$|\dot P_{\rm orb}|<6.2\times10^{-7}$ ($2\sigma$). The 2021 \textit{NICER} timing gives an
additional estimate of the orbital epoch, MJD $59253.18\pm0.05$, conditional on the adopted
spin-evolution model and consistent with the GBM-based ephemeris. The ephemeris predicts the
periastron passages of 2027--2030 to within 0.07\,d (Table~\ref{tab:pred}).
\item The spin-up in outbursts and the spin-down in quiescence nearly balance over 2008--2024.
With the \textit{Swift}/BAT flux as a common luminosity proxy, a joint fit with a common
normalization and power-law index for all four outbursts gives
$\dot\nu\propto L_{\rm X}^{\alpha}$ with $\alpha=1.30\pm0.07$; the slow-rotator index $6/7$ is
disfavoured. The 3--10\,keV flux from \textit{Swift}/XRT is proportional to the BAT rate
($\gamma=1.10\pm0.08$), and with a bolometric calibration from our \textit{NuSTAR} spectrum of
2024 the index is $1.36\pm0.12$. For the magnetic field implied by the cyclotron line, the
torque normalization places the source at 20--25\,kpc, consistent with the adopted 20\,kpc but
no more precise.
\item Phase-coherent \textit{NICER} timing of the 2021 outburst gives
$\ddot\nu=(-4.2\pm1.0)\times10^{-18}$\,Hz\,s$^{-2}$, consistent with the variation in spin-up
rate predicted by the torque--luminosity relation during the outburst decline and the
\textit{NICER} spin-up rates of 2021 and 2024 agree with those of GBM.
\item The pulsed fraction rises with luminosity, in the 2--60\,keV \textit{RXTE} data of 2008
and, by $0.16\pm0.04$ per decade, in the 0.5--10\,keV XRT data of 2015--2024, with no break near
the critical luminosity.
\item Our timing model agrees with the published spin periods of all four outbursts, with the
published spin-up rates of 2008, 2015 and 2021, and with the published \textit{NuSTAR} results
of 2024. The discrepancies in the single-snapshot \textit{NICER} periods of 2024 indicate that
these measurements require particular caution when used to constrain the orbit. Phase-connected
timing provides more reliable constraints for these observations.
\end{enumerate}

\section*{Acknowledgements}
This research has made use of data and software provided by the High Energy Astrophysics Science
Archive Research Center (HEASARC), which is a service of the Astrophysics Science Division at
NASA/GSFC, of the \textit{Swift}/BAT transient monitor results provided by the
\textit{Swift}/BAT team, and of the pulse-frequency histories of the \textit{Fermi}/GBM
Accreting Pulsars Program. The analysis used \textsc{heasoft}, \textsc{pint} \citep{Luo2021},
\textsc{stingray} \citep{Huppenkothen2019}, \textsc{emcee} \citep{ForemanMackey2013},
\textsc{astropy} \citep{Astropy2022}, \textsc{numpy} \citep{Harris2020}, \textsc{scipy}
\citep{Virtanen2020}, \textsc{astromodels} (for the \textsc{tbabs} cross-sections) and
\textsc{matplotlib} \citep{Hunter2007}. We used Anthropic Claude (Opus) for language editing,
limited to improving grammar, clarity, and readability. We manually verified all AI-generated
suggestions and implemented changes only when considered necessary. This research received no
specific grant from any funding agency in the public, commercial or not-for-profit sectors.

\section*{Data Availability}
The \textit{RXTE}, \textit{Swift}, \textit{NuSTAR} and \textit{NICER} data used here are public
and can be obtained from HEASARC (\url{https://heasarc.gsfc.nasa.gov}). The GBM pulse-frequency
history of 2S~1553$-$542 is available from the \textit{Fermi}/GBM Accreting Pulsars Program
(\url{https://gammaray.nsstc.nasa.gov/gbm/science/pulsars.html}) and the BAT light curve from
the \textit{Swift}/BAT transient monitor
(\url{https://swift.gsfc.nasa.gov/results/transients/}). The ObsIDs are listed in
Section~\ref{sec:obs}, Table~\ref{tab:rxte} and Table~\ref{tab:flux}.

\FloatBarrier

\appendix
\counterwithin{figure}{section}
\counterwithin{table}{section}
\renewcommand{\thefigure}{\thesection\arabic{figure}}
\renewcommand{\thetable}{\thesection\arabic{table}}
\makeatletter
\renewcommand{\@seccntformat}[1]{Appendix \csname the#1\endcsname:\quad}
\makeatother

\section{Local periods and pulsed fractions of 2008}
\label{app:rxte}

Table~\ref{tab:rxte} lists the 40 \textit{RXTE} pointings with their local periods, the number
of TOAs, the pulsed fraction of the net light curve and the BAT-based luminosity. Period errors
are the formal errors multiplied by the largest cluster/formal ratio (Section~\ref{sec:localP}).

\begin{table}[htbp]
\centering
\caption{Log of the 40 \textit{RXTE}/PCA pointings of 2S~1553$-$542 in 2008.}
\label{tab:rxte}
\footnotesize
\begin{tabular}{lrrrlrlr}
\toprule
ObsID & MJD & $t_{\rm exp}$ & $R$ & $P$ (s) & $N_{\rm TOA}$ & PF$_{\rm rms}$ & $L_{37}$ \\
suffix & (TDB) & (s) & (c\,s$^{-1}$) & & & & \\
\midrule
01-00 & 54471.167 & 1880 & 147.9 & 9.28409(36) & 6 & 0.523(2) & 8.8 \\
02-02 & 54473.571 & 2423 & 143.2 & 9.28506(24) & 8 & 0.509(2) & 8.9 \\
02-01 & 54474.840 & 1383 & 139.9 & 9.28577(52) & 4 & 0.508(3) & 8.9 \\
03-00 & 54476.559 & 2623 & 145.1 & 9.28613(21) & 9 & 0.516(2) & 9.0 \\
03-03 & 54479.555 & 2984 & 133.7 & 9.28556(16) & 10 & 0.505(2) & 9.0 \\
03-05 & 54480.289 & 616 & 135.5 & 9.2870(19) & 2 & 0.485(4) & 8.9 \\
04-00 & 54483.595 & 1712 & 134.5 & 9.28194(34) & 6 & 0.513(2) & 8.8 \\
04-01 & 54484.643 & 1736 & 131.2 & 9.28158(32) & 6 & 0.516(3) & 8.8 \\
04-03 & 54486.878 & 1912 & 128.0 & 9.27963(34) & 6 & 0.511(2) & 8.7 \\
04-05 & 54488.067 & 1672 & 127.8 & 9.27809(66) & 6 & 0.513(3) & 8.6 \\
05-03 & 54493.945 & 3307 & 119.3 & 9.27527(38) & 11 & 0.542(2) & 8.0 \\
05-05 & 54495.905 & 2876 & 116.8 & 9.27510(29) & 10 & 0.549(2) & 7.8 \\
05-06 & 54496.684 & 1792 & 113.6 & 9.27593(30) & 6 & 0.538(3) & 7.7 \\
06-01 & 54498.982 & 3259 & 106.7 & 9.27714(12) & 11 & 0.536(2) & 7.4 \\
06-03 & 54500.945 & 3208 & 99.1 & 9.27846(17) & 11 & 0.533(2) & 7.1 \\
06-04 & 54501.991 & 3263 & 99.0 & 9.27929(10) & 11 & 0.532(2) & 6.9 \\
06-05 & 54502.972 & 3246 & 95.6 & 9.28012(11) & 11 & 0.533(2) & 6.8 \\
07-01 & 54505.982 & 3248 & 87.4 & 9.28172(28) & 10 & 0.513(3) & 6.3 \\
07-02 & 54506.767 & 3260 & 87.7 & 9.28182(22) & 11 & 0.519(3) & 6.2 \\
07-03 & 54507.814 & 3208 & 85.3 & 9.28229(13) & 11 & 0.512(3) & 6.0 \\
07-04 & 54509.655 & 1569 & 81.9 & 9.28200(29) & 5 & 0.522(3) & 5.7 \\
07-05 & 54510.701 & 1700 & 76.5 & 9.28158(29) & 6 & 0.514(4) & 5.5 \\
08-01 & 54511.095 & 1564 & 77.8 & 9.28202(37) & 5 & 0.511(3) & 5.4 \\
08-02 & 54512.989 & 1865 & 71.5 & 9.28010(36) & 6 & 0.505(3) & 5.1 \\
08-04 & 54515.926 & 1226 & 62.6 & 9.27695(54) & 4 & 0.512(5) & 4.6 \\
08-05 & 54516.569 & 1352 & 62.3 & 9.2811(24) & 5 & 0.488(5) & 4.4 \\
09-04 & 54522.541 & 2726 & 49.4 & 9.27421(77) & 9 & 0.493(4) & 3.3 \\
09-06 & 54524.240 & 922 & 45.2 & 9.2717(17) & 3 & 0.502(7) & 3.0 \\
09-07 & 54524.438 & 760 & 45.9 & 9.2727(20) & 3 & 0.483(8) & 3.0 \\
10-01 & 54527.321 & 888 & 38.1 & 9.2707(36) & 3 & 0.469(8) & 2.5 \\
10-03 & 54530.593 & 1536 & 29.9 & 9.27730(98) & 5 & 0.458(7) & 2.0 \\
11-00 & 54532.047 & 2344 & 28.0 & 9.2752(12) & 8 & 0.433(6) & 1.7 \\
11-01 & 54533.070 & 1450 & 25.2 & 9.2788(23) & 5 & 0.419(8) & 1.6 \\
11-02 & 54534.052 & 1328 & 23.2 & 9.2843(31) & 4 & 0.417(8) & 1.4 \\
11-03 & 54535.037 & 1727 & 21.8 & 9.2772(16) & 6 & 0.415(8) & 1.3 \\
11-05 & 54537.141 & 3456 & 18.8 & 9.28064(94) & 12 & 0.381(6) & 1.0 \\
12-01 & 54540.804 & 3024 & 11.9 & 9.2833(30) & 10 & 0.325(10) & 0.5 \\
12-02 & 54541.723 & 1664 & 10.6 & 9.2795(32) & 6 & 0.239(14) & 0.4 \\
12-04 & 54543.751 & 2168 & 8.7 & 9.2848(20) & 7 & 0.240(14) & 0.2 \\
12-05 & 54545.117 & 2229 & 6.4 & 9.2816(21) & 7 & 0.230(19) & 0.1 \\
\bottomrule
\end{tabular}
\par\vspace{3pt}\noindent
\begin{minipage}{\textwidth}\footnotesize
\textit{Notes.} Complete log of the 40 \textit{RXTE}/PCA pointings of 2S~1553$-$542 during the
2008 outburst (ObsID format 93426-01-XX-YY, listing suffix XX-YY). Columns give the mean
barycentric epoch (MJD TDB) of selected bins, selected exposure $t_{\rm exp}$, mean net count
rate $R$, local barycentric pulse period $P$ with cluster-robust uncertainty in parentheses,
number of 300-s TOAs $N_{\rm TOA}$, two-harmonic r.m.s.~pulsed fraction PF$_{\rm rms}$ of the
2--60\,keV net light curve, and \textit{Swift}/BAT-based luminosity $L_{37}$
($10^{37}$\,erg\,s$^{-1}$, 3--79\,keV, $d=20$\,kpc). This table provides the per-pointing
measurements underlying the 2008 coherent timing, period-domain validation, and pulsed-fraction
analysis.
\end{minipage}
\end{table}

\section{Diagnostics of the local period errors}
\label{app:rxtediag}

\begin{figure}[htbp]
\centering
\includegraphics[width=0.72\textwidth]{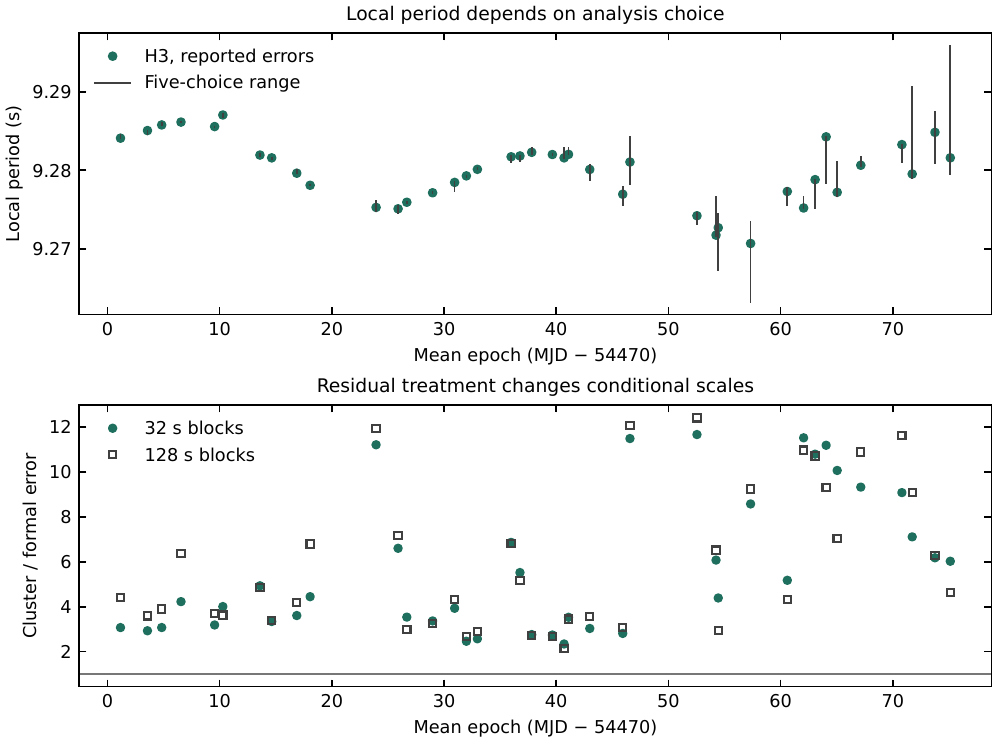}
\caption{Period-error diagnostics for the 40 \textit{RXTE}/PCA pointings of 2S~1553$-$542 in
2008. Upper panel: local barycentric pulse periods from three-harmonic (H3) fits with their
reported cluster-robust error bars; vertical bars span the full range across five harmonic and
weighting variants. Lower panel: ratio of run-separated cluster-robust frequency errors to
formal white-noise errors for 32-s and 128-s sub-blocks. These diagnostics confirm that the
local periods are robust to model variants while cluster-robust errors properly capture
correlated intra-pointing timing noise.}
\label{fig:rxtediag}
\end{figure}

The local period errors of Section~\ref{sec:localP} depend on the treatment of correlated
residuals. Fig.~\ref{fig:rxtediag} shows the H3 local periods with the range of five harmonic
and weighting variants (median 1.0\,ms, maximum 16\,ms for the faintest pointings), and the
ratio of the cluster-robust to the formal frequency error for 32- and 128-s blocks (median 4.4
and 4.5). With the adopted errors (the formal error times the largest ratio), the period-domain
fit with our orbit gives $\chi^2=45$ for 36 degrees of freedom, so the errors are consistent
with the scatter of the local periods. The phase objectives of the 183 segments of 512\,s have
two resolved minima in 21 segments for at least one of the harmonic descriptions, and a held-out
comparison shows that free segment profiles improve the prediction of the data in only 10 (32-s
blocks) and 9 (128-s blocks) of the 40 pointings; the profile changes within a pointing are
therefore small, and a fixed template is adequate for the TOAs.

\section{\textit{NuSTAR} timing diagnostics}
\label{app:nustar}

\begin{figure}[htbp]
\centering
\includegraphics[width=0.66\textwidth]{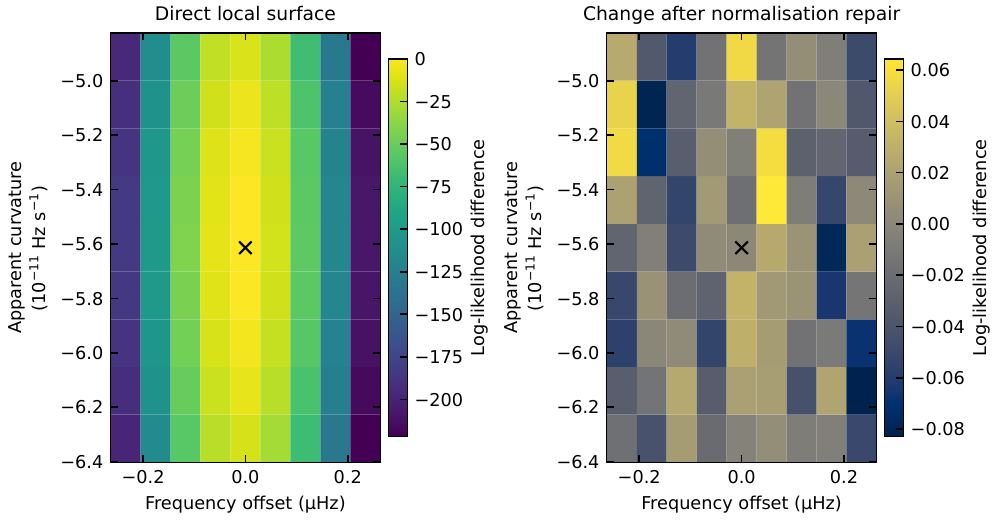}
\caption{Local log-likelihood surface of the 2024 \textit{NuSTAR} (3--79\,keV) timing fit of
2S~1553$-$542. Left panel: log-likelihood contours in apparent spin frequency and frequency
derivative, with the cross marking the maximum. Right panel: change in log-likelihood when the
live-window normalization is replaced by direct integration over good time intervals. The
smooth, well-constrained peak and negligible normalization shift confirm that the 2024
\textit{NuSTAR} apparent period is robust against live-time integration approximations.}
\label{fig:nustarsurf}
\end{figure}

The formal timing covariance of the \textit{NuSTAR} fit includes the profile coefficients
through the Schur complement. A fit to the second half of the observation, compared with the
full-data fit and with their overlap covariance taken into account, gives phase differences
extrapolated over the full span of 0.0114 and 0.0103 cycles for four and six harmonics. A local
Gaussian reference with 50\,000 draws exceeds a cut of 0.01 cycles in 25.0 and 23.8 per cent of
the draws, so the half-span difference is consistent with the curvature scale of the fit.
Fig.~\ref{fig:nustarsurf} shows the local likelihood surface of the apparent frequency and its
derivative.

\section{Spectra used to test the luminosity proxy}
\label{app:flux}

Table~\ref{tab:flux} lists the spectral fits of Section~\ref{sec:res_lum}: the photon index
$\Gamma$ of the absorbed power law with $N_{\rm H}$ fixed at the common value of each
instrument, the unabsorbed 3--10\,keV flux and the smoothed BAT rate at the time of the
pointing. For \textit{NuSTAR} the flux is that of the broad-band model.

\begin{table}[htbp]
\centering
\caption{Pointed X-ray spectral fits of 2S~1553$-$542 testing the BAT flux proxy.}
\label{tab:flux}
\footnotesize
\begin{tabular}{lcccccc}
\toprule
Instrument & ObsID & MJD & Counts & $\Gamma$ & $F_{3-10}$ & $R_{\rm BAT}$\\
\midrule
XRT/PC & 00031096002 & 57059.14 & 807 & $0.82\pm0.11$ & $7.19\pm0.37$ & $4.74\pm0.24$\\
XRT/PC & 00031096003 & 59221.30 & 920 & $0.79\pm0.10$ & $10.05\pm0.47$ & $6.82\pm0.40$\\
XRT/PC & 00031096004 & 59225.01 & 862 & $0.66\pm0.10$ & $11.17\pm0.55$ & $7.44\pm0.41$\\
XRT/PC & 00031096005 & 59227.20 & 894 & $0.94\pm0.10$ & $9.88\pm0.46$ & $7.68\pm0.43$\\
XRT/PC & 00031096007 & 59231.20 & 152 & $0.57\pm0.31$ & $9.42\pm1.68$ & $7.86\pm0.48$\\
XRT/PC & 00031096008 & 59233.84 & 864 & $0.86\pm0.10$ & $9.96\pm0.49$ & $7.82\pm0.52$\\
XRT/PC & 00031096009 & 59235.34 & 821 & $0.59\pm0.11$ & $9.44\pm0.47$ & $7.74\pm0.54$\\
XRT/PC & 00031096010 & 59239.62 & 832 & $0.84\pm0.11$ & $8.58\pm0.43$ & $7.37\pm0.57$\\
XRT/PC & 00031096012 & 59243.99 & 580 & $0.54\pm0.13$ & $8.25\pm0.51$ & $6.82\pm0.58$\\
XRT/PC & 00031096014 & 59253.09 & 363 & $0.87\pm0.16$ & $6.92\pm0.55$ & $5.47\pm0.53$\\
XRT/PC & 00031096016 & 59263.46 & 312 & $0.94\pm0.17$ & $5.16\pm0.43$ & $3.88\pm0.44$\\
XRT/PC & 00031096018 & 59273.15 & 247 & $1.15\pm0.19$ & $2.31\pm0.22$ & $2.31\pm0.39$\\
XRT/PC & 00031096030 & 60585.54 & 315 & $1.13\pm0.17$ & $5.09\pm0.43$ & $3.59\pm0.43$\\
XRT/WT & 00031096031 & 60589.47 & 4287 & $1.39\pm0.04$ & $4.52\pm0.10$ & $3.70\pm0.43$\\
XRT/PC & 00031096033 & 60593.57 & 633 & $1.37\pm0.12$ & $4.92\pm0.28$ & $3.79\pm0.42$\\
XRT/PC & 00031096034 & 60597.50 & 802 & $1.21\pm0.10$ & $4.84\pm0.24$ & $3.85\pm0.42$\\
XRT/PC & 00031096035 & 60601.69 & 157 & $1.64\pm0.25$ & $3.88\pm0.51$ & $3.88\pm0.43$\\
XRT/PC & 00031096036 & 60605.32 & 536 & $1.10\pm0.13$ & $3.97\pm0.25$ & $3.89\pm0.45$\\
XRT/PC & 00031096037 & 60608.11 & 642 & $1.21\pm0.12$ & $3.68\pm0.21$ & $3.88\pm0.46$\\
\textit{NICER} & 7202030101 & 60586.19 & 30267 & $0.80\pm0.01$ & $5.02\pm0.05$ & $3.61\pm0.43$\\
\textit{NICER} & 7202030102 & 60588.36 & 41198 & $0.84\pm0.01$ & $4.75\pm0.04$ & $3.68\pm0.43$\\
\textit{NICER} & 7202030103$^a$ & 60590.83 & 11921 & $0.68\pm0.03$ & $6.34\pm0.12$ & $3.74\pm0.42$\\
\textit{NICER} & 7202030104 & 60591.09 & 10571 & $0.82\pm0.03$ & $5.04\pm0.08$ & $3.74\pm0.42$\\
\textit{NuSTAR} & 91001343002 & 60590.90 & 1017002 & -- & $4.98\pm0.02$ & $3.74\pm0.42$\\
\bottomrule
\end{tabular}
\par\vspace{3pt}\noindent
\begin{minipage}{\textwidth}\footnotesize
\textit{Notes.} Spectral fits to \textit{Swift}/XRT (PC and WT modes), \textit{NICER}, and
\textit{NuSTAR} pointings of 2S~1553$-$542 across the 2015, 2021, and 2024 outbursts used to
test the \textit{Swift}/BAT luminosity proxy. Counts are source plus background in the fitted
band (0.5--10\,keV for XRT/PC, 0.7--10\,keV for XRT/WT and \textit{NICER}, 3--79\,keV for
\textit{NuSTAR} FPMA+FPMB); $\Gamma$ is the absorbed power-law photon index (common
$N_{\rm H}$), $F_{3-10}$ the unabsorbed 3--10\,keV flux ($10^{-10}$\,erg\,cm$^{-2}$\,s$^{-1}$),
and $R_{\rm BAT}$ the smoothed 15--50\,keV \textit{Swift}/BAT rate
($10^{-3}$\,counts\,cm$^{-2}$\,s$^{-1}$). Only XRT pointings with $R_{\rm BAT}>3\sigma$ and
$\ge 150$ counts are listed. $^a$Excluded from the common-$N_{\rm H}$ fit (3C50 background 22
per cent of counts; poor fit). These measurements establish the near-linear scaling
($F_{3-10}\propto R_{\rm BAT}^{1.10\pm0.08}$) that validates the BAT luminosity proxy.
\end{minipage}
\end{table}

\begin{figure}[htbp]
\centering
\includegraphics[width=0.58\textwidth]{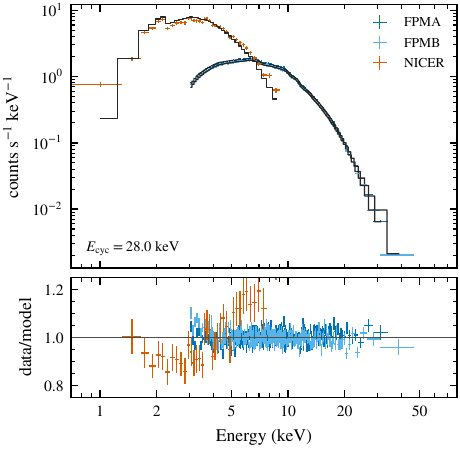}
\caption{Joint broadband X-ray spectrum of 2S~1553$-$542 on 2024 October 7--8 from
\textit{NuSTAR} FPMA and FPMB (3--79\,keV) and the simultaneous \textit{NICER} pointing
7202030104 (0.7--10\,keV). Upper panel: data points (rebinned for display) and the best-fitting
absorbed NPEX continuum model with a Gaussian cyclotron resonant scattering feature
($E_{\rm cyc}\approx 28$\,keV) and an iron emission line. Lower panel: data-to-model ratio
across all three instruments. This broadband fit tightly constrains the 2024 flux, spectral
continuum, and cyclotron line energy, anchoring the bolometric conversion of the
\textit{Swift}/BAT luminosity proxy.}
\label{fig:nuspec}
\end{figure}

Fig.~\ref{fig:nuspec} shows the joint \textit{NuSTAR} and \textit{NICER} spectrum of 2024 from
which the bolometric correction and the 2024 calibration of the BAT rate were derived
(Section~\ref{sec:spec_method}). The NPEX continuum has a negative-power-law index
$a=0.69^{+0.03}_{-0.03}$ and a folding energy $kT=4.21^{+0.05}_{-0.04}$\,keV; the Gaussian
absorption line has a width of $7.8^{+0.4}_{-0.4}$\,keV and a strength of
$17.5^{+2.3}_{-2.0}$\,keV, and the iron line lies at $6.42^{+0.04}_{-0.03}$\,keV with a width of
$0.23^{+0.05}_{-0.05}$\,keV. The cross-normalization of FPMB is 0.993. The fitted absorption
column, $N_{\rm H}=(5.75\pm0.13)\times10^{22}$\,cm$^{-2}$, lies between the common value of the
absorbed power-law fits of the XRT spectra, $(6.67\pm0.21)\times10^{22}$\,cm$^{-2}$, and the
$2.3\times10^{22}$\,cm$^{-2}$ adopted in fits with a soft blackbody component
\citep{Tsygankov2016, Zhu2026}; the column depends on the model of the soft continuum. With
\textit{NuSTAR} alone and $N_{\rm H}$ fixed at the joint-fit or the XRT value, the bolometric
factor is 1.22--1.25, against 1.20 for the joint fit (Section~\ref{sec:res_lum}). The cyclotron
line and the broad-band continuum of all available epochs are analysed in our companion paper.

\section{Predicted periastron passages}
\label{app:pred}

\begin{table}[htbp]
\centering
\caption{Predicted periastron passages of 2S~1553$-$542 for 2027--2030.}
\label{tab:pred}
\scriptsize
\setlength{\tabcolsep}{3pt}
\begin{tabular}{rcc@{\hspace{11pt}}rcc@{\hspace{11pt}}rcc@{\hspace{11pt}}rcc}
\toprule
$E$ & MJD & Date (UTC) & $E$ & MJD & Date (UTC) & $E$ & MJD & Date (UTC) & $E$ & MJD & Date (UTC)\\
\midrule
138 & 61423.92 & 2027 Jan 18.9 & 150 & 61800.32 & 2028 Jan 30.3 & 162 & 62176.72 & 2029 Feb 09.7 & 174 & 62553.11 & 2030 Feb 21.1\\
139 & 61455.29 & 2027 Feb 19.3 & 151 & 61831.69 & 2028 Mar 01.7 & 163 & 62208.08 & 2029 Mar 13.1 & 175 & 62584.48 & 2030 Mar 24.5\\
140 & 61486.66 & 2027 Mar 22.7 & 152 & 61863.05 & 2028 Apr 02.1 & 164 & 62239.45 & 2029 Apr 13.4 & 176 & 62615.85 & 2030 Apr 24.8\\
141 & 61518.02 & 2027 Apr 23.0 & 153 & 61894.42 & 2028 May 03.4 & 165 & 62270.82 & 2029 May 14.8 & 177 & 62647.21 & 2030 May 26.2\\
142 & 61549.39 & 2027 May 24.4 & 154 & 61925.79 & 2028 Jun 03.8 & 166 & 62302.18 & 2029 Jun 15.2 & 178 & 62678.58 & 2030 Jun 26.6\\
143 & 61580.76 & 2027 Jun 24.8 & 155 & 61957.15 & 2028 Jul 05.2 & 167 & 62333.55 & 2029 Jul 16.5 & 179 & 62709.94 & 2030 Jul 27.9\\
144 & 61612.12 & 2027 Jul 26.1 & 156 & 61988.52 & 2028 Aug 05.5 & 168 & 62364.91 & 2029 Aug 16.9 & 180 & 62741.31 & 2030 Aug 28.3\\
145 & 61643.49 & 2027 Aug 26.5 & 157 & 62019.88 & 2028 Sep 05.9 & 169 & 62396.28 & 2029 Sep 17.3 & 181 & 62772.68 & 2030 Sep 28.7\\
146 & 61674.85 & 2027 Sep 26.9 & 158 & 62051.25 & 2028 Oct 07.3 & 170 & 62427.65 & 2029 Oct 18.6 & 182 & 62804.04 & 2030 Oct 30.0\\
147 & 61706.22 & 2027 Oct 28.2 & 159 & 62082.62 & 2028 Nov 07.6 & 171 & 62459.01 & 2029 Nov 19.0 & 183 & 62835.41 & 2030 Nov 30.4\\
148 & 61737.59 & 2027 Nov 28.6 & 160 & 62113.98 & 2028 Dec 09.0 & 172 & 62490.38 & 2029 Dec 20.4 & 184 & 62866.78 & 2030 Dec 31.8\\
149 & 61768.95 & 2027 Dec 30.0 & 161 & 62145.35 & 2029 Jan 09.3 & 173 & 62521.75 & 2030 Jan 20.7 &  &  & \\
\bottomrule
\end{tabular}
\par\vspace{3pt}\noindent
\begin{minipage}{\textwidth}\footnotesize
\textit{Notes.} Predicted epochs of periastron passage of 2S~1553$-$542 for 2027--2030 from our
16-yr \textit{RXTE} and \textit{Fermi}/GBM orbital ephemeris (equation~\ref{eq:peri}). Columns
give the orbit number $E$ from the 2015 epoch, barycentric MJD (TDB), and calendar date (UTC).
The $1\sigma$ uncertainty is 0.07\,d for every entry under a constant orbital period, or 0.12\,d
by the end of 2030 if an orbital-period derivative at the upper limit allowed by the data is
included. These predictions enable accurate scheduling of future multi-wavelength observations
of 2S~1553$-$542.
\end{minipage}
\end{table}

Table~\ref{tab:pred} lists the epochs of periastron passage for 2027--2030 from
equation~(\ref{eq:peri}).

\section{Pulse profiles of all pointings}
\label{app:gallery}

\begin{figure}[htbp]
\centering
\includegraphics[width=0.80\textwidth]{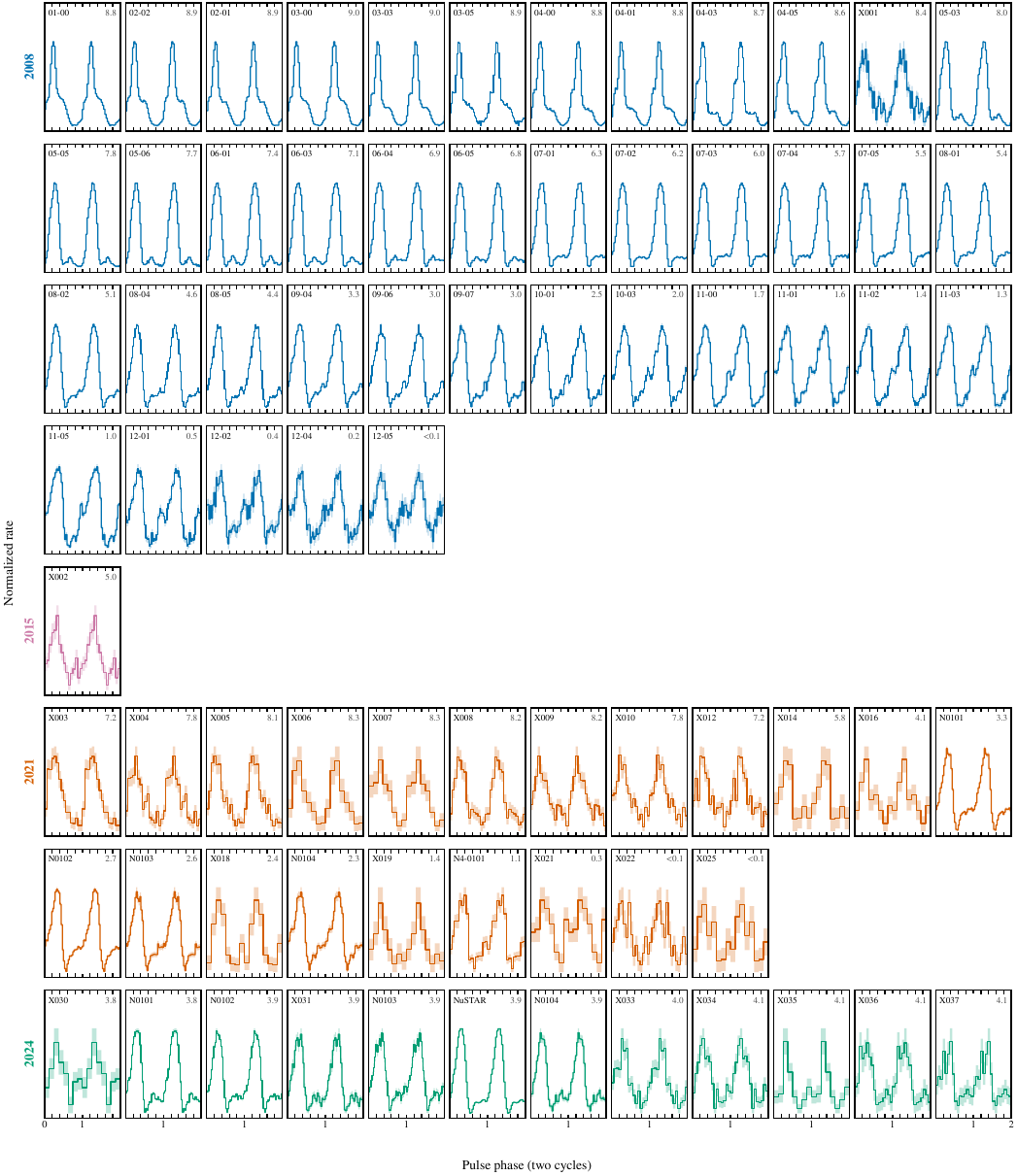}
\caption{Pulse profile gallery of 2S~1553$-$542 for all 75 pointings used in this work
(2008--2024), shown over two pulse cycles and coloured by outburst. Each panel is labelled with
the ObsID and, on the right, the \textit{Swift}/BAT-based luminosity $L_{37}$ (3--79\,keV,
$d=20$\,kpc). 2008: \textit{RXTE}/PCA 2--60\,keV net rate (suffix of 93426-01-XX-YY) and X001
(\textit{Swift}/XRT 00031096001). 2015--2024: \textit{Swift}/XRT 0.5--10\,keV (X, last three
digits of 000310960NN), \textit{NICER} 0.5--10\,keV (N, last four digits of 3202030101--0104 and
7202030101--0104; N4-0101 is 4202030101), and \textit{NuSTAR} FPMA+FPMB 3--79\,keV. Profiles are
normalized by their mean and, except for \textit{RXTE}, include background; shaded bands give
$1\sigma$ Poisson errors. Every profile is shifted so the fundamental maximum lies at phase
0.25, with 32 bins per cycle (16 or 8 for XRT pointings with $<1500$ or $<400$ counts). This
complete multi-mission gallery documents the long-term pulse-shape stability and
luminosity-dependent profile evolution of 2S~1553$-$542 over 16 yr.}
\label{fig:gallery}
\end{figure}

Fig.~\ref{fig:gallery} shows the pulse profiles of every pointing used in this work, by outburst
and in chronological order. The \textit{RXTE}/PCA profiles of 2008 are the 2--60\,keV net light
curves folded over each pointing at its local period. The \textit{Swift}/XRT and \textit{NICER}
profiles (0.5--10\,keV) were folded with our orbit and, for XRT, the spin model of the GBM
frequencies of the outburst, for \textit{NICER}, the coherent solutions of
Section~\ref{sec:res_nicer}; the XRT profile of 2008 uses its own period
(Section~\ref{sec:res_valid}). The \textit{NuSTAR} profile is the sum of the four bands of
Fig.~\ref{fig:prof2024}a.

\section{MCMC diagnostics}
\label{app:mcmc}

\begin{figure}[htbp]
\centering
\includegraphics[width=0.98\textwidth]{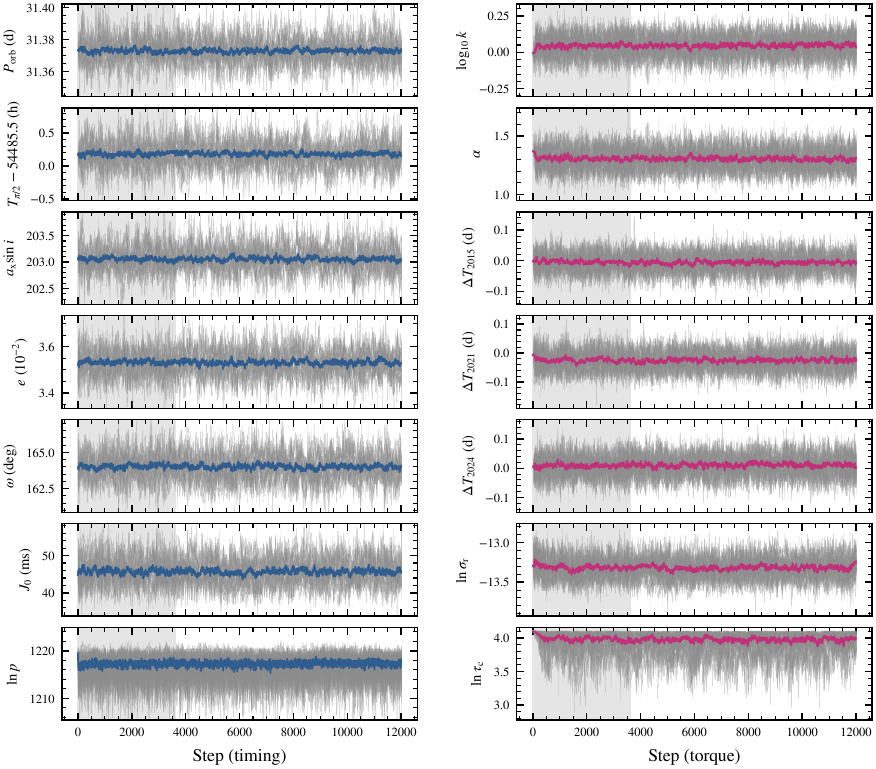}
\caption{MCMC convergence diagnostics for 2S~1553$-$542. Individual walker traces (grey) and
running medians (coloured) are shown for the 2008 \textit{RXTE}/PCA baseline timing chain (left;
40 walkers) and the 2008--2024 \textit{RXTE}/PCA, \textit{Fermi}/GBM, and \textit{Swift}/BAT
joint torque--luminosity fit (right); shaded regions mark the discarded burn-in. The stationary,
well-mixed post-burn-in chains confirm MCMC convergence for both primary Bayesian fits.}
\label{fig:traces}
\end{figure}

\begin{figure}[htbp]
\centering
\includegraphics[width=0.94\textwidth]{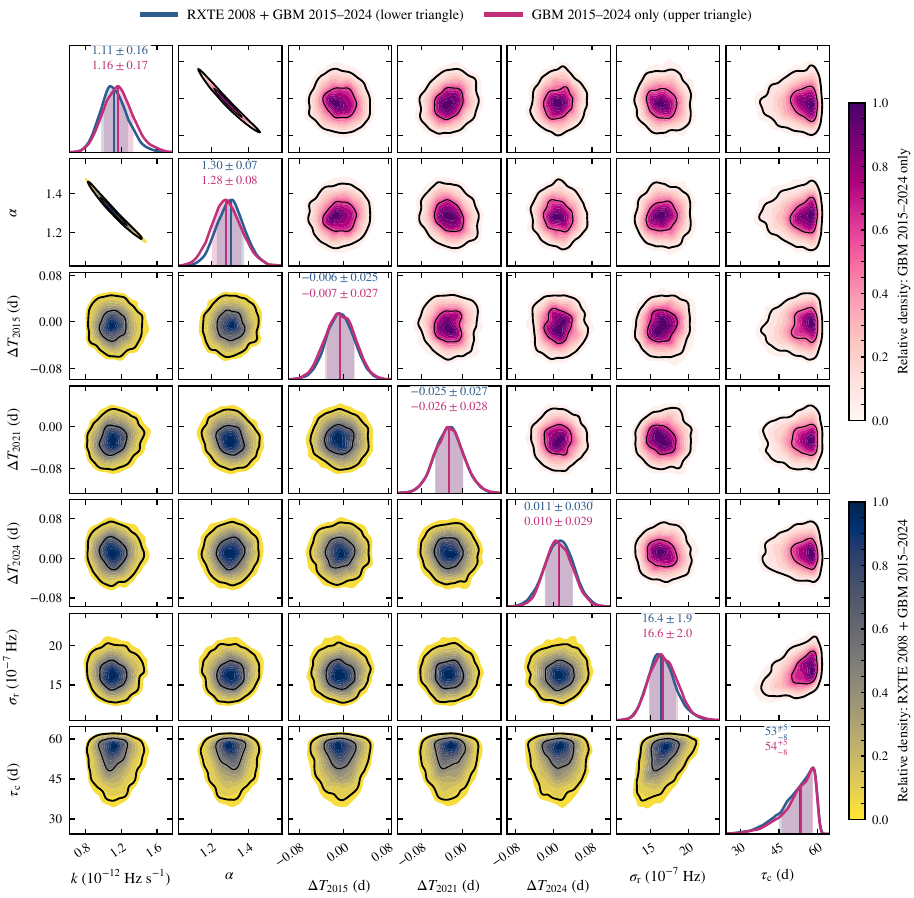}
\caption{Marginal posterior distributions of the torque--luminosity fit for 2S~1553$-$542 using
\textit{RXTE}/PCA, \textit{Fermi}/GBM, and \textit{Swift}/BAT data. Lower triangle: common
power-law model with Ornstein--Uhlenbeck correlated noise fitted to all four outbursts
(2008--2024); upper triangle: the same model fitted to the three \textit{Fermi}/GBM outbursts
(2015, 2021, and 2024) only. Contours (86.5 and 39.3 per cent) and colour scales follow
Fig.~\ref{fig:corner}; $\alpha$ is the torque index, $k$ the spin-up rate at $L_{37}=1$,
$\Delta T$ the shifts of the GBM orbital epochs from Table~\ref{tab:epochs}, and
$\sigma_{\rm r}$, $\tau_{\rm c}$ the correlated-noise amplitude and timescale. The close
agreement between the four-outburst and GBM-only posteriors confirms that the steep torque index
$\alpha=1.30\pm0.07$ is not driven by the 2008 \textit{RXTE} data alone.}
\label{fig:torquecorner}
\end{figure}

Fig.~\ref{fig:traces} shows the walker traces of the baseline timing chain and of the joint
torque fit. The integrated autocorrelation times and $\hat R$ values are given in
Sections~\ref{sec:res_timing} and \ref{sec:res_torque}; the torque posterior is shown in
Fig.~\ref{fig:torquecorner}.

\end{document}